\documentclass[aip,reprint,amsmath,amssymb,nofootinbib]{revtex4-2}

\usepackage[utf8]{inputenc}
\usepackage[T1]{fontenc}
\usepackage{graphicx}
\usepackage{xcolor}
\usepackage{url}
\usepackage{booktabs}
\graphicspath{{figures/}}

\usepackage{parskip}
\usepackage{natmove}
\usepackage[colorlinks=true,linkcolor=blue,citecolor=blue,urlcolor=blue]{hyperref}
\usepackage{eso-pic}
\newcount\SMpage
\newif\ifappendSM
\appendSMtrue

\makeatletter
\def\frontmatter@thefootnote{\@fnsymbol@latex{\csname c@\@mpfn\endcsname}}
\def\frontmatter@makefnmark{\@textsuperscript{\normalfont\@thefnmark}}
\makeatother

\begin{document}

\title{Orbital-optimized SU(2) spin-adapted quantum-selected configuration interaction for transition-metal
clusters}

\author{Hampus Brunander}
\thanks{These authors contributed equally to this work.}
\affiliation{Center for Advanced Systems Understanding (CASUS), 02826 G\"orlitz, Germany}
\affiliation{Helmholtz-Zentrum Dresden-Rossendorf (HZDR), 01328 Dresden, Germany}
\affiliation{Technical University Dresden, 01069 Dresden, Germany}

\author{Emanuele Ricci}
\thanks{These authors contributed equally to this work.}
\affiliation{Technical University Dresden, 01069 Dresden, Germany}
\affiliation{Center for Scalable Data Analytics and Artificial Intelligence (ScaDS.AI) Dresden/Leipzig, 01069
Dresden, Germany}

\author{Werner Dobrautz}
\email{w.dobrautz@hzdr.de}
\affiliation{Center for Advanced Systems Understanding (CASUS), 02826 G\"orlitz, Germany}
\affiliation{Helmholtz-Zentrum Dresden-Rossendorf (HZDR), 01328 Dresden, Germany}
\affiliation{Technical University Dresden, 01069 Dresden, Germany}
\affiliation{Center for Scalable Data Analytics and Artificial Intelligence (ScaDS.AI) Dresden/Leipzig, 01069
Dresden, Germany}

\begin{abstract}
Transition-metal clusters are important targets for quantum computing, since their strongly correlated electrons and
energetically close spin states challenge classical methods. Quantum-selected configuration interaction (QSCI), or
sample-based quantum diagonalization, diagonalizes the electronic Hamiltonian classically in a subspace of Slater
determinants sampled on a quantum device. These determinants are generally not spin eigenfunctions, and the
resulting states can be spin-contaminated. We develop a fully spin-adapted QSCI, which uses the graphical unitary
group approach to diagonalize the Hamiltonian in all configuration state functions (CSFs) of the target spin on the
sampled configurations. With a new socket interface, spin-adapted QSCI and other quantum solvers can serve as the
active-space solver in complete active space self-consistent field (CASSCF) calculations with the open-source
quantum chemistry code OpenMolcas. We sample Krylov states and randomized time evolutions (SqDRIFT) for N$_2$ and an
iron--sulfur dimer. For N$_2$, the CSF subspace is up to 34 times smaller at equal error than the determinant
subspace commonly used in QSCI. For the iron--sulfur dimer, the CSF subspace converges to the singlet ground state,
while the determinant subspace remains spin-contaminated. From the same samples, we construct the CSF subspaces of
all other spins and extract the magnetic exchange coupling $J$ from their energies. With an active space of 22
electrons in 16 orbitals, SqDRIFT samples from an IBM quantum processor reproduce $J$ from an exact classical
calculation to within 7~\%. In CASSCF, the orbital optimization nearly doubles $J$, which our method with SqDRIFT
samples reproduces to about 1~\%.
\end{abstract}

\maketitle

\section{Introduction}
\label{sec:intro}

The iron--sulfur clusters of nitrogenase~\cite{Li2019ElectronicLandscape,Li2019Electronic}, the oxygen-evolving complex
of photosystem II~\cite{Kurashige2013Entangled} and other exchange-coupled transition-metal clusters have a strongly
correlated electronic structure. The exchange coupling between the local spins of the metal centers gives a ladder of
low-lying states of different total spin, which determines the magnetic and spectroscopic properties of the
cluster~\cite{Noodleman1984Electronic,Noodleman1995Orbital,Sharma2014Low}. Since these states lie close in energy,
approximate methods for such clusters have to give spin-pure solutions. The accurate description of these clusters is at the limit of
current classical methods, which has made them prominent targets for quantum
computers~\cite{Reiher2017Elucidating,Li2019Electronic,Cao2019Quantum,Bauer2020Quantum,McArdle2020Quantum}. Algorithms for current quantum hardware prepare a state on the
device and obtain their results from repeated measurements of it. The variational quantum eigensolver
(VQE)~\cite{Peruzzo2014Variational,McClean2016Theory,Cerezo2021Variational} uses these measurements to optimize the
circuit parameters and to estimate the energy and properties such as reduced density matrices (RDMs). Quantum-selected
configuration interaction (QSCI)~\cite{Kanno2026Quantum}, also known as sample-based quantum diagonalization
(SQD)~\cite{RobledoMoreno2025Chemistry}, instead measures the state in the computational basis and uses the measured
determinants to define a subspace. Classical diagonalization in this subspace gives a variational energy and the RDMs
of the resulting eigenvector~\cite{Kanno2026Quantum,Motta2024Subspace}. Once the subspace is fixed, the classical solver can evaluate
them without further measurements. The accuracy then depends on which configurations the measurements reveal and
how the solver builds the subspace from them.

The samples do not have to come from a variational circuit. Sample-based Krylov quantum diagonalization
(SKQD)~\cite{Yu2025Quantum} takes them from time-evolved states, which comes with a convergence guarantee for exactly prepared Krylov states under
assumptions on the initial state and on the sparsity of the ground state. Piccinelli et al.~\cite{Piccinelli2025Quantum} demonstrated a
randomized variant of this idea, SqDRIFT, on current IBM hardware. However, QSCI usually builds
its subspaces from Slater determinants, which in general are not eigenfunctions of the total spin operator
$\hat S^2$. Neither the measured determinants alone nor the commonly used Cartesian product of the sampled $\alpha$ and
$\beta$ strings guarantees a spin-pure solution. In line with this, Vitale reported strong spin contamination in QSCI calculations of iron--sulfur
clusters~\cite{Vitale2026Which}. Moreover, the Cartesian product can contain up to quadratically more
determinants than were sampled and then approaches the full space, as pointed out by Reinholdt et
al.~\cite{Reinholdt2025Critical}.

Many conventional quantum chemistry methods avoid spin contamination by working in a basis of configuration state
functions (CSFs) with a well-defined total spin, i.e., adapted to the SU(2) symmetry of the electron spin. Examples are spin-adapted
variants~\cite{Greer1998Monte,Ugandi2023Configuration,Zhang2020Iterative} of selected configuration
interaction (CI)~\cite{Huron1973Iterative}
and of the density matrix renormalization group (DMRG)~\cite{Zgid2008Spin,Sharma2012Spin,Keller2016Spin} as well as the
graphical unitary group approach (GUGA)~\cite{Paldus1974Group,Shavitt1977Graph}, which is available in full configuration
interaction quantum Monte Carlo (FCIQMC)~\cite{Dobrautz2019Efficient,Yun2021Benchmark}. GUGA constructs CSFs and evaluates
the Hamiltonian matrix elements between them directly from the spin-free form of the Hamiltonian.
In this work we present a spin-adapted variant of QSCI, in which we only use the sampled determinants to extract
spatial configurations and diagonalize the Hamiltonian in all CSFs of the targeted total spin on these configurations. For the diagonalization we use the GUGA subspace solver~\cite{Dobrautz2026GUGASubspace} based on
NECI~\cite{Guther2020NECI,Dobrautz2019Efficient}.

We apply this construction mainly to SqDRIFT and SKQD samples, including SqDRIFT samples measured on an IBM quantum
processor, and also to samples of the local unitary cluster Jastrow (LUCJ)
Ansatz~\cite{Matsuzawa2020Jastrow,Motta2023Bridging}. We compare it with the Cartesian product of the sampled $\alpha$
and $\beta$ strings ($\alpha\times\beta$ product) in N$_2$ and [Fe$_2$S$_2$(SCH$_3$)$_4$]$^{2-}$ (hereafter
Fe$_2$S$_2$). Near equilibrium, the restricted Hartree--Fock (RHF) determinant dominates the N$_2$ ground state and
provides the initial state for SKQD. Its negligible weight in Fe$_2$S$_2$ motivates an open-shell determinant with five
$\alpha$ electrons in the localized $3d$ orbitals of one iron center and five $\beta$ electrons on the other. This
determinant has $M_S=0$ and contains several total spins. We compare the number of shots and the subspace dimension
needed to reach a given energy error in each system. For N$_2$ these criteria favor different constructions. For
Fe$_2$S$_2$ the $\alpha\times\beta$ product remains spin-contaminated even as it grows, whereas the CSF energy
continues to approach the exact singlet energy.

For stretched bonds and exchange-coupled metal centers, several electronic configurations can contribute appreciably to
a single state. Complete active space self-consistent field (CASSCF) theory~\cite{Roos1980Complete} accounts for this
static correlation by distributing a fixed number of electrons among a set of active orbitals and optimizing the
orbitals together with the CI coefficients. In conventional CASSCF the CI expansion is complete within the active
space. The orbital step depends on the active-space energy and the one- and two-body RDMs (1- and
2-RDMs)~\cite{LiManni2020Foundation}. Several quantum CASSCF approaches estimate these RDMs on the quantum
device~\cite{Takeshita2020Increasing,Mizukami2020Orbital,Yalouz2021State,deGraciaTrivino2023Complete,Fitzpatrick2024Self,Liu2026Multiconfiguration}
(see also Refs.~\citenum{Sokolov2020Quantum,GoogleAIQuantum2020Hartree}) and optimize the orbitals classically. With
QSCI, the classical eigenvector provides both the energy and the RDMs. Selecting the spin sector at each CI step thus
determines which state drives the next orbital rotation.

Since the cost of the exact solution grows combinatorially with the size of the active space, several approximate
solvers have been combined with the CASSCF orbital optimization. Examples are DMRG~\cite{Zgid2008Density,Ghosh2008Orbital} in
QCMaquis~\cite{Keller2015efficient,Keller2016Spin,Knecht2016New}, Block~\cite{Sharma2012Spin,Nakatani2017Density} and
CheMPS2~\cite{Wouters2014CheMPS2,Phung2016Cumulant,Wouters2016DMRG}, heat-bath CI~\cite{Holmes2016Heat} in Dice~\cite{Sharma2017Semistochastic,Smith2017Cheap}, and FCIQMC in NECI~\cite{Guther2020NECI}, which
enables Stochastic-CASSCF~\cite{Thomas2015Stochastic,LiManni2016Combining}, including its spin-pure variant based on
GUGA~\cite{Dobrautz2021Spin}. Quantum solvers are coupled to established quantum chemistry codes, most often to
PySCF~\cite{QiskitNaturePySCF2024Qiskit,Kottmann2021Tequila,Li2023TenCirChem,Senicourt2022Tangelo,Fitzpatrick2024Self,Wang2026Localized},
but also to Psi4 via Forte~\cite{Evangelista2024Forte}, to VeloxChem~\cite{deGraciaTrivino2023Complete},
NWChem~\cite{Low2019Q} and GAMESS~\cite{Zahariev2026Quantuma}. With CP2K they are coupled in an active-space embedding
framework~\cite{Battaglia2024General} and for molecular dynamics~\cite{Shiota2025Integrating}. QSCI has already been used within an orbital
optimization based on localized active spaces~\cite{Wang2026Localized} and, with samples measured on IBM hardware,
for N$_2$~\cite{Ghasemi2026Self}.

We use a spin-adapted sample-based solver within CASSCF and pass the RDMs of the resulting spin eigenstate to the
orbital optimizer. For this, we developed the open-source Python package OpenMolcas-quantum
(\texttt{omq})~\cite{Dobrautz2026omq}. It takes the place of the CI solver in CASSCF calculations with
OpenMolcas~\cite{FdezGalvan2019OpenMolcas,LiManni2023OpenMolcas} and provides quantum solvers based on
Qiskit~\cite{JavadiAbhari2024Quantum}. \texttt{omq} runs as a solver server alongside the calculation and is connected
to OpenMolcas through a new socket connection, so that sampled configurations are kept from one macroiteration to
the next. In noiseless simulations of Fe$_2$S$_2$ in localized orbitals, the spin-adapted solver with SqDRIFT samples
brings the CASSCF energy within 0.1~mH of conventional CASSCF.
Besides sample-based solvers, the interface also supports VQE and variational imaginary-time evolution
(VarQITE)~\cite{McArdle2019Variational} as CASSCF active-space solvers.

During the preparation of this manuscript, we became aware of the closely related work of Barison et
al.~\cite{Barison2026Spin}, who also obtain spin-pure subspaces from SqDRIFT measurements on IBM hardware. They
complete each sampled configuration with all determinants of a given spin projection and project onto the target spin.
They work in complete active space CI (CASCI) calculations with fixed orbitals, whereas we use the spin-adapted solver
within the CASSCF orbital optimization. We generate the same spin space for a given set of configurations directly with
GUGA, which avoids the construction and diagonalization of the matrix of $\hat S^2$ and, as Barison et
al.~\cite{Barison2026Spin} note, may become necessary for larger systems. We also compare configurations obtained from
SqDRIFT, SKQD, exact-state and LUCJ sampling.

We first compare the subspaces at fixed orbitals (Sec.~\ref{sec:fixed}) and examine how measurements on a quantum
processor affect the selected configurations (Sec.~\ref{sec:hardware}). We then allow the orbitals to relax
(Sec.~\ref{sec:loops}). Finally, we use the same spatial configurations for several spin sectors to determine the
exchange coupling of Fe$_2$S$_2$ (Sec.~\ref{sec:ladder}). The supplementary material (SM) provides inputs,
implementation details and additional benchmarks.

\section{Methods}
\label{sec:methods}

\subsection{Spin-adapted subspace diagonalization of sampled configurations}
\label{sec:csf}

\begin{figure*}
  \centering
  \includegraphics{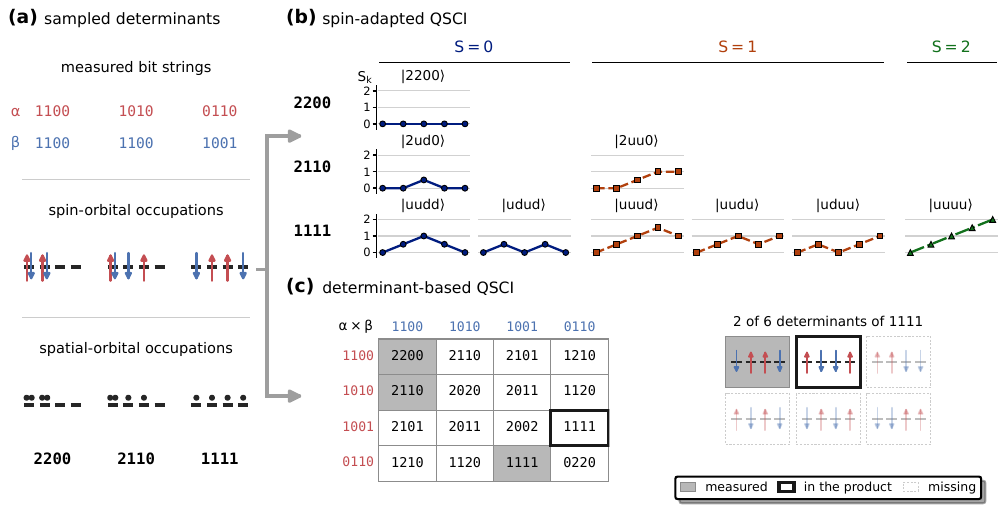}
  \caption{\label{fig:sqd_csf}Subspace construction for a CAS(4e,4o). (a) Measured $\alpha$ and $\beta$ bit strings,
  their spin-orbital occupations and the resulting spatial-orbital occupations. (b) The intermediate spin $S_k$ after
  orbital $k$ defines each CSF path. An open shell labeled u or d (GUGA step 1 or 2) raises or lowers the intermediate
  spin by $1/2$, respectively. (c) The $\alpha\times\beta$ product uses the union of the measured $\alpha$ and $\beta$
  strings, as in qiskit-addon-sqd~\cite{Saki2024Qiskit}. Rows and columns correspond to $\alpha$ and $\beta$ strings,
  respectively. Of the six $M_S=0$ determinants for 1111, only two belong to the product, the measured one (shaded) and
  a second one (framed). The product is therefore not closed under $\hat S^2$.}
\end{figure*}

QSCI~\cite{Kanno2026Quantum,RobledoMoreno2025Chemistry} measures a prepared quantum state in the computational
basis and subsequently diagonalizes the Hamiltonian classically in the subspace spanned by the
measured determinants. In this work we only use the spatial configurations of the samples
(Fig.~\ref{fig:sqd_csf}a). In the Jordan--Wigner encoding a measured bit string defines the occupation numbers
$n_{p\alpha},n_{p\beta}\in\{0,1\}$ of every active orbital $p$, from which we keep the spatial occupations
$n_p=n_{p\alpha}+n_{p\beta}\in\{0,1,2\}$. Only the total electron number of a sample has to be correct, while its spin
projection $M_S$ plays no role. All shots have the correct electron number in our noiseless simulations. On hardware
(Sec.~\ref{sec:hardware}), we compare two treatments of shots with the wrong electron number. \emph{Electron-number
filtering} discards them, and \emph{configuration recovery} repairs the spatial occupations using spin-summed orbital
populations, adapting the procedure of Ref.~\citenum{RobledoMoreno2025Chemistry}. The non-relativistic
active-space Hamiltonian can be written in spin-free form,
\begin{align}
  \hat H = E_\mathrm{core} &+ \sum_{tu} F^\mathrm{I}_{tu}\,\hat E_{tu} \nonumber\\
  &+ \frac{1}{2}\sum_{tuvx} (tu|vx)\left(\hat E_{tu}\hat E_{vx} - \delta_{uv}\hat E_{tx}\right).
  \label{eq:hamiltonian}
\end{align}
Here $E_\mathrm{core}$ is the core energy (nuclear repulsion and energy of the inactive orbitals), $F^\mathrm{I}_{tu}$
the inactive Fock matrix, which acts as an effective one-electron operator, and $(tu|vx)$ are the two-electron
integrals in the current active orbitals $t,u,v,x$. The spin-free excitation operators
$\hat E_{tu}=\sum_\sigma a^\dagger_{t\sigma}a_{u\sigma}$ are the generators of the unitary group on which GUGA
is built~\cite{Paldus1974Group,Shavitt1977Graph}. Since $\hat H$ contains only these operators, it commutes with
$\hat S^2$ and $\hat S_z$, and its eigenvalues and spin-free RDMs do not depend on $M_S$. In GUGA, the CSFs of $n$
active orbitals form the basis of an irreducible representation of the unitary group U($n$) generated by the
$\hat E_{tu}$, labeled by the electron number and the total spin $S$ alone. The spin projection $M_S$ only enters when a CSF is
expanded in Slater determinants. Each CSF is represented by a step vector $\mathbf d=(d_1,\dots,d_n)$, where
$d_i\in\{0,1,2,3\}$ denotes an empty orbital, a singly occupied orbital that raises or lowers the intermediate spin
by $\frac12$, or a doubly occupied orbital (Fig.~\ref{fig:sqd_csf}b). The matrix elements of $\hat E_{tu}$ and
$\hat E_{tu}\hat E_{vx}$ between CSFs follow directly from these step vectors with the graphical rules of
Shavitt~\cite{Shavitt1978Matrix}, without an expansion in Slater determinants~\cite{Dobrautz2019Efficient}. Detailed
introductions to GUGA are given in
Refs.~\citenum{Paldus1974Group,Shavitt1977Graph,Shavitt1978Matrix,Pauncz1979Spin,Dobrautz2019Development}.

The number of CSFs with total spin $S$ of a configuration with $n_\textrm{open}$ singly occupied orbitals is~\cite{Pauncz1979Spin}
\begin{equation}
  f(n_\textrm{open},S) = \frac{2S+1}{n_\textrm{open}+1}\binom{n_\textrm{open}+1}{n_\textrm{open}/2-S}.
\end{equation}
Our subspace $V^S_{\mathcal C}$ is spanned by all CSFs of the targeted $S$ (and spatial symmetry, if available) on
all distinct sampled configurations $\mathcal C$. Every vector in this subspace is by construction an eigenfunction
of $\hat S^2$. Since $\hat S^2$ does not change spatial occupation numbers, the projector $\hat P_{\mathcal C}$ onto the sampled configurations commutes with
$\hat S^2$, and the projection $\hat P_{\mathcal C}|\Psi_S\rangle$ of the exact state of spin $S$ lies entirely in
$V^S_{\mathcal C}$.

A configuration fixes the spatial occupations $n_p$, but not the coupling of the spins of its $n_\textrm{open}$ open
shells, which can give every total spin $S\le n_\textrm{open}/2$ (Fig.~\ref{fig:sqd_csf}b). The same sampled
configurations can therefore also define a CSF subspace for every other total spin, which we use in
Sec.~\ref{sec:ladder} to compute a whole spin ladder from one set of samples. The determinants
with spin projection $M_S$ of the same configurations, i.e., the configuration closure used in
Ref.~\citenum{Sugisaki2025Hamiltonian}, span the CSFs of all spins $S\ge|M_S|$. These are
$\binom{n_\textrm{open}}{n_\textrm{open}/2+M_S}=\sum_{S\ge|M_S|}f(n_\textrm{open},S)$ functions per configuration (252
determinants compared to 42 singlet CSFs for $n_\textrm{open}=10$). Their lowest eigenvalue is the lowest CSF
eigenvalue over all of these spin sectors. Barison et al.~\cite{Barison2026Spin} use this space (their spin
completion) and project it onto the targeted spin by forming and diagonalizing the matrix of $\hat S^2$ within each configuration. This yields the same subspace $V^S_{\mathcal C}$ that we construct directly from CSFs with GUGA. The measured determinants and
their $\alpha\times\beta$ product need not be closed under $\hat S^2$. In Fig.~\ref{fig:sqd_csf}c, the product adds one
determinant of the configuration 1111 to the measured one, but still misses four of the six with $M_S=0$. It also
introduces configurations that were not measured. The dimension of the product grows quadratically with the number of
distinct strings, whereas the dimension of the CSF subspace is the sum of $f(n_\textrm{open},S)$ over the sampled
configurations and depends on how many open shells they have. The $\alpha\times\beta$ product is used in
qiskit-addon-sqd~\cite{Saki2024Qiskit}, where it is diagonalized with the selected CI solver of PySCF. A spin adaptation of selected CI spaces via their configurations is
well established in conventional selected CI~\cite{Chilkuri2021Spin,Ugandi2023Configuration}, and the difference in the
present approach lies in the selection, which stems from samples instead of a deterministic criterion.

In this work, the Hamiltonian in $V^S_{\mathcal C}$ is diagonalized with the GUGA subspace solver~\cite{Dobrautz2026GUGASubspace}, which is based on the highly optimized Fortran implementation of GUGA in
NECI~\cite{Guther2020NECI,Dobrautz2019Efficient}. The program generates the CSFs of every configuration, sets up the sparse CSF Hamiltonian from pairs of
configurations that differ by at most a double excitation, and obtains the lowest roots with a restarted block
Davidson method~\cite{Davidson1975Iterative}. Its preconditioner inverts the Hamiltonian exactly within the
CSF block of each configuration. The program also computes the exact 1- and 2-RDMs of the subspace eigenvectors, which the
CASSCF orbital optimization needs (Sec.~\ref{sec:interface}). Sec.~S1 of the SM describes these steps
and their cost in more detail.

\subsection{Sources of samples}
\label{sec:samplers}

All sources of samples enter the same construction of configurations and CSFs. As a reference we sample
determinants directly from the full CI vector of the targeted spin and spatial symmetry, with probabilities
$|c_D|^2$, which corresponds to QSCI with a perfect state preparation. The SM also uses samples of the LUCJ Ansatz (Sec.~S5\,B of the SM). As a
time-evolution-based source we use SqDRIFT~\cite{Piccinelli2025Quantum}, which can be seen as a randomized form of
SKQD. It approximates the time evolution $e^{-ik\hat Ht}$ of an initial determinant,
for $k=1,\dots,k_\mathrm{max}$, by qDRIFT circuits~\cite{Campbell2019Random}, i.e., by products of the exponentials
of $N$ terms of the Hamiltonian (groups of excitation operators). These terms are drawn at random with probabilities
proportional to their weights. For every $k$ a number of such circuits is drawn, and the samples of all circuits
are pooled.

\begin{figure}
  \centering
  \includegraphics{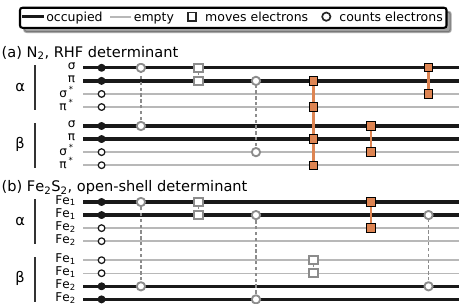}
  \caption{\label{fig:gate_removal}Simplifying SqDRIFT circuits for model systems starting from (a) the RHF determinant of
  N$_2$ and (b) the open-shell determinant of Fe$_2$S$_2$ in localized orbitals. Each wire represents a spin orbital.
  Solid orange symbols mark retained terms. Open symbols and dashed lines mark omitted terms, which act as the identity
  or contribute only a global phase.}
\end{figure}

For hardware execution we simplify each SqDRIFT circuit before compilation (Fig.~\ref{fig:gate_removal}). Starting from
a determinant, we track which spin orbitals remain certainly empty or occupied. We omit excitations that annihilate the
current state and diagonal rotations that contribute only a global phase. We also omit diagonal rotations after the last
excitation, since they leave the measured probabilities unchanged. We merge adjacent diagonal terms when doing so
increases the estimated circuit success probability.

In SKQD~\cite{Yu2025Quantum}, we sample the Krylov states
\begin{equation}
  |\psi_k\rangle = e^{-ik\hat H\Delta t}|\psi_0\rangle, \qquad k = 0,\dots,K-1 .
\end{equation}
The shots are distributed evenly over the $K$ states. Following Yu et al.~\cite{Yu2025Quantum}, we choose the time step
$\Delta t=\pi/(E_\mathrm{max}-E_\mathrm{min})$, with the extremal eigenvalues in the $(N_\alpha,N_\beta)$ sector from
the implicitly restarted Lanczos method of ARPACK~\cite{Lehoucq1998ARPACK} in SciPy~\cite{Virtanen2020SciPy}. The time evolution is
carried out either exactly (via Krylov-subspace exponentiation) or, as on a quantum device, with one step of a
second-order (symmetric) Trotter--Suzuki product formula of the double-factorized Hamiltonian~\cite{Motta2021Low}
per time step. Since the double factorization is spin-free, the product formula conserves $\hat S^2$, which we also
verified numerically ($\langle\hat S^2\rangle$ is constant to $10^{-10}$ over all Krylov states).

The convergence theorem of SKQD assumes a non-negligible overlap $|\langle\psi_0|\Psi\rangle|^2$ between the initial
and the targeted state~\cite{Yu2025Quantum}, which makes the choice of $|\psi_0\rangle$ an essential part of the
method. We consider the RHF determinant of the active-space Hamiltonian, expressed in the CASSCF active orbitals
(and thus preparable with Givens rotations). For Fe$_2$S$_2$, we use the open-shell determinant in localized
orbitals unless otherwise stated. The opposite spin orientations on the two iron centers correspond to the arrangement
used in broken-symmetry density functional
theory~\cite{Noodleman1981Valence,Noodleman1984Electronic,Noodleman1995Orbital}. We report the weights of the initial states in the ground state in Sec.~S5\,D of the SM. Time-evolved states have been used in QSCI before~\cite{Mikkelsen2025Quantum}, with a completion of the sampled
configurations in determinants~\cite{Sugisaki2025Hamiltonian} and with a CSF encoding that requires the full CI
matrix~\cite{Graves2026Resource}. For SqDRIFT, Barison et al.~\cite{Barison2026Spin} use the spin completion and
projection described in Sec.~\ref{sec:csf}. Barison et al.~\cite{Barison2026Spin} use initial CSFs with $M_S=S$ and discuss the
circuit depth required for low-spin open shells. Circuit
constructions~\cite{Sugisaki2019Open,Carbone2022Quantum,MartiDafcik2025Spin,Burkat2025Quantum} and spin-adapted
encodings~\cite{Gandon2025Quantum} also offer ways to prepare open-shell CSFs of low spin. Apart from the hardware runs of
Sec.~\ref{sec:hardware}, all circuits are simulated without noise with ffsim~\cite{ffsim2026ffsim} and
Qiskit~\cite{JavadiAbhari2024Quantum}.

\subsection{Interface to the CASSCF orbital optimization}
\label{sec:interface}

\begin{figure*}
  \centering
  \includegraphics{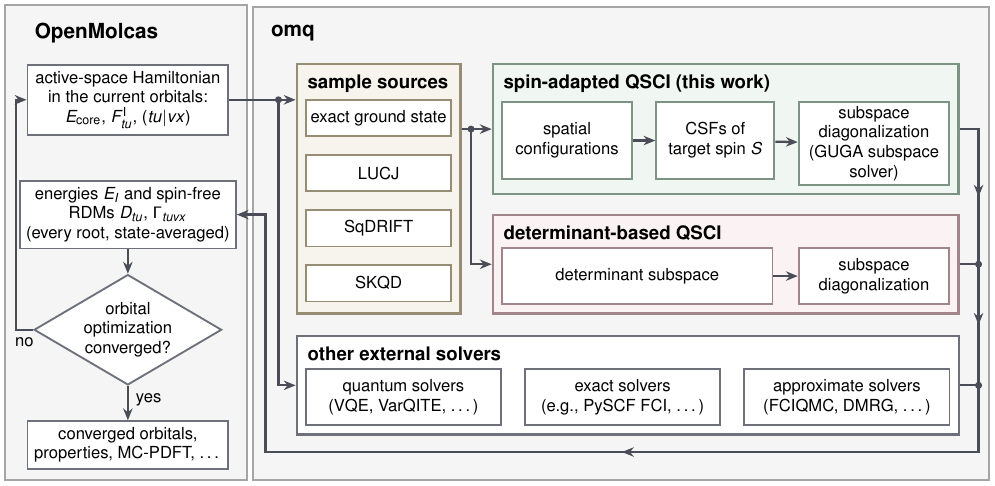}
  \caption{\label{fig:interface}Interface between the CASSCF orbital optimization of OpenMolcas and external
  active-space solvers. In every macroiteration the active-space Hamiltonian in the current orbitals is sent to the
  solver, which returns the energies and spin-free 1- and 2-RDMs, from which the orbital step is computed. On the
  solver side, \texttt{omq} provides the spin-adapted QSCI solver of this work and a determinant-based QSCI solver, both
  with samples from several sources, and further quantum, exact and approximate solvers.}
\end{figure*}

In each macroiteration, a CASSCF calculation solves the active-space problem in the current orbitals and then lowers the
energy by rotations between the inactive, active and virtual orbitals. To use the spin-adapted solver within CASSCF, its
energies and spin-free 1- and 2-RDMs have to be passed to this orbital optimization. OpenMolcas therefore sends the
active-space Hamiltonian to the external solver in every macroiteration and receives these quantities in return
(Fig.~\ref{fig:interface}). With the operators $\hat E_{tu}$ of Eq.~(\ref{eq:hamiltonian}), the RDMs are
\begin{equation}
  D_{tu} = \sum_{\sigma}\langle a^\dagger_{t\sigma} a_{u\sigma}\rangle, \qquad
  \Gamma_{tuvx} = \langle \hat E_{tu}\hat E_{vx} - \delta_{uv}\hat E_{tx}\rangle .
\end{equation}
From these, the orbital gradient and the subsequent orbital rotation are obtained. The active-space problem passed to the solver consists of $E_\mathrm{core}$, $F^\mathrm{I}_{tu}$ and
$(tu|vx)$ of Eq.~(\ref{eq:hamiltonian}) in the current active orbitals. Any program that solves this eigenvalue problem and returns the energies and RDMs
can thus take the place of the conventional CI solver, without any change to the orbital optimization. This is the basis of the existing couplings to approximate CI solvers listed in Sec.~\ref{sec:intro}.

The quantum algorithms enter through our Python package \texttt{omq}~\cite{Dobrautz2026omq}, which acts as an
external solver. Following the socket-based coupling of CP2K and Qiskit for active-space embedding by Battaglia
et al.~\cite{Battaglia2024General}, we implemented a socket connection in OpenMolcas, through which \texttt{omq}
runs as a solver server alongside the CASSCF calculation. The server keeps the same solver alive over the whole
calculation, so that sampled configurations or circuit parameters are carried from one macroiteration to the next,
as the accumulation of configurations in Sec.~\ref{sec:loopmethods} requires. Similar socket couplings are in use in
molecular dynamics~\cite{Ceriotti2014iPI,Kapil2019iPI}. The connection, and the existing file-based protocol of
Stochastic-CASSCF that \texttt{omq} can also use, are described in Sec.~S2 of the SM.

In state-averaged CASSCF~\cite{Docken1972LiH,Werner1981Quadratically}, the orbitals are optimized for a weighted
average of the energies of several states, so that excited or near-degenerate states are described in a common set of
orbitals. For such calculations the solver receives the weights of the requested states and returns the averaged RDMs for the orbital optimization and the RDMs of every state.

On the solver side, \texttt{omq} builds on PySCF~\cite{Sun2020Recent}, ffsim~\cite{ffsim2026ffsim} and
Qiskit~\cite{JavadiAbhari2024Quantum}, and for validation it also provides exact solvers, such as the full CI of PySCF
and an exact diagonalization of the qubit Hamiltonian in Qiskit.

\subsection{Sample-based solvers within the CASSCF procedure}
\label{sec:loopmethods}

Within the CASSCF procedure, the CI solver is called once per macroiteration with the active-space Hamiltonian in
the current active orbitals. Conventional CASSCF with a complete CI expansion is invariant under active--active rotations. We
omit these rotations during optimization to retain the character of the initial active orbitals. A truncated QSCI
expansion generally depends on this choice of basis. In localized orbitals, spin-adapted wave functions of
exchange-coupled transition-metal clusters~\cite{LiManni2020Compression,LiManni2021Resolution} and Heisenberg spin
systems~\cite{Dobrautz2022Combined} become much more compact.

In every macroiteration, the solver draws new samples in the current orbitals (for SKQD with $\Delta t$ from the current active-space Hamiltonian). Since the number of samples is
finite, the sampled configurations differ from one call to the next even when the orbitals hardly change, and with
them the energy and the RDMs from which the orbital step is computed. To reduce these fluctuations, we accumulate the
sampled spatial configurations over successive macroiterations (Sec.~\ref{sec:loops}). A
configuration is defined by the occupations of the active orbitals, and since these orbitals change less and less as
the calculation approaches convergence, the configurations of earlier macroiterations remain meaningful in the
current orbitals.

\subsection{Computational details}
\label{sec:compdetails}

For each system we use a CAS(10e,10o), in which we also optimize the orbitals, and a larger active space, which we treat at fixed orbitals only. The larger active space is a CAS(10e,18o) for N$_2$ and a CAS(22e,16o) for Fe$_2$S$_2$.

For N$_2$ at $R=1.2$~\AA\ we use the cc-pVDZ basis~\cite{Dunning1989Gaussian}, keep the two $1s$ orbitals inactive and target the $^1\Sigma_g^+$ ground state ($A_g$ in $D_{2h}$). The bond is slightly longer than at equilibrium (about 1.1~\AA), but the RHF determinant still dominates. For Fe$_2$S$_2$ we use the geometry of Ref.~\citenum{Dobrautz2021Spin}, ANO-RCC-VDZ on iron, ANO-RCC-MB on the remaining atoms~\cite{Widmark1990Density,Roos2004Main,Roos2005New} and the scalar-relativistic Douglas--Kroll--Hess Hamiltonian~\cite{Douglas1974Quantum,Hess1986Relativistic}. We localize the iron $3d$ orbitals by the Edmiston--Ruedenberg criterion~\cite{Edmiston1963Localized} and order them by iron center. We use 1.6~mH (approximately 1~kcal/mol) as the target energy accuracy.

\textit{Fixed-orbital comparisons.} In Sec.~\ref{sec:fixed}, the N$_2$ CAS(10e,18o) uses canonical RHF orbitals with virtual orbitals selected by energy. It contains $7.3\times10^7$ determinants with $M_S=0$ without spatial symmetry and $2.1\times10^6$ singlet CSFs of $A_g$ symmetry. For Fe$_2$S$_2$ we augment the ten singly occupied high-spin ROHF orbitals with the six doubly occupied orbitals of largest Mulliken population on the bridging sulfur $3p$ functions. We localize only the ten singly occupied orbitals. This split-localized CAS(22e,16o) contains $1.9\times10^7$ determinants with $M_S=0$ and $4.5\times10^6$ singlet CSFs without spatial symmetry.

SKQD uses $K=16$ states with one second-order Trotter step per time interval. Both SKQD and SqDRIFT start from the RHF determinant for N$_2$ and the open-shell determinant for Fe$_2$S$_2$. In noiseless SqDRIFT simulations we retain all $N=50$ terms per circuit and draw 500 circuits for each $k=1,2,3$ at $t=1$~\cite{Piccinelli2025Quantum}. We vary the number of shots from $10^3$ to $10^7$ for SKQD and exact-state sampling and from $10^3$ to $10^6$ for SqDRIFT. We diagonalize the $\alpha\times\beta$ product with the spin penalty of qiskit-addon-sqd. At each shot count, we report median errors and dimensions over repeated runs for each construction (Secs.~S4\,A and~S4\,C of the SM).

The smaller CAS(10e,10o), which we use in Secs.~\ref{sec:hardware} to \ref{sec:ladder}, contains 2\,640 singlet CSFs of $A_g$ symmetry in canonical RHF orbitals for N$_2$. For Fe$_2$S$_2$ we localize the ten singly occupied $3d$ orbitals of the high-spin ROHF solution and impose no spatial symmetry. This gives 19\,404 singlet CSFs and 63\,504 determinants with $M_S=0$. Noiseless fixed-orbital benchmarks use 10 to $10^5$ shots and ten seeds per source (Secs.~S5\,C to S5\,F of the SM). We report medians over these seeds. The SqDRIFT settings and the initial states are the same as above. SKQD uses $K=16$ and exact time evolution.

\textit{Hardware measurements.} We draw one set of SqDRIFT circuits per system and active space with the same $N$, $k$, $t$ and circuit counts as above. We use qiskit-fermions and a Jordan--Wigner mapping with separate $\alpha$ and $\beta$ chains. Each term gives a product of Pauli rotations whose two-qubit gate count depends on the separation of the orbitals along the chains. After circuit simplification (Sec.~\ref{sec:samplers}), Qiskit compiles the circuits for 20 or 32 connected qubits of \texttt{ibm\_chicago}. From the latest calibration data we select the layout with the highest estimated success probability for 20 qubits or the highest predicted fidelity for 32 qubits. We run with XY4 dynamical decoupling and without Pauli twirling or readout-error mitigation (Sec.~S6 of the SM). The SM also reports a separate run in canonical ROHF orbitals for Fe$_2$S$_2$.

We distribute the shots evenly across the circuits. N$_2$ in CAS(10e,10o) and Fe$_2$S$_2$ in CAS(22e,16o) use $10^6$ shots each, taking 44 and 49~s of QPU time, respectively. For five iterations of configuration recovery, we initialize the occupations with averages from shots of correct electron number and update them with the diagonal of the preceding spin-summed 1-RDM.

\textit{Orbital optimization and spin ladders.} In Sec.~\ref{sec:loops} we run three seeds with 1\,000 samples per CASSCF macroiteration, starting from RHF orbitals for N$_2$ and from localized ROHF orbitals for Fe$_2$S$_2$. SKQD uses $K=10$ with one second-order Trotter step per interval. We chose $K=10$ because the fixed-orbital tests at $K=8$ and 16 gave similar errors at a given CSF dimension (Sec.~S5\,D of the SM). SqDRIFT uses 100 circuits for each $k=1,2,3$ with $N=50$ and $t=1$. In Sec.~\ref{sec:ladder} we also sample in the natural and localized active orbitals of conventional CASSCF with the orbitals held fixed. We obtain the latter by localizing the active natural orbitals and ordering them by iron center.

The calculations use OpenMolcas (development version of October 2026, after release 26.06) with the changes of this work~\cite{Dobrautz2026OpenMolcasSocket}, the GUGA subspace solver~\cite{Dobrautz2026GUGASubspace} and \texttt{omq}~\cite{Dobrautz2026omq}. They also use Qiskit 2.5.2~\cite{JavadiAbhari2024Quantum}, qiskit-addon-sqd
0.13.1~\cite{Saki2024Qiskit}, ffsim 0.0.84~\cite{ffsim2026ffsim}, PySCF 2.14.0~\cite{Sun2020Recent} and qiskit-fermions
0.2.0 (for the SqDRIFT circuits).

\section{Results and Discussion}
\label{sec:results}

\subsection{Spin-adapted and determinant-based subspaces}
\label{sec:fixed}
\label{sec:large}
\label{sec:skqd}

\begin{figure}
  \includegraphics[width=\columnwidth]{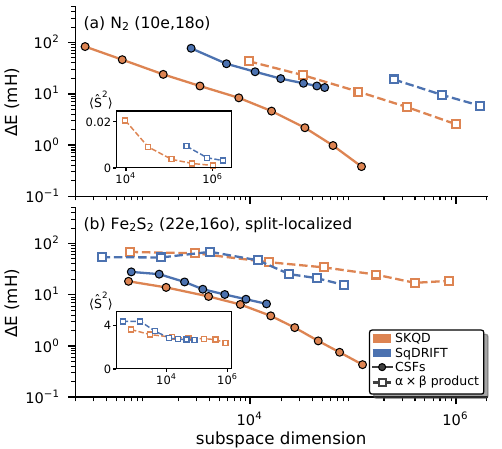}
  \caption{\label{fig:large_subspaces}Energy error relative to exact CASCI versus subspace dimension for (a) N$_2$ in CAS(10e,18o) with RHF orbitals and (b) Fe$_2$S$_2$ in CAS(22e,16o) with split-localized ROHF orbitals. Filled circles show singlet CSFs and open squares the $\alpha\times\beta$ product. Each point gives median dimension and error at a fixed number of shots for SKQD ($K=16$, orange) or SqDRIFT ($N=50$, blue). Insets show $\langle\hat S^2\rangle$ for the $\alpha\times\beta$ product. The singlet CSF spaces have $\langle\hat S^2\rangle=0$.}
\end{figure}

At fixed orbitals, how large a subspace and how many measurements does each solver need to reach a given energy error? We compare singlet CSFs and the $\alpha\times\beta$ product by varying the number of shots and measuring the error relative to exact CASCI. The two measures of cost can favor different solvers.

We use the larger active spaces of Sec.~\ref{sec:compdetails}, because the CAS(10e,10o) contains only 63\,504 determinants with $M_S=0$ and the $\alpha\times\beta$ product quickly covers much of it (Sec.~S5\,F of the SM). The larger spaces let us follow both constructions well before the full space is reached.

\textit{Nitrogen dimer.} Near equilibrium, the CSF construction substantially reduces the dimension of the eigenvalue problem (Fig.~\ref{fig:large_subspaces}a). For an error of about 2.5~mH it needs $3\times10^4$ CSFs, while the $\alpha\times\beta$ product needs $10^6$ determinants, 34 times more, and the ratio of the dimensions grows toward higher accuracy. The $\alpha\times\beta$ product solution remains close to a singlet throughout ($\langle\hat S^2\rangle<0.03$). This small spin contamination is consistent with the predominance of the closed-shell RHF determinant at this bond length.

\begin{figure}
  \centering
  \includegraphics{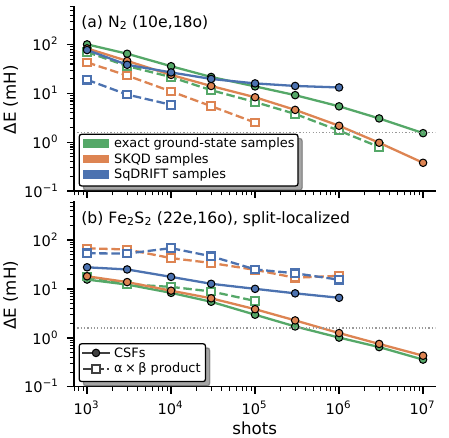}
  \caption{\label{fig:samplers}Energy error versus number of shots for (a) N$_2$ in CAS(10e,18o) and (b) Fe$_2$S$_2$ in CAS(22e,16o), with the orbitals of Fig.~\ref{fig:large_subspaces}. Filled circles show singlet CSFs and open squares the $\alpha\times\beta$ product, both from the same samples. The samples come from the exact ground state (green), SKQD (orange) and SqDRIFT (blue). Dotted lines mark 1.6~mH.}
\end{figure}

With the same number of shots, the $\alpha\times\beta$ product gives lower errors for all three sample sources (Fig.~\ref{fig:samplers}a). Pairing the measured $\alpha$ and $\beta$ strings generates additional spatial configurations that were never sampled. The CSF construction needs more measurements to access those configurations. For an error of about 2.5~mH it needs about eight times as many SKQD shots, so that the smaller diagonalization comes at the cost of additional measurements.

As can be seen in Fig.~\ref{fig:samplers}a, preparing the exact ground state is not the most efficient way to select configurations. Repeated observations of the dominant configurations around the RHF determinant leave the subspace unchanged. SKQD explores more configurations, and at $10^6$ shots its CSF error is less than half of that from exact ground-state samples. SqDRIFT generates even larger CSF spaces, but at comparable dimensions its errors exceed those of SKQD (Fig.~\ref{fig:large_subspaces}a). Many of the additional configurations contribute little to the ground-state energy, and the error levels off more than 10~mH above the exact energy.

\begin{figure*}
  \includegraphics[width=\textwidth]{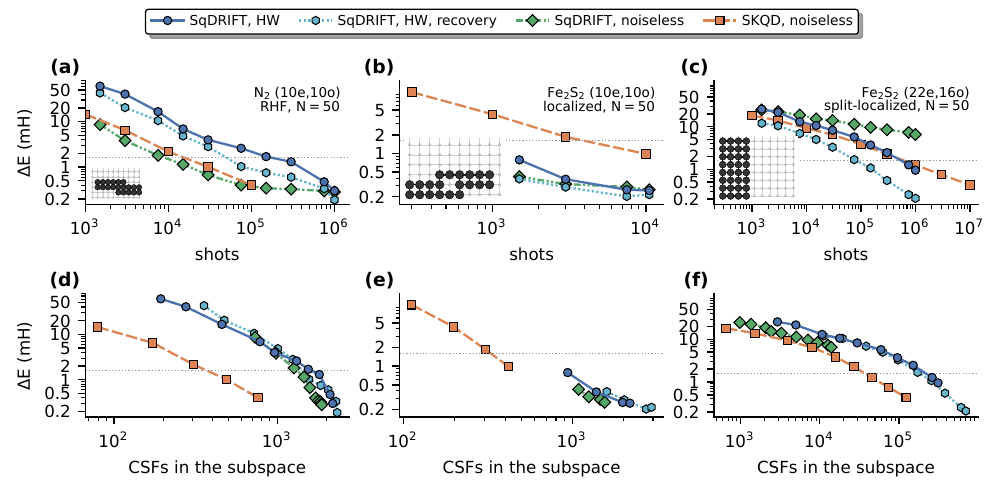}
  \caption{\label{fig:hardware}Spin-adapted QSCI on \texttt{ibm\_chicago}. Energy error relative to exact CASCI versus (a--c) number of measured shots and (d--f) singlet CSFs. SqDRIFT hardware data use electron-number filtering (HW) or configuration recovery (HW, recovery). Noiseless simulations use the same SqDRIFT circuits or SKQD ($K=16$), and we show their medians. (a,d) N$_2$ in RHF and (b,e) Fe$_2$S$_2$ in localized ROHF orbitals, both in CAS(10e,10o). (c,f) Fe$_2$S$_2$ in split-localized ROHF orbitals, CAS(22e,16o). Insets show the qubit layouts (Fig.~S9 of the SM). Dotted lines mark 1.6~mH.}
\end{figure*}

\textit{Iron--sulfur dimer.} For Fe$_2$S$_2$, the CSF solver improves accuracy both for a given subspace dimension and per shot (Figs.~\ref{fig:large_subspaces}b and~\ref{fig:samplers}b). From the same $3\times10^4$ SKQD shots, $8\times10^3$ singlet CSFs give an error of 6.4~mH, while $5\times10^4$ determinants of the $\alpha\times\beta$ product give 34.8~mH. Additionally, the $\alpha\times\beta$ product solution is strongly spin-contaminated, with $\langle\hat S^2\rangle=2.8$ (Table~S3 of the SM), even though we use a spin penalty that favors the singlet (Sec.~\ref{sec:compdetails}).

The dominant configurations of Fe$_2$S$_2$ have many open shells. Each measured spatial configuration contributes all CSFs of the target spin. The $\alpha\times\beta$ product includes a determinant only if both of its strings occur in the sample pool, possibly in different shots. It can therefore omit many spin couplings even when its total dimension is large (Fig.~\ref{fig:sqd_csf}c). In the example above, it contains only 2~\% of the $M_S=0$ determinants of the sampled configurations, although its dimension exceeds their number. Completing each configuration with all its determinants would restore the missing spin couplings, at the cost of including the other spin sectors as well (Sec.~\ref{sec:csf}).

The error of the CSF subspace decreases steadily with the number of shots, to 0.4~mH at $10^7$ SKQD shots, close to the result of sampling the exact ground state (Fig.~\ref{fig:samplers}b). The $\alpha\times\beta$ product of the SKQD samples does not converge over the range we studied. It remains spin-contaminated, and even at $10^6$ SKQD shots its error is comparable to that of the singlet CSFs at $10^3$ shots. The CSF space grows more slowly for SqDRIFT and gives a larger error at equal dimension (Fig.~\ref{fig:large_subspaces}b). It still gives lower errors than the $\alpha\times\beta$ product of the same samples.

Without the spin penalty, the $\alpha\times\beta$ product of Fe$_2$S$_2$ gives an apparently much lower energy error, by about an order of magnitude in localized orbitals of the CAS(10e,10o) (Figs.~S7 and~S8 of the SM). However, this solution is even more strongly spin-contaminated, and its energy lies close to that of the singlet only because the different spin states are close in energy (Sec.~S5\,F of the SM). A penalty can change the relative energies of the states available in a subspace, but it cannot supply the missing determinants.

\textit{Effect of localization.} In canonical ROHF orbitals the iron $3d$ functions extend over both centers, and the ground state spreads over far more configurations. From the same Krylov states, the CSF subspace then needs more CSFs and more shots, and its error at $10^6$ SKQD shots is 6.3~mH instead of 1.3~mH. It still converges, while the $\alpha\times\beta$ product of the SKQD samples remains more than 100~mH above the exact energy (Sec.~S4\,B of the SM).

\textit{Alternative selection procedures.} The SM also compares initial states and other sample sources (Secs.~S5\,C to S5\,E) and conventional selected CI (Sec.~S5\,G), all in the CAS(10e,10o). GeneralSCI~\cite{Prentice2023Modular,Prentice2023GeneralSCI} and configuration-based heat-bath CI~\cite{Ugandi2023Configuration}, which are both spin-adapted, reach the target accuracy in similar or smaller spaces. The selected CI solver of PySCF~\cite{Sun2020Recent} pairs selected strings, as in the $\alpha\times\beta$ product, and yields strongly spin-contaminated solutions for Fe$_2$S$_2$.

\subsection{SqDRIFT samples from quantum hardware}
\label{sec:hardware}

All curves in Fig.~\ref{fig:hardware} use the spin-adapted solver. We compare SqDRIFT measurements on \texttt{ibm\_chicago} with noiseless simulations of the same circuits and with noiseless SKQD. The upper panels compare errors at a fixed number of shots. This number counts all measured shots, also those with a wrong electron number, which we discard or repair (Sec.~\ref{sec:csf}). The lower panels show whether an advantage per shot persists at comparable subspace dimensions. At $10^6$ shots, the hardware error is close to that of the noiseless circuits for N$_2$, and well below it for Fe$_2$S$_2$ in the CAS(22e,16o), where the noise enlarges the subspace.

\textit{Circuit depth and usable measurements.} How much noise the samples carry depends mainly on the circuit depth, and the starting occupations determine how many gates we can omit before execution (Fig.~\ref{fig:gate_removal}). In CAS(10e,10o) of N$_2$, circuit simplification reduces the mean number of two-qubit gates from 687 to 202. The reduction is much larger in the localized iron orbitals of Fe$_2$S$_2$, where many terms only count electrons and can be omitted. Furthermore, the five orbitals of a given spin on each iron center are initially either all full or all empty. An excitation confined to one center therefore cannot act on the starting determinant. On average, only 21 of 227 two-qubit gates remain.

The fraction of shots with the correct total electron number is 37~\% for N$_2$ and 75~\% for Fe$_2$S$_2$. Expanding the latter to CAS(22e,16o) increases the mean two-qubit gate count to 216 and reduces this fraction to 24~\%. Requiring both $N_\alpha$ and $N_\beta$ to be correct would retain only 19~\% (Table~S8 of the SM). The additional usable shots have the correct total electron number but incorrect spin populations. They still define spatial configurations from which we can construct singlet CSFs.

\textit{Electron-number filtering.} We discard shots with an incorrect total electron number and construct singlet CSFs from the remaining spatial configurations. For N$_2$ at $10^6$ shots, the resulting error approaches that of noiseless SqDRIFT. For Fe$_2$S$_2$ in CAS(10e,10o), the errors are already comparable at 7\,500 shots. With fewer shots, discarding measurements has a larger effect. For example, at $7.5\times10^4$ shots for N$_2$ we obtain an error of 2.6~mH on hardware and 0.40~mH without noise. At comparable subspace dimensions the difference is much smaller (Fig.~\ref{fig:hardware}d).

The largest difference occurs for Fe$_2$S$_2$ in CAS(22e,16o). At $10^6$ shots the hardware error is 0.95~mH, compared with 6.5~mH for noiseless SqDRIFT and 1.3~mH for SKQD (Fig.~\ref{fig:hardware}c). The noiseless circuits repeatedly sample a small set of configurations, which yields only $1.4\times10^4$ singlet CSFs, while the hardware measurements yield $3.1\times10^5$. Where the dimensions overlap, the two SqDRIFT curves are close (Fig.~\ref{fig:hardware}f), so that the noise lowers the error per shot by enlarging the subspace.

A hardware measurement can therefore improve the energy per shot while increasing the classical cost. At fixed orbitals, adding configurations to a given CSF space cannot raise its lowest eigenvalue. With a finite number of shots, however, noise can also displace important configurations. The subspaces selected with and without noise need not contain one another, so the variational principle alone does not predict which will give the lower energy.

\textit{Configuration recovery.} Since the CSF subspace needs only the spatial configuration, shots with the correct total but wrong numbers of $\alpha$ and $\beta$ electrons enter without repair, so that the recovery only has to correct the electron number. Repairing shots with the wrong electron number reduces the N$_2$ error from 2.6 to 1.0~mH at $7.5\times10^4$ shots and to 0.19~mH at $10^6$ shots. For Fe$_2$S$_2$ in CAS(10e,10o), recovery halves the error at 1\,500 shots and has less effect with more shots. For the latter system 75~\% of the shots already pass the electron-number check.

For Fe$_2$S$_2$ in CAS(22e,16o), recovery uses the three quarters of shots discarded by filtering. It lowers the error by a factor of about two to five over the range studied, to 0.21~mH at $10^6$ shots. The two treatments give similar errors at comparable dimensions (Fig.~\ref{fig:hardware}f). Here too, much of the gain per shot comes from the larger subspace.

\begin{figure}
  \centering
  \includegraphics{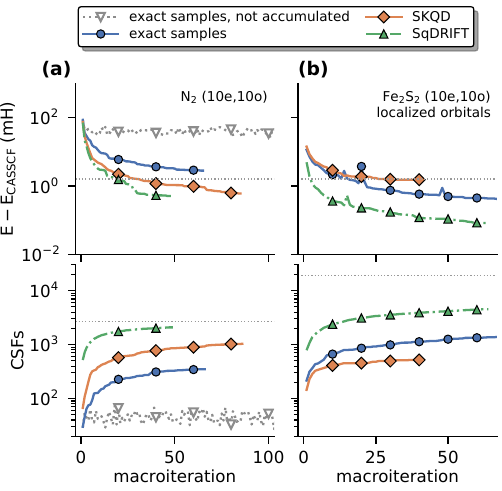}
  \caption{\label{fig:loops}Spin-adapted CASSCF in CAS(10e,10o) with 1\,000 shots per macroiteration for (a) N$_2$ and (b) Fe$_2$S$_2$ in localized orbitals. Top panels show energy errors relative to conventional CASSCF and bottom panels show CSF counts. The gray series uses only the current samples. All others accumulate configurations. Each curve shows one selected run, up to 100 macroiterations in (a) and 65 in (b). Section~S7 of the SM gives the selection rule and results for all seeds. Dotted lines mark 1.6~mH and the full singlet dimensions.}
\end{figure}

\subsection{Spin-adapted QSCI in the CASSCF procedure}
\label{sec:loops}

In CASSCF, the spin-adapted solver replaces the CI step of every macroiteration, and fluctuations in the sampled configurations affect the energies and RDMs that determine the next orbital rotation (Sec.~\ref{sec:loopmethods}). We therefore investigate whether retaining configurations from previous macroiterations stabilizes the orbital optimization.

We use conventional CASSCF in OpenMolcas as the reference for noiseless simulations in CAS(10e,10o). Replacing the internal CI solver by an external exact solver reproduces the final energies and macroiteration counts, including for state-averaged calculations. This test checks the transfer of the Hamiltonian, energies and RDMs independently of the sampling procedure.

\textit{Accumulation of configurations.} Figure~\ref{fig:loops} shows the energy error and the number of CSFs over the macroiterations. At each macroiteration for N$_2$, we sample the exact ground state of the current active-space Hamiltonian. We either use only the current shots or retain all previously observed configurations and construct their CSFs in the current orbitals. Sampling the exact state removes errors in state preparation from this comparison. Each call still uses only 1\,000 shots and a configuration with a small weight may appear in one macroiteration and disappear in the next.

Without accumulation the solver repeatedly finds the same dominant configurations, giving about 40 CSFs (Fig.~\ref{fig:loops}a). None of the three runs converges in 200 macroiterations, and the final errors are almost 40~mH above conventional CASSCF (Table~S9 of the SM). Accumulation expands the subspace to about 300 CSFs and all three runs converge in 47--65 macroiterations with errors of 2.8--3.7~mH. We use accumulation below.

\textit{Choice of sampler.} For N$_2$, the median final error falls from 3.71~mH for exact-state sampling to 0.61~mH for SKQD and 0.51~mH for SqDRIFT. As in Sec.~\ref{sec:fixed}, time evolution explores more configurations. The median final subspaces contain 1\,035 CSFs for SKQD and 2\,087 for SqDRIFT, or 39~\% and 79~\% of the full singlet space of $A_g$ symmetry.

For Fe$_2$S$_2$ all three methods give median final errors below 1.6~mH. SKQD yields 1.26~mH with 622 CSFs, exact-state sampling 0.37~mH with 1\,485 CSFs and SqDRIFT 0.079~mH with 4\,909 CSFs. These are medians over three runs. Figure~\ref{fig:loops}b shows individual runs.

For both systems, SqDRIFT gives the lowest median final error and the largest accumulated subspace. For Fe$_2$S$_2$ this subspace contains 25~\% of the singlet CSFs, compared with 3~\% for SKQD. As in the fixed-orbital comparisons, the smaller error for a given sampling budget per macroiteration can require a larger diagonalization. The total number of measurements also depends on the number of macroiterations. In Fe$_2$S$_2$ the median is 75 for SqDRIFT and 49 for SKQD. Increasing the SKQD budget to 3\,000 shots per macroiteration reduces the median to 35, with a final error of 1.10~mH (Table~S9 of the SM).

For excited states of N$_2$, we obtain convergence in state-specific and state-averaged calculations when the SKQD initial determinants have sufficient overlap with all targeted states. We leave a systematic investigation of excited states to future work. Section~S3 of the SM gives further examples of the OpenMolcas interface with determinant-based QSCI, VQE and VarQITE.

\begin{figure}
  \includegraphics[width=\columnwidth]{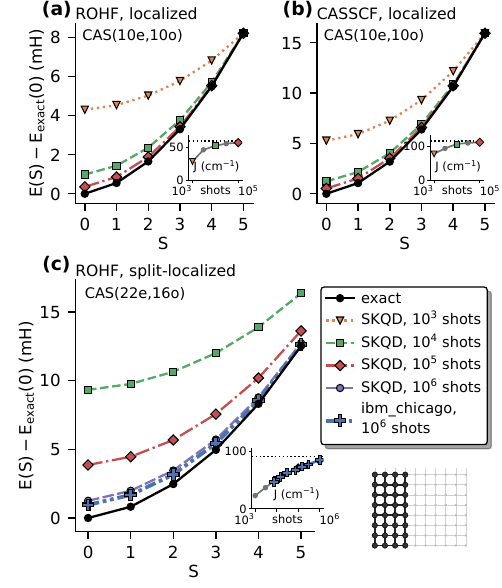}
  \caption{\label{fig:ladder}Spin ladders of Fe$_2$S$_2$ relative to the exact singlet energy in each orbital basis. For each number of shots, a common set of spatial configurations yields the six energies for $S=0,\ldots,5$. (a,b) CAS(10e,10o) in localized ROHF and localized conventional CASSCF orbitals, respectively. (c) CAS(22e,16o) in split-localized ROHF orbitals. SKQD curves show median energies. The hardware curve in (c) uses electron-number filtering of $10^6$ SqDRIFT shots on \texttt{ibm\_chicago}. The diagram below the legend shows the 32-qubit region (Fig.~S9d of the SM). Insets show $J$ against the number of shots. Dotted lines indicate the CASCI (a,c) or conventional CASSCF (b) reference.}
\end{figure}

\subsection{Spin ladder and exchange coupling from one set of samples}
\label{sec:ladder}

Since the open shells of a configuration can be coupled to different total spins (Sec.~\ref{sec:csf}), a single set of sampled spatial configurations gives access to the spin ladder of Fe$_2$S$_2$ without additional measurements (Fig.~\ref{fig:ladder}). We construct a separate CSF basis for each $S=0,\ldots,5$ from the common configurations and compute its lowest eigenvalue. The relative energies determine the magnetic exchange coupling between the two iron centers~\cite{Sharma2014Low,Dobrautz2021Spin}. This coupling governs the magnetic response of the cluster and can be inferred experimentally from the temperature dependence of the magnetic susceptibility~\cite{Gillum1976Synthetic}.

For the Heisenberg Hamiltonian $\hat H=2J\,\hat{\mathbf S}_A\cdot\hat{\mathbf S}_B$, the relative energies satisfy
\begin{equation}
  E(S)-E(0)=J\,S(S+1).
\end{equation}
We estimate the exchange coupling $J$ from the slope of a linear fit of $E(S)-E(0)$ against $S(S+1)$ with a free intercept.

\textit{One sample set for six spin sectors.} In CAS(10e,10o) with localized ROHF orbitals, SKQD starts from the open-shell determinant with $M_S=0$. The largest error in Fig.~\ref{fig:ladder}a occurs for the singlet and decreases with increasing $S$. The ten singly occupied orbitals admit just one $S=5$ CSF, so that this level is exact once the configuration is sampled.

The larger error in the singlet energy compresses the spin ladder and leads to an underestimate of $J$. Increasing the number of SKQD shots from $10^3$ to $10^5$ raises $J$ from 28.6 to 57.5~cm$^{-1}$, approaching the CASCI value of 60.1~cm$^{-1}$. SqDRIFT explores a broader range of configurations in these orbitals (Fig.~\ref{fig:hardware}e) and reaches 55.5~cm$^{-1}$ at $10^3$ shots (Table~S13 of the SM).

As a comparison, we start SKQD separately from a spin-adapted CSF for each $S=0,\ldots,4$. At $10^5$ shots per sector this improves the $S=1,2,3$ energies, but changes $J$ from 57.5 to just 58.3~cm$^{-1}$ at five times the total number of shots (Table~S14 of the SM).

\textit{Effect of orbital optimization.} In CAS(10e,10o), orbital relaxation nearly doubles $J$, from 60.1~cm$^{-1}$ in CASCI with ROHF orbitals to 116.7~cm$^{-1}$ in conventional CASSCF. Earlier studies also found a strong dependence of iron--sulfur spin ladders on orbital optimization~\cite{Dobrautz2021Spin,MejutoZaera2022Effect}.

To isolate the error from sampling, we first keep the converged orbitals of conventional CASSCF fixed. After localization within the active space, $10^5$ SKQD shots give $J=112.8$~cm$^{-1}$ (Fig.~\ref{fig:ladder}b). In the natural orbitals of the CASSCF singlet ground state, both SKQD and SqDRIFT reproduce the reference to within 0.3~cm$^{-1}$ with $10^4$ shots (Table~S13 of the SM).

Using the final orbitals and accumulated configurations of Sec.~\ref{sec:loops}, we obtain $J=115.4$--$116.2$~cm$^{-1}$ with SqDRIFT across three runs, within about 1~\% of the conventional CASSCF value. Exact-state sampling gives 108--112~cm$^{-1}$ and SKQD gives 98--100~cm$^{-1}$. In these calculations the sampling affects both the orbitals obtained during CASSCF and the configurations available for the final spin ladder. The largest accumulated subspaces, obtained with SqDRIFT, give both the smallest singlet energy errors and the closest agreement with the conventional exchange coupling.

\textit{Exchange coupling from hardware.} The bridging sulfur orbitals mediate exchange between the iron centers. Including them in CAS(22e,16o) increases the fixed-orbital CASCI coupling from 60.1 to 91.6~cm$^{-1}$. We use split-localized ROHF orbitals for this comparison. The $J$ obtained from the sampled configurations again approaches the reference from below, but needs more shots than in the CAS(10e,10o). Noiseless SKQD gives $J=71.3$ and 83.8~cm$^{-1}$ at $10^5$ and $10^6$ shots, respectively (Fig.~\ref{fig:ladder}c).

From the same $10^6$ SqDRIFT shots used for electron-number filtering in Sec.~\ref{sec:hardware}, we obtain $J=85.3$~cm$^{-1}$, about 7~\% below CASCI. The larger error at low spin compresses the ladder even though the absolute errors are small (Sec.~S8 of the SM). Across three noiseless sample sets from the same circuits we obtain $J=58$--$60$~cm$^{-1}$. The hardware calculation uses a much larger space of configurations (Sec.~\ref{sec:hardware}). All six energies lie within 1~mH of their respective CASCI values.

\section{Conclusions}
\label{sec:conclusion}

Quantum-selected configuration interaction, also known as sample-based quantum diagonalization, prepares
and measures a quantum state and diagonalizes the Hamiltonian classically in the subspace spanned by the measured
Slater determinants. This yields variational energies and exact RDMs within this subspace,
so that the quantum device only has to provide the important configurations. These measured determinants are,
however, not eigenfunctions of the total spin, and a recent analysis of published QSCI calculations of
iron--sulfur clusters found strongly spin-mixed states~\cite{Vitale2026Which}. In this work we develop a fully spin-adapted QSCI, in which the sampled
determinants define spatial configurations, the subspace consists of all CSFs of the
targeted spin on these configurations, and the Hamiltonian is diagonalized directly in these CSFs. For this
diagonalization we developed the GUGA subspace solver~\cite{Dobrautz2026GUGASubspace}, a standalone solver based on
the highly optimized GUGA implementation of NECI~\cite{Guther2020NECI,Dobrautz2019Efficient}.
A spin-adapted orbital optimization proved important for the magnetic couplings of transition-metal
clusters~\cite{Dobrautz2021Spin,MejutoZaera2022Effect}. We therefore use the spin-adapted solver in the
orbital optimization of CASSCF calculations, for which we connected
OpenMolcas~\cite{FdezGalvan2019OpenMolcas,LiManni2023OpenMolcas} to quantum active-space solvers. Our open-source
package \texttt{omq}~\cite{Dobrautz2026omq} provides sample-based solvers, VQE
and variational imaginary-time evolution, and runs as a solver server that communicates with OpenMolcas
through a new socket connection~\cite{Dobrautz2026OpenMolcasSocket}, based on the work by Battaglia
et al.~\cite{Battaglia2024General}. The GUGA subspace solver, \texttt{omq}, the changes to OpenMolcas and the data of
this work are openly available~\cite{Dobrautz2026GUGASubspace,Dobrautz2026omq,Dobrautz2026OpenMolcasSocket,Brunander2026Data}.

We apply the spin-adapted solver to samples of time-evolved states, from SKQD~\cite{Yu2025Quantum} and its
randomized variant SqDRIFT~\cite{Piccinelli2025Quantum},
including SqDRIFT samples measured on the IBM quantum processor \texttt{ibm\_chicago}. We study the nitrogen dimer and the iron--sulfur dimer
[Fe$_2$S$_2$(SCH$_3$)$_4$]$^{2-}$, in active spaces of up to about 70 million determinants. For the iron--sulfur dimer, whose RHF determinant has
almost no weight in the ground state, the time evolution starts from an open-shell determinant with the $\alpha$ and
$\beta$ electrons on different iron atoms. In CASCI calculations at fixed orbitals, we compare the CSF
subspace with the $\alpha\times\beta$ product of the same samples, i.e., the Cartesian product of all sampled
$\alpha$ and $\beta$ strings commonly used in determinant-based QSCI. For SKQD samples of N$_2$, the CSF subspace is up to 34
times smaller at equal error but needs more shots. For the iron--sulfur dimer, the CSF subspace stays spin-pure and keeps improving with
the number of shots, whereas the $\alpha\times\beta$ product remains spin-contaminated. The orbital basis decides how compact the sampled
subspace of the iron--sulfur dimer is. In localized orbitals the ground state spreads over few configurations, while in
canonical orbitals the same sample sources need far more CSFs and shots. For N$_2$, SKQD samples reach lower errors
with the same number of shots than samples of the exact ground state, which mostly repeat the dominant
configurations.

On \texttt{ibm\_chicago}, we ran SqDRIFT
circuits on up to 32 qubits. We find that hardware noise mainly adds further configurations, which enlarge the CSF
subspace. With enough shots, the measured samples reach the errors of noiseless samples of the same
circuits, and in the CAS(22e,16o) fall below them. Since the open shells of a configuration can be coupled to
different total spins $S$, we construct the CSF subspace of every $S$ on the configurations of one set of samples.
Diagonalizing the Hamiltonian in each of these subspaces gives the spin ladder and from it the exchange coupling $J$.
In localized orbitals of the CAS(10e,10o), SqDRIFT samples, which spread over more configurations, give $J$ close to
the CASCI value already from $10^3$ shots.
For the iron--sulfur dimer in the CAS(22e,16o), the samples measured on \texttt{ibm\_chicago} give
$J=85$~cm$^{-1}$, close to the CASCI value of 91.6~cm$^{-1}$, and every level of their ladder lies within 1~mH of
the exact one. In CASSCF with our spin-adapted QSCI, accumulating the sampled configurations over the macroiterations
stabilizes the orbital optimization. The orbital optimization nearly doubles $J$ of the iron--sulfur
dimer in the CAS(10e,10o), and with SqDRIFT samples the spin ladder of the final subspace reproduces the
conventional CASSCF value of $J$ to about 1~\%.

In future work we will apply the spin-adapted solver to larger iron--sulfur clusters, with active spaces chosen, e.g.,
from machine-learned orbital entropies~\cite{Akbar2026Machine}. We will also run CASSCF with samples from quantum hardware, to study how the
noise affects the RDMs and the orbital optimization, where the electron density can serve as a fidelity
witness~\cite{Skogh2024Electron}. The spin-adapted solver captures the static correlation within the active
space. We plan to combine it with the transcorrelated method, which includes dynamic correlation through the
Hamiltonian itself~\cite{Boys1969Determination,TenNo2000Feasible,Cohen2019Similarity,Baiardi2020Transcorrelated,Dobrautz2022Performance,Haupt2023Optimizing}
and has already improved the accuracy of quantum computations for the Hubbard
model~\cite{McArdle2020Improving,Sokolov2023Orders} and for molecules in small basis
sets~\cite{Motta2020Quantum,Kumar2022Quantum,Dobrautz2024Toward,Magnusson2024Towards}.
The cost of the transcorrelated method in fault-tolerant quantum algorithms has been analyzed as well~\cite{Uvarov2026Accuracy,Hong2026Wavefunction}.
SQD has recently been extended to non-Hermitian transcorrelated Hamiltonians, which can also make the diagonalized subspace
more compact~\cite{Ricci2026Sample}.

\section*{Supplementary Material}

The SM describes the GUGA subspace solver and the connection of OpenMolcas to external active-space solvers. It contains CASSCF calculations of N$_2$ with determinant-based QSCI and variational
solvers. For the CASCI comparisons it
gives further computational details and results, including canonical ROHF orbitals, all sample sources and a
comparison with conventional selected CI, and the details of the hardware runs. It also lists the results, inputs and options of all CASSCF calculations
and the exchange couplings from SKQD and SqDRIFT samples.

\begin{acknowledgments}
We thank Andreas Kn\"upfer from the scientific computing core department of CASUS for help with the setup of and access to
the virtual machines and computing resources used in this work.
We acknowledge funding from the German Federal Ministry of Research, Technology and Space (BMFTR) under the research
program Quantensysteme and funding measure Quantum Futur 3 for project No. 13N17229 as well as the Helmholtz
Association via the Initiative and Networking Fund for projects No. VH-NG-21-08 under the Helmholtz Investigator
program as well as Projects KA-QUS-02 (qFLOW) and KA-QUS-03 (QT-Batt) under the Helmholtz Quantum Use case call.
We gratefully acknowledge the computing time made available to us on the high-performance computers
Noctua~2~\cite{bauer2024noctua2} and Otus~\cite{ehtesabi2025otus} at the NHR Center Paderborn Center for Parallel
Computing (PC2) (projects hpc-prf-qehpc and hpc-prf-nniap). PC2 is jointly supported by the Federal Ministry of
Research, Technology and Space of Germany and the state governments participating in the National High-Performance
Computing (NHR) joint funding program (www.nhr-verein.de/en/our-partners). We acknowledge the use of IBM Quantum
services for this work. The views expressed are those of the authors, and do not reflect the official policy or
position of IBM or the IBM Quantum team.
\end{acknowledgments}

\section*{Use of Generative AI}
During the preparation of this work, the authors used Claude Code (Anthropic, Claude Opus models) to write code, to run
and analyze calculations and to draft text and figures. The authors also used OpenAI Codex to revise the manuscript and check numerical results against the data archive. After using these tools, the authors reviewed and edited the
content as needed and take full responsibility for the content of the publication.

\section*{Author Declarations}
\subsection*{Conflict of Interest}
The authors have no conflicts to disclose.

\subsection*{Author Contributions}
\textbf{Hampus Brunander:} Data curation (equal); Formal analysis (equal); Investigation (equal); Software (equal);
Visualization (lead); Writing -- original draft (equal); Writing -- review \& editing (equal).
\textbf{Emanuele Ricci:} Data curation (equal); Formal analysis (equal); Investigation (equal); Software (equal);
Visualization (supporting); Writing -- original draft (equal); Writing -- review \& editing (equal).
\textbf{Werner Dobrautz:} Conceptualization (lead); Funding acquisition (lead); Methodology (lead); Project
administration (lead); Resources (lead); Software (equal); Supervision (lead); Writing -- original draft (equal);
Writing -- review \& editing (equal).

\section*{Data Availability}
The data that support the findings of this study are openly available in Zenodo~\cite{Brunander2026Data}. The code of
\texttt{omq}, of the GUGA subspace solver and of the changes to OpenMolcas is openly available as
well~\cite{Dobrautz2026omq,Dobrautz2026GUGASubspace,Dobrautz2026OpenMolcasSocket}.

\bibliographystyle{aipnum4-2}
\bibliography{references}

\begin{thebibliography}{136}%
\makeatletter
\providecommand \@ifxundefined [1]{%
 \@ifx{#1\undefined}
}%
\providecommand \@ifnum [1]{%
 \ifnum #1\expandafter \@firstoftwo
 \else \expandafter \@secondoftwo
 \fi
}%
\providecommand \@ifx [1]{%
 \ifx #1\expandafter \@firstoftwo
 \else \expandafter \@secondoftwo
 \fi
}%
\providecommand \natexlab [1]{#1}%
\providecommand \enquote  [1]{``#1''}%
\providecommand \bibnamefont  [1]{#1}%
\providecommand \bibfnamefont [1]{#1}%
\providecommand \citenamefont [1]{#1}%
\providecommand \href@noop [0]{\@secondoftwo}%
\providecommand \href [0]{\begingroup \@sanitize@url \@href}%
\providecommand \@href[1]{\@@startlink{#1}\@@href}%
\providecommand \@@href[1]{\endgroup#1\@@endlink}%
\providecommand \@sanitize@url [0]{\catcode `\\12\catcode `\$12\catcode
  `\&12\catcode `\#12\catcode `\^12\catcode `\_12\catcode `\%12\relax}%
\providecommand \@@startlink[1]{}%
\providecommand \@@endlink[0]{}%
\providecommand \url  [0]{\begingroup\@sanitize@url \@url }%
\providecommand \@url [1]{\endgroup\@href {#1}{\urlprefix }}%
\providecommand \urlprefix  [0]{URL }%
\providecommand \Eprint [0]{\href }%
\providecommand \doibase [0]{https://doi.org/}%
\providecommand \selectlanguage [0]{\@gobble}%
\providecommand \bibinfo  [0]{\@secondoftwo}%
\providecommand \bibfield  [0]{\@secondoftwo}%
\providecommand \translation [1]{[#1]}%
\providecommand \BibitemOpen [0]{}%
\providecommand \bibitemStop [0]{}%
\providecommand \bibitemNoStop [0]{.\EOS\space}%
\providecommand \EOS [0]{\spacefactor3000\relax}%
\providecommand \BibitemShut  [1]{\csname bibitem#1\endcsname}%
\let\auto@bib@innerbib\@empty
\bibitem [{\citenamefont {Li}\ \emph {et~al.}(2019{\natexlab{a}})\citenamefont
  {Li}, \citenamefont {Guo}, \citenamefont {Sun},\ and\ \citenamefont
  {Chan}}]{Li2019ElectronicLandscape}%
  \BibitemOpen
  \bibfield  {author} {\bibinfo {author} {\bibfnamefont {Z.}~\bibnamefont
  {Li}}, \bibinfo {author} {\bibfnamefont {S.}~\bibnamefont {Guo}}, \bibinfo
  {author} {\bibfnamefont {Q.}~\bibnamefont {Sun}},\ and\ \bibinfo {author}
  {\bibfnamefont {G.~K.-L.}\ \bibnamefont {Chan}},\ }\href
  {https://doi.org/10.1038/s41557-019-0337-3} {\bibfield  {journal} {\bibinfo
  {journal} {Nat. Chem.}\ }\textbf {\bibinfo {volume} {11}},\ \bibinfo {pages}
  {1026} (\bibinfo {year} {2019}{\natexlab{a}})}\BibitemShut {NoStop}%
\bibitem [{\citenamefont {Li}\ \emph {et~al.}(2019{\natexlab{b}})\citenamefont
  {Li}, \citenamefont {Li}, \citenamefont {Dattani}, \citenamefont {Umrigar},\
  and\ \citenamefont {Chan}}]{Li2019Electronic}%
  \BibitemOpen
  \bibfield  {author} {\bibinfo {author} {\bibfnamefont {Z.}~\bibnamefont
  {Li}}, \bibinfo {author} {\bibfnamefont {J.}~\bibnamefont {Li}}, \bibinfo
  {author} {\bibfnamefont {N.~S.}\ \bibnamefont {Dattani}}, \bibinfo {author}
  {\bibfnamefont {C.~J.}\ \bibnamefont {Umrigar}},\ and\ \bibinfo {author}
  {\bibfnamefont {G.~K.-L.}\ \bibnamefont {Chan}},\ }\href
  {https://doi.org/10.1063/1.5063376} {\bibfield  {journal} {\bibinfo
  {journal} {J. Chem. Phys.}\ }\textbf {\bibinfo {volume} {150}},\ \bibinfo
  {pages} {024302} (\bibinfo {year} {2019}{\natexlab{b}})}\BibitemShut
  {NoStop}%
\bibitem [{\citenamefont {Kurashige}, \citenamefont {Chan},\ and\ \citenamefont
  {Yanai}(2013)}]{Kurashige2013Entangled}%
  \BibitemOpen
  \bibfield  {author} {\bibinfo {author} {\bibfnamefont {Y.}~\bibnamefont
  {Kurashige}}, \bibinfo {author} {\bibfnamefont {G.~K.-L.}\ \bibnamefont
  {Chan}},\ and\ \bibinfo {author} {\bibfnamefont {T.}~\bibnamefont {Yanai}},\
  }\href {https://doi.org/10.1038/nchem.1677} {\bibfield  {journal} {\bibinfo
  {journal} {Nat. Chem.}\ }\textbf {\bibinfo {volume} {5}},\ \bibinfo {pages}
  {660} (\bibinfo {year} {2013})}\BibitemShut {NoStop}%
\bibitem [{\citenamefont {Noodleman}\ and\ \citenamefont
  {Baerends}(1984)}]{Noodleman1984Electronic}%
  \BibitemOpen
  \bibfield  {author} {\bibinfo {author} {\bibfnamefont {L.}~\bibnamefont
  {Noodleman}}\ and\ \bibinfo {author} {\bibfnamefont {E.~J.}\ \bibnamefont
  {Baerends}},\ }\href {https://doi.org/10.1021/ja00320a017} {\bibfield
  {journal} {\bibinfo  {journal} {J. Am. Chem. Soc.}\ }\textbf {\bibinfo
  {volume} {106}},\ \bibinfo {pages} {2316} (\bibinfo {year}
  {1984})}\BibitemShut {NoStop}%
\bibitem [{\citenamefont {Noodleman}\ \emph {et~al.}(1995)\citenamefont
  {Noodleman}, \citenamefont {Peng}, \citenamefont {Case},\ and\ \citenamefont
  {Mouesca}}]{Noodleman1995Orbital}%
  \BibitemOpen
  \bibfield  {author} {\bibinfo {author} {\bibfnamefont {L.}~\bibnamefont
  {Noodleman}}, \bibinfo {author} {\bibfnamefont {C.~Y.}\ \bibnamefont {Peng}},
  \bibinfo {author} {\bibfnamefont {D.~A.}\ \bibnamefont {Case}},\ and\
  \bibinfo {author} {\bibfnamefont {J.-M.}\ \bibnamefont {Mouesca}},\ }\href
  {https://doi.org/10.1016/0010-8545(95)07011-L} {\bibfield  {journal}
  {\bibinfo  {journal} {Coord. Chem. Rev.}\ }\textbf {\bibinfo {volume}
  {144}},\ \bibinfo {pages} {199} (\bibinfo {year} {1995})}\BibitemShut
  {NoStop}%
\bibitem [{\citenamefont {Sharma}\ \emph {et~al.}(2014)\citenamefont {Sharma},
  \citenamefont {Sivalingam}, \citenamefont {Neese},\ and\ \citenamefont
  {Chan}}]{Sharma2014Low}%
  \BibitemOpen
  \bibfield  {author} {\bibinfo {author} {\bibfnamefont {S.}~\bibnamefont
  {Sharma}}, \bibinfo {author} {\bibfnamefont {K.}~\bibnamefont {Sivalingam}},
  \bibinfo {author} {\bibfnamefont {F.}~\bibnamefont {Neese}},\ and\ \bibinfo
  {author} {\bibfnamefont {G.~K.-L.}\ \bibnamefont {Chan}},\ }\href
  {https://doi.org/10.1038/nchem.2041} {\bibfield  {journal} {\bibinfo
  {journal} {Nat. Chem.}\ }\textbf {\bibinfo {volume} {6}},\ \bibinfo {pages}
  {927} (\bibinfo {year} {2014})}\BibitemShut {NoStop}%
\bibitem [{\citenamefont {Reiher}\ \emph {et~al.}(2017)\citenamefont {Reiher},
  \citenamefont {Wiebe}, \citenamefont {Svore}, \citenamefont {Wecker},\ and\
  \citenamefont {Troyer}}]{Reiher2017Elucidating}%
  \BibitemOpen
  \bibfield  {author} {\bibinfo {author} {\bibfnamefont {M.}~\bibnamefont
  {Reiher}}, \bibinfo {author} {\bibfnamefont {N.}~\bibnamefont {Wiebe}},
  \bibinfo {author} {\bibfnamefont {K.~M.}\ \bibnamefont {Svore}}, \bibinfo
  {author} {\bibfnamefont {D.}~\bibnamefont {Wecker}},\ and\ \bibinfo {author}
  {\bibfnamefont {M.}~\bibnamefont {Troyer}},\ }\href
  {https://doi.org/10.1073/pnas.1619152114} {\bibfield  {journal} {\bibinfo
  {journal} {Proc. Natl. Acad. Sci. U.S.A.}\ }\textbf {\bibinfo {volume}
  {114}},\ \bibinfo {pages} {7555} (\bibinfo {year} {2017})}\BibitemShut
  {NoStop}%
\bibitem [{\citenamefont {Cao}\ \emph {et~al.}(2019)\citenamefont {Cao},
  \citenamefont {Romero}, \citenamefont {Olson}, \citenamefont {Degroote},
  \citenamefont {Johnson}, \citenamefont {Kieferová}, \citenamefont
  {Kivlichan}, \citenamefont {Menke}, \citenamefont {Peropadre}, \citenamefont
  {Sawaya}, \citenamefont {Sim}, \citenamefont {Veis},\ and\ \citenamefont
  {Aspuru-Guzik}}]{Cao2019Quantum}%
  \BibitemOpen
  \bibfield  {author} {\bibinfo {author} {\bibfnamefont {Y.}~\bibnamefont
  {Cao}}, \bibinfo {author} {\bibfnamefont {J.}~\bibnamefont {Romero}},
  \bibinfo {author} {\bibfnamefont {J.~P.}\ \bibnamefont {Olson}}, \bibinfo
  {author} {\bibfnamefont {M.}~\bibnamefont {Degroote}}, \bibinfo {author}
  {\bibfnamefont {P.~D.}\ \bibnamefont {Johnson}}, \bibinfo {author}
  {\bibfnamefont {M.}~\bibnamefont {Kieferová}}, \bibinfo {author}
  {\bibfnamefont {I.~D.}\ \bibnamefont {Kivlichan}}, \bibinfo {author}
  {\bibfnamefont {T.}~\bibnamefont {Menke}}, \bibinfo {author} {\bibfnamefont
  {B.}~\bibnamefont {Peropadre}}, \bibinfo {author} {\bibfnamefont {N.~P.~D.}\
  \bibnamefont {Sawaya}}, \bibinfo {author} {\bibfnamefont {S.}~\bibnamefont
  {Sim}}, \bibinfo {author} {\bibfnamefont {L.}~\bibnamefont {Veis}},\ and\
  \bibinfo {author} {\bibfnamefont {A.}~\bibnamefont {Aspuru-Guzik}},\ }\href
  {https://doi.org/10.1021/acs.chemrev.8b00803} {\bibfield  {journal} {\bibinfo
   {journal} {Chem. Rev.}\ }\textbf {\bibinfo {volume} {119}},\ \bibinfo
  {pages} {10856} (\bibinfo {year} {2019})}\BibitemShut {NoStop}%
\bibitem [{\citenamefont {Bauer}\ \emph {et~al.}(2020)\citenamefont {Bauer},
  \citenamefont {Bravyi}, \citenamefont {Motta},\ and\ \citenamefont
  {Chan}}]{Bauer2020Quantum}%
  \BibitemOpen
  \bibfield  {author} {\bibinfo {author} {\bibfnamefont {B.}~\bibnamefont
  {Bauer}}, \bibinfo {author} {\bibfnamefont {S.}~\bibnamefont {Bravyi}},
  \bibinfo {author} {\bibfnamefont {M.}~\bibnamefont {Motta}},\ and\ \bibinfo
  {author} {\bibfnamefont {G.~K.-L.}\ \bibnamefont {Chan}},\ }\href
  {https://doi.org/10.1021/acs.chemrev.9b00829} {\bibfield  {journal} {\bibinfo
   {journal} {Chem. Rev.}\ }\textbf {\bibinfo {volume} {120}},\ \bibinfo
  {pages} {12685} (\bibinfo {year} {2020})}\BibitemShut {NoStop}%
\bibitem [{\citenamefont {McArdle}\ \emph {et~al.}(2020)\citenamefont
  {McArdle}, \citenamefont {Endo}, \citenamefont {Aspuru-Guzik}, \citenamefont
  {Benjamin},\ and\ \citenamefont {Yuan}}]{McArdle2020Quantum}%
  \BibitemOpen
  \bibfield  {author} {\bibinfo {author} {\bibfnamefont {S.}~\bibnamefont
  {McArdle}}, \bibinfo {author} {\bibfnamefont {S.}~\bibnamefont {Endo}},
  \bibinfo {author} {\bibfnamefont {A.}~\bibnamefont {Aspuru-Guzik}}, \bibinfo
  {author} {\bibfnamefont {S.~C.}\ \bibnamefont {Benjamin}},\ and\ \bibinfo
  {author} {\bibfnamefont {X.}~\bibnamefont {Yuan}},\ }\href
  {https://doi.org/10.1103/RevModPhys.92.015003} {\bibfield  {journal}
  {\bibinfo  {journal} {Rev. Mod. Phys.}\ }\textbf {\bibinfo {volume} {92}},\
  \bibinfo {pages} {015003} (\bibinfo {year} {2020})}\BibitemShut {NoStop}%
\bibitem [{\citenamefont {Peruzzo}\ \emph {et~al.}(2014)\citenamefont
  {Peruzzo}, \citenamefont {McClean}, \citenamefont {Shadbolt}, \citenamefont
  {Yung}, \citenamefont {Zhou}, \citenamefont {Love}, \citenamefont
  {Aspuru-Guzik},\ and\ \citenamefont {O'Brien}}]{Peruzzo2014Variational}%
  \BibitemOpen
  \bibfield  {author} {\bibinfo {author} {\bibfnamefont {A.}~\bibnamefont
  {Peruzzo}}, \bibinfo {author} {\bibfnamefont {J.}~\bibnamefont {McClean}},
  \bibinfo {author} {\bibfnamefont {P.}~\bibnamefont {Shadbolt}}, \bibinfo
  {author} {\bibfnamefont {M.-H.}\ \bibnamefont {Yung}}, \bibinfo {author}
  {\bibfnamefont {X.-Q.}\ \bibnamefont {Zhou}}, \bibinfo {author}
  {\bibfnamefont {P.~J.}\ \bibnamefont {Love}}, \bibinfo {author}
  {\bibfnamefont {A.}~\bibnamefont {Aspuru-Guzik}},\ and\ \bibinfo {author}
  {\bibfnamefont {J.~L.}\ \bibnamefont {O'Brien}},\ }\href
  {https://doi.org/10.1038/ncomms5213} {\bibfield  {journal} {\bibinfo
  {journal} {Nat. Commun.}\ }\textbf {\bibinfo {volume} {5}},\ \bibinfo {pages}
  {4213} (\bibinfo {year} {2014})}\BibitemShut {NoStop}%
\bibitem [{\citenamefont {McClean}\ \emph {et~al.}(2016)\citenamefont
  {McClean}, \citenamefont {Romero}, \citenamefont {Babbush},\ and\
  \citenamefont {Aspuru-Guzik}}]{McClean2016Theory}%
  \BibitemOpen
  \bibfield  {author} {\bibinfo {author} {\bibfnamefont {J.~R.}\ \bibnamefont
  {McClean}}, \bibinfo {author} {\bibfnamefont {J.}~\bibnamefont {Romero}},
  \bibinfo {author} {\bibfnamefont {R.}~\bibnamefont {Babbush}},\ and\ \bibinfo
  {author} {\bibfnamefont {A.}~\bibnamefont {Aspuru-Guzik}},\ }\href
  {https://doi.org/10.1088/1367-2630/18/2/023023} {\bibfield  {journal}
  {\bibinfo  {journal} {New J. Phys.}\ }\textbf {\bibinfo {volume} {18}},\
  \bibinfo {pages} {023023} (\bibinfo {year} {2016})}\BibitemShut {NoStop}%
\bibitem [{\citenamefont {Cerezo}\ \emph {et~al.}(2021)\citenamefont {Cerezo},
  \citenamefont {Arrasmith}, \citenamefont {Babbush}, \citenamefont {Benjamin},
  \citenamefont {Endo}, \citenamefont {Fujii}, \citenamefont {McClean},
  \citenamefont {Mitarai}, \citenamefont {Yuan}, \citenamefont {Cincio},\ and\
  \citenamefont {Coles}}]{Cerezo2021Variational}%
  \BibitemOpen
  \bibfield  {author} {\bibinfo {author} {\bibfnamefont {M.}~\bibnamefont
  {Cerezo}}, \bibinfo {author} {\bibfnamefont {A.}~\bibnamefont {Arrasmith}},
  \bibinfo {author} {\bibfnamefont {R.}~\bibnamefont {Babbush}}, \bibinfo
  {author} {\bibfnamefont {S.~C.}\ \bibnamefont {Benjamin}}, \bibinfo {author}
  {\bibfnamefont {S.}~\bibnamefont {Endo}}, \bibinfo {author} {\bibfnamefont
  {K.}~\bibnamefont {Fujii}}, \bibinfo {author} {\bibfnamefont {J.~R.}\
  \bibnamefont {McClean}}, \bibinfo {author} {\bibfnamefont {K.}~\bibnamefont
  {Mitarai}}, \bibinfo {author} {\bibfnamefont {X.}~\bibnamefont {Yuan}},
  \bibinfo {author} {\bibfnamefont {L.}~\bibnamefont {Cincio}},\ and\ \bibinfo
  {author} {\bibfnamefont {P.~J.}\ \bibnamefont {Coles}},\ }\href
  {https://doi.org/10.1038/s42254-021-00348-9} {\bibfield  {journal} {\bibinfo
  {journal} {Nat. Rev. Phys.}\ }\textbf {\bibinfo {volume} {3}},\ \bibinfo
  {pages} {625} (\bibinfo {year} {2021})}\BibitemShut {NoStop}%
\bibitem [{\citenamefont {Kanno}\ \emph {et~al.}(2026)\citenamefont {Kanno},
  \citenamefont {Kohda}, \citenamefont {Imai}, \citenamefont {Koh},
  \citenamefont {Mitarai}, \citenamefont {Mizukami},\ and\ \citenamefont
  {Nakagawa}}]{Kanno2026Quantum}%
  \BibitemOpen
  \bibfield  {author} {\bibinfo {author} {\bibfnamefont {K.}~\bibnamefont
  {Kanno}}, \bibinfo {author} {\bibfnamefont {M.}~\bibnamefont {Kohda}},
  \bibinfo {author} {\bibfnamefont {R.}~\bibnamefont {Imai}}, \bibinfo {author}
  {\bibfnamefont {S.}~\bibnamefont {Koh}}, \bibinfo {author} {\bibfnamefont
  {K.}~\bibnamefont {Mitarai}}, \bibinfo {author} {\bibfnamefont
  {W.}~\bibnamefont {Mizukami}},\ and\ \bibinfo {author} {\bibfnamefont
  {Y.~O.}\ \bibnamefont {Nakagawa}},\ }\href
  {https://doi.org/10.1103/dmn4-snfx} {\bibfield  {journal} {\bibinfo
  {journal} {Phys. Rev. Res.}\ }\textbf {\bibinfo {volume} {8}},\ \bibinfo
  {pages} {023268} (\bibinfo {year} {2026})}\BibitemShut {NoStop}%
\bibitem [{\citenamefont {Robledo-Moreno}\ \emph {et~al.}(2025)\citenamefont
  {Robledo-Moreno}, \citenamefont {Motta}, \citenamefont {Haas}, \citenamefont
  {Javadi-Abhari}, \citenamefont {Jurcevic}, \citenamefont {Kirby},
  \citenamefont {Martiel}, \citenamefont {Sharma}, \citenamefont {Sharma},
  \citenamefont {Shirakawa}, \citenamefont {Sitdikov}, \citenamefont {Sun},
  \citenamefont {Sung}, \citenamefont {Takita}, \citenamefont {Tran},
  \citenamefont {Yunoki},\ and\ \citenamefont
  {Mezzacapo}}]{RobledoMoreno2025Chemistry}%
  \BibitemOpen
  \bibfield  {author} {\bibinfo {author} {\bibfnamefont {J.}~\bibnamefont
  {Robledo-Moreno}}, \bibinfo {author} {\bibfnamefont {M.}~\bibnamefont
  {Motta}}, \bibinfo {author} {\bibfnamefont {H.}~\bibnamefont {Haas}},
  \bibinfo {author} {\bibfnamefont {A.}~\bibnamefont {Javadi-Abhari}}, \bibinfo
  {author} {\bibfnamefont {P.}~\bibnamefont {Jurcevic}}, \bibinfo {author}
  {\bibfnamefont {W.}~\bibnamefont {Kirby}}, \bibinfo {author} {\bibfnamefont
  {S.}~\bibnamefont {Martiel}}, \bibinfo {author} {\bibfnamefont
  {K.}~\bibnamefont {Sharma}}, \bibinfo {author} {\bibfnamefont
  {S.}~\bibnamefont {Sharma}}, \bibinfo {author} {\bibfnamefont
  {T.}~\bibnamefont {Shirakawa}}, \bibinfo {author} {\bibfnamefont
  {I.}~\bibnamefont {Sitdikov}}, \bibinfo {author} {\bibfnamefont {R.-Y.}\
  \bibnamefont {Sun}}, \bibinfo {author} {\bibfnamefont {K.~J.}\ \bibnamefont
  {Sung}}, \bibinfo {author} {\bibfnamefont {M.}~\bibnamefont {Takita}},
  \bibinfo {author} {\bibfnamefont {M.~C.}\ \bibnamefont {Tran}}, \bibinfo
  {author} {\bibfnamefont {S.}~\bibnamefont {Yunoki}},\ and\ \bibinfo {author}
  {\bibfnamefont {A.}~\bibnamefont {Mezzacapo}},\ }\href
  {https://doi.org/10.1126/sciadv.adu9991} {\bibfield  {journal} {\bibinfo
  {journal} {Sci. Adv.}\ }\textbf {\bibinfo {volume} {11}},\ \bibinfo {pages}
  {eadu9991} (\bibinfo {year} {2025})}\BibitemShut {NoStop}%
\bibitem [{\citenamefont {Motta}\ \emph {et~al.}(2024)\citenamefont {Motta},
  \citenamefont {Kirby}, \citenamefont {Liepuoniute}, \citenamefont {Sung},
  \citenamefont {Cohn}, \citenamefont {Mezzacapo}, \citenamefont {Klymko},
  \citenamefont {Nguyen}, \citenamefont {Yoshioka},\ and\ \citenamefont
  {Rice}}]{Motta2024Subspace}%
  \BibitemOpen
  \bibfield  {author} {\bibinfo {author} {\bibfnamefont {M.}~\bibnamefont
  {Motta}}, \bibinfo {author} {\bibfnamefont {W.}~\bibnamefont {Kirby}},
  \bibinfo {author} {\bibfnamefont {I.}~\bibnamefont {Liepuoniute}}, \bibinfo
  {author} {\bibfnamefont {K.~J.}\ \bibnamefont {Sung}}, \bibinfo {author}
  {\bibfnamefont {J.}~\bibnamefont {Cohn}}, \bibinfo {author} {\bibfnamefont
  {A.}~\bibnamefont {Mezzacapo}}, \bibinfo {author} {\bibfnamefont
  {K.}~\bibnamefont {Klymko}}, \bibinfo {author} {\bibfnamefont
  {N.}~\bibnamefont {Nguyen}}, \bibinfo {author} {\bibfnamefont
  {N.}~\bibnamefont {Yoshioka}},\ and\ \bibinfo {author} {\bibfnamefont
  {J.~E.}\ \bibnamefont {Rice}},\ }\href
  {https://doi.org/10.1088/2516-1075/ad3592} {\bibfield  {journal} {\bibinfo
  {journal} {Electron. Struct.}\ }\textbf {\bibinfo {volume} {6}},\ \bibinfo
  {pages} {013001} (\bibinfo {year} {2024})}\BibitemShut {NoStop}%
\bibitem [{\citenamefont {Yu}\ \emph {et~al.}(2025)\citenamefont {Yu},
  \citenamefont {Robledo~Moreno}, \citenamefont {Iosue}, \citenamefont
  {Bertels}, \citenamefont {Claudino}, \citenamefont {Fuller}, \citenamefont
  {Groszkowski}, \citenamefont {Humble}, \citenamefont {Jurcevic},
  \citenamefont {Kirby}, \citenamefont {Maier}, \citenamefont {Motta},
  \citenamefont {Pokharel}, \citenamefont {Seif}, \citenamefont {Shehata},
  \citenamefont {Sung}, \citenamefont {Tran}, \citenamefont {Tripathi},
  \citenamefont {Mezzacapo},\ and\ \citenamefont {Sharma}}]{Yu2025Quantum}%
  \BibitemOpen
  \bibfield  {author} {\bibinfo {author} {\bibfnamefont {J.}~\bibnamefont
  {Yu}}, \bibinfo {author} {\bibfnamefont {J.}~\bibnamefont {Robledo~Moreno}},
  \bibinfo {author} {\bibfnamefont {J.~T.}\ \bibnamefont {Iosue}}, \bibinfo
  {author} {\bibfnamefont {L.}~\bibnamefont {Bertels}}, \bibinfo {author}
  {\bibfnamefont {D.}~\bibnamefont {Claudino}}, \bibinfo {author}
  {\bibfnamefont {B.}~\bibnamefont {Fuller}}, \bibinfo {author} {\bibfnamefont
  {P.}~\bibnamefont {Groszkowski}}, \bibinfo {author} {\bibfnamefont {T.~S.}\
  \bibnamefont {Humble}}, \bibinfo {author} {\bibfnamefont {P.}~\bibnamefont
  {Jurcevic}}, \bibinfo {author} {\bibfnamefont {W.}~\bibnamefont {Kirby}},
  \bibinfo {author} {\bibfnamefont {T.~A.}\ \bibnamefont {Maier}}, \bibinfo
  {author} {\bibfnamefont {M.}~\bibnamefont {Motta}}, \bibinfo {author}
  {\bibfnamefont {B.}~\bibnamefont {Pokharel}}, \bibinfo {author}
  {\bibfnamefont {A.}~\bibnamefont {Seif}}, \bibinfo {author} {\bibfnamefont
  {A.}~\bibnamefont {Shehata}}, \bibinfo {author} {\bibfnamefont {K.~J.}\
  \bibnamefont {Sung}}, \bibinfo {author} {\bibfnamefont {M.~C.}\ \bibnamefont
  {Tran}}, \bibinfo {author} {\bibfnamefont {V.}~\bibnamefont {Tripathi}},
  \bibinfo {author} {\bibfnamefont {A.}~\bibnamefont {Mezzacapo}},\ and\
  \bibinfo {author} {\bibfnamefont {K.}~\bibnamefont {Sharma}},\ }\href
  {https://doi.org/10.48550/arXiv.2501.09702} {}\bibinfo {howpublished}
  {\href{https://arxiv.org/abs/2501.09702}{arXiv:2501.09702}} (\bibinfo {year}
  {2025})\BibitemShut {NoStop}%
\bibitem [{\citenamefont {Piccinelli}\ \emph {et~al.}(2025)\citenamefont
  {Piccinelli}, \citenamefont {Baiardi}, \citenamefont {Barison}, \citenamefont
  {Rossmannek}, \citenamefont {Carrera~Vazquez}, \citenamefont {Tacchino},
  \citenamefont {Mensa}, \citenamefont {Altamura}, \citenamefont {Alavi},
  \citenamefont {Motta}, \citenamefont {Robledo-Moreno}, \citenamefont {Kirby},
  \citenamefont {Sharma}, \citenamefont {Mezzacapo},\ and\ \citenamefont
  {Tavernelli}}]{Piccinelli2025Quantum}%
  \BibitemOpen
  \bibfield  {author} {\bibinfo {author} {\bibfnamefont {S.}~\bibnamefont
  {Piccinelli}}, \bibinfo {author} {\bibfnamefont {A.}~\bibnamefont {Baiardi}},
  \bibinfo {author} {\bibfnamefont {S.}~\bibnamefont {Barison}}, \bibinfo
  {author} {\bibfnamefont {M.}~\bibnamefont {Rossmannek}}, \bibinfo {author}
  {\bibfnamefont {A.}~\bibnamefont {Carrera~Vazquez}}, \bibinfo {author}
  {\bibfnamefont {F.}~\bibnamefont {Tacchino}}, \bibinfo {author}
  {\bibfnamefont {S.}~\bibnamefont {Mensa}}, \bibinfo {author} {\bibfnamefont
  {E.}~\bibnamefont {Altamura}}, \bibinfo {author} {\bibfnamefont
  {A.}~\bibnamefont {Alavi}}, \bibinfo {author} {\bibfnamefont
  {M.}~\bibnamefont {Motta}}, \bibinfo {author} {\bibfnamefont
  {J.}~\bibnamefont {Robledo-Moreno}}, \bibinfo {author} {\bibfnamefont
  {W.}~\bibnamefont {Kirby}}, \bibinfo {author} {\bibfnamefont
  {K.}~\bibnamefont {Sharma}}, \bibinfo {author} {\bibfnamefont
  {A.}~\bibnamefont {Mezzacapo}},\ and\ \bibinfo {author} {\bibfnamefont
  {I.}~\bibnamefont {Tavernelli}},\ }\href
  {https://doi.org/10.48550/arXiv.2508.02578} {}\bibinfo {howpublished}
  {\href{https://arxiv.org/abs/2508.02578}{arXiv:2508.02578}} (\bibinfo {year}
  {2025})\BibitemShut {NoStop}%
\bibitem [{\citenamefont {Vitale}(2026)}]{Vitale2026Which}%
  \BibitemOpen
  \bibfield  {author} {\bibinfo {author} {\bibfnamefont {T.}~\bibnamefont
  {Vitale}},\ }\href {https://doi.org/10.26434/chemrxiv.15006382/v2} {}\bibinfo
  {howpublished} {ChemRxiv} (\bibinfo {year} {2026}),\ \bibinfo {note}
  {doi:10.26434/chemrxiv.15006382/v2}\BibitemShut {NoStop}%
\bibitem [{\citenamefont {Reinholdt}\ \emph {et~al.}(2025)\citenamefont
  {Reinholdt}, \citenamefont {Ziems}, \citenamefont {Kjellgren}, \citenamefont
  {Coriani}, \citenamefont {Sauer},\ and\ \citenamefont
  {Kongsted}}]{Reinholdt2025Critical}%
  \BibitemOpen
  \bibfield  {author} {\bibinfo {author} {\bibfnamefont {P.}~\bibnamefont
  {Reinholdt}}, \bibinfo {author} {\bibfnamefont {K.~M.}\ \bibnamefont
  {Ziems}}, \bibinfo {author} {\bibfnamefont {E.~R.}\ \bibnamefont
  {Kjellgren}}, \bibinfo {author} {\bibfnamefont {S.}~\bibnamefont {Coriani}},
  \bibinfo {author} {\bibfnamefont {S.~P.~A.}\ \bibnamefont {Sauer}},\ and\
  \bibinfo {author} {\bibfnamefont {J.}~\bibnamefont {Kongsted}},\ }\href
  {https://doi.org/10.1021/acs.jctc.5c00375} {\bibfield  {journal} {\bibinfo
  {journal} {J. Chem. Theory Comput.}\ }\textbf {\bibinfo {volume} {21}},\
  \bibinfo {pages} {6811} (\bibinfo {year} {2025})}\BibitemShut {NoStop}%
\bibitem [{\citenamefont {Greer}(1998)}]{Greer1998Monte}%
  \BibitemOpen
  \bibfield  {author} {\bibinfo {author} {\bibfnamefont {J.~C.}\ \bibnamefont
  {Greer}},\ }\href {https://doi.org/10.1006/jcph.1998.5953} {\bibfield
  {journal} {\bibinfo  {journal} {J. Comput. Phys.}\ }\textbf {\bibinfo
  {volume} {146}},\ \bibinfo {pages} {181} (\bibinfo {year}
  {1998})}\BibitemShut {NoStop}%
\bibitem [{\citenamefont {Ugandi}\ and\ \citenamefont
  {Roemelt}(2023)}]{Ugandi2023Configuration}%
  \BibitemOpen
  \bibfield  {author} {\bibinfo {author} {\bibfnamefont {M.}~\bibnamefont
  {Ugandi}}\ and\ \bibinfo {author} {\bibfnamefont {M.}~\bibnamefont
  {Roemelt}},\ }\href {https://doi.org/10.1002/jcc.27203} {\bibfield  {journal}
  {\bibinfo  {journal} {J. Comput. Chem.}\ }\textbf {\bibinfo {volume} {44}},\
  \bibinfo {pages} {2374} (\bibinfo {year} {2023})}\BibitemShut {NoStop}%
\bibitem [{\citenamefont {Zhang}, \citenamefont {Liu},\ and\ \citenamefont
  {Hoffmann}(2020)}]{Zhang2020Iterative}%
  \BibitemOpen
  \bibfield  {author} {\bibinfo {author} {\bibfnamefont {N.}~\bibnamefont
  {Zhang}}, \bibinfo {author} {\bibfnamefont {W.}~\bibnamefont {Liu}},\ and\
  \bibinfo {author} {\bibfnamefont {M.~R.}\ \bibnamefont {Hoffmann}},\ }\href
  {https://doi.org/10.1021/acs.jctc.9b01200} {\bibfield  {journal} {\bibinfo
  {journal} {J. Chem. Theory Comput.}\ }\textbf {\bibinfo {volume} {16}},\
  \bibinfo {pages} {2296} (\bibinfo {year} {2020})}\BibitemShut {NoStop}%
\bibitem [{\citenamefont {Huron}, \citenamefont {Malrieu},\ and\ \citenamefont
  {Rancurel}(1973)}]{Huron1973Iterative}%
  \BibitemOpen
  \bibfield  {author} {\bibinfo {author} {\bibfnamefont {B.}~\bibnamefont
  {Huron}}, \bibinfo {author} {\bibfnamefont {J.~P.}\ \bibnamefont {Malrieu}},\
  and\ \bibinfo {author} {\bibfnamefont {P.}~\bibnamefont {Rancurel}},\ }\href
  {https://doi.org/10.1063/1.1679199} {\bibfield  {journal} {\bibinfo
  {journal} {J. Chem. Phys.}\ }\textbf {\bibinfo {volume} {58}},\ \bibinfo
  {pages} {5745} (\bibinfo {year} {1973})}\BibitemShut {NoStop}%
\bibitem [{\citenamefont {Zgid}\ and\ \citenamefont
  {Nooijen}(2008{\natexlab{a}})}]{Zgid2008Spin}%
  \BibitemOpen
  \bibfield  {author} {\bibinfo {author} {\bibfnamefont {D.}~\bibnamefont
  {Zgid}}\ and\ \bibinfo {author} {\bibfnamefont {M.}~\bibnamefont {Nooijen}},\
  }\href {https://doi.org/10.1063/1.2814150} {\bibfield  {journal} {\bibinfo
  {journal} {J. Chem. Phys.}\ }\textbf {\bibinfo {volume} {128}},\ \bibinfo
  {pages} {014107} (\bibinfo {year} {2008}{\natexlab{a}})}\BibitemShut
  {NoStop}%
\bibitem [{\citenamefont {Sharma}\ and\ \citenamefont
  {Chan}(2012)}]{Sharma2012Spin}%
  \BibitemOpen
  \bibfield  {author} {\bibinfo {author} {\bibfnamefont {S.}~\bibnamefont
  {Sharma}}\ and\ \bibinfo {author} {\bibfnamefont {G.~K.-L.}\ \bibnamefont
  {Chan}},\ }\href {https://doi.org/10.1063/1.3695642} {\bibfield  {journal}
  {\bibinfo  {journal} {J. Chem. Phys.}\ }\textbf {\bibinfo {volume} {136}},\
  \bibinfo {pages} {124121} (\bibinfo {year} {2012})}\BibitemShut {NoStop}%
\bibitem [{\citenamefont {Keller}\ and\ \citenamefont
  {Reiher}(2016)}]{Keller2016Spin}%
  \BibitemOpen
  \bibfield  {author} {\bibinfo {author} {\bibfnamefont {S.}~\bibnamefont
  {Keller}}\ and\ \bibinfo {author} {\bibfnamefont {M.}~\bibnamefont
  {Reiher}},\ }\href {https://doi.org/10.1063/1.4944921} {\bibfield  {journal}
  {\bibinfo  {journal} {J. Chem. Phys.}\ }\textbf {\bibinfo {volume} {144}},\
  \bibinfo {pages} {134101} (\bibinfo {year} {2016})}\BibitemShut {NoStop}%
\bibitem [{\citenamefont {Paldus}(1974)}]{Paldus1974Group}%
  \BibitemOpen
  \bibfield  {author} {\bibinfo {author} {\bibfnamefont {J.}~\bibnamefont
  {Paldus}},\ }\href {https://doi.org/10.1063/1.1681883} {\bibfield  {journal}
  {\bibinfo  {journal} {J. Chem. Phys.}\ }\textbf {\bibinfo {volume} {61}},\
  \bibinfo {pages} {5321} (\bibinfo {year} {1974})}\BibitemShut {NoStop}%
\bibitem [{\citenamefont {Shavitt}(1977)}]{Shavitt1977Graph}%
  \BibitemOpen
  \bibfield  {author} {\bibinfo {author} {\bibfnamefont {I.}~\bibnamefont
  {Shavitt}},\ }\href {https://doi.org/10.1002/qua.560120819} {\bibfield
  {journal} {\bibinfo  {journal} {Int. J. Quantum Chem.}\ }\textbf {\bibinfo
  {volume} {12}},\ \bibinfo {pages} {131} (\bibinfo {year} {1977})}\BibitemShut
  {NoStop}%
\bibitem [{\citenamefont {Dobrautz}, \citenamefont {Smart},\ and\ \citenamefont
  {Alavi}(2019)}]{Dobrautz2019Efficient}%
  \BibitemOpen
  \bibfield  {author} {\bibinfo {author} {\bibfnamefont {W.}~\bibnamefont
  {Dobrautz}}, \bibinfo {author} {\bibfnamefont {S.~D.}\ \bibnamefont
  {Smart}},\ and\ \bibinfo {author} {\bibfnamefont {A.}~\bibnamefont {Alavi}},\
  }\href {https://doi.org/10.1063/1.5108908} {\bibfield  {journal} {\bibinfo
  {journal} {J. Chem. Phys.}\ }\textbf {\bibinfo {volume} {151}},\ \bibinfo
  {pages} {094104} (\bibinfo {year} {2019})}\BibitemShut {NoStop}%
\bibitem [{\citenamefont {Yun}\ \emph {et~al.}(2021)\citenamefont {Yun},
  \citenamefont {Dobrautz}, \citenamefont {Luo},\ and\ \citenamefont
  {Alavi}}]{Yun2021Benchmark}%
  \BibitemOpen
  \bibfield  {author} {\bibinfo {author} {\bibfnamefont {S.}~\bibnamefont
  {Yun}}, \bibinfo {author} {\bibfnamefont {W.}~\bibnamefont {Dobrautz}},
  \bibinfo {author} {\bibfnamefont {H.}~\bibnamefont {Luo}},\ and\ \bibinfo
  {author} {\bibfnamefont {A.}~\bibnamefont {Alavi}},\ }\href
  {https://doi.org/10.1103/PhysRevB.104.235102} {\bibfield  {journal} {\bibinfo
   {journal} {Phys. Rev. B}\ }\textbf {\bibinfo {volume} {104}},\ \bibinfo
  {pages} {235102} (\bibinfo {year} {2021})}\BibitemShut {NoStop}%
\bibitem [{\citenamefont
  {Dobrautz}(2026{\natexlab{a}})}]{Dobrautz2026GUGASubspace}%
  \BibitemOpen
  \bibfield  {author} {\bibinfo {author} {\bibfnamefont {W.}~\bibnamefont
  {Dobrautz}},\ }\href {https://doi.org/10.5281/zenodo.25467502} {}\bibinfo
  {howpublished} {guga-subspace-solver, version 1.0.0,
  \url{https://github.com/AI-4-Quantum/guga-subspace-solver}} (\bibinfo {year}
  {2026}{\natexlab{a}}),\ \bibinfo {note}
  {doi:10.5281/zenodo.25467502}\BibitemShut {NoStop}%
\bibitem [{\citenamefont {Guther}\ \emph {et~al.}(2020)\citenamefont {Guther},
  \citenamefont {Anderson}, \citenamefont {Blunt}, \citenamefont {Bogdanov},
  \citenamefont {Cleland}, \citenamefont {Dattani}, \citenamefont {Dobrautz},
  \citenamefont {Ghanem}, \citenamefont {Jeszenszki}, \citenamefont
  {Liebermann}, \citenamefont {Li~Manni}, \citenamefont {Lozovoi},
  \citenamefont {Luo}, \citenamefont {Ma}, \citenamefont {Merz}, \citenamefont
  {Overy}, \citenamefont {Rampp}, \citenamefont {Samanta}, \citenamefont
  {Schwarz}, \citenamefont {Shepherd}, \citenamefont {Smart}, \citenamefont
  {Vitale}, \citenamefont {Weser}, \citenamefont {Booth},\ and\ \citenamefont
  {Alavi}}]{Guther2020NECI}%
  \BibitemOpen
  \bibfield  {author} {\bibinfo {author} {\bibfnamefont {K.}~\bibnamefont
  {Guther}}, \bibinfo {author} {\bibfnamefont {R.~J.}\ \bibnamefont
  {Anderson}}, \bibinfo {author} {\bibfnamefont {N.~S.}\ \bibnamefont {Blunt}},
  \bibinfo {author} {\bibfnamefont {N.~A.}\ \bibnamefont {Bogdanov}}, \bibinfo
  {author} {\bibfnamefont {D.}~\bibnamefont {Cleland}}, \bibinfo {author}
  {\bibfnamefont {N.}~\bibnamefont {Dattani}}, \bibinfo {author} {\bibfnamefont
  {W.}~\bibnamefont {Dobrautz}}, \bibinfo {author} {\bibfnamefont
  {K.}~\bibnamefont {Ghanem}}, \bibinfo {author} {\bibfnamefont
  {P.}~\bibnamefont {Jeszenszki}}, \bibinfo {author} {\bibfnamefont
  {N.}~\bibnamefont {Liebermann}}, \bibinfo {author} {\bibfnamefont
  {G.}~\bibnamefont {Li~Manni}}, \bibinfo {author} {\bibfnamefont {A.~Y.}\
  \bibnamefont {Lozovoi}}, \bibinfo {author} {\bibfnamefont {H.}~\bibnamefont
  {Luo}}, \bibinfo {author} {\bibfnamefont {D.}~\bibnamefont {Ma}}, \bibinfo
  {author} {\bibfnamefont {F.}~\bibnamefont {Merz}}, \bibinfo {author}
  {\bibfnamefont {C.}~\bibnamefont {Overy}}, \bibinfo {author} {\bibfnamefont
  {M.}~\bibnamefont {Rampp}}, \bibinfo {author} {\bibfnamefont {P.~K.}\
  \bibnamefont {Samanta}}, \bibinfo {author} {\bibfnamefont {L.~R.}\
  \bibnamefont {Schwarz}}, \bibinfo {author} {\bibfnamefont {J.~J.}\
  \bibnamefont {Shepherd}}, \bibinfo {author} {\bibfnamefont {S.~D.}\
  \bibnamefont {Smart}}, \bibinfo {author} {\bibfnamefont {E.}~\bibnamefont
  {Vitale}}, \bibinfo {author} {\bibfnamefont {O.}~\bibnamefont {Weser}},
  \bibinfo {author} {\bibfnamefont {G.~H.}\ \bibnamefont {Booth}},\ and\
  \bibinfo {author} {\bibfnamefont {A.}~\bibnamefont {Alavi}},\ }\href
  {https://doi.org/10.1063/5.0005754} {\bibfield  {journal} {\bibinfo
  {journal} {J. Chem. Phys.}\ }\textbf {\bibinfo {volume} {153}},\ \bibinfo
  {pages} {034107} (\bibinfo {year} {2020})}\BibitemShut {NoStop}%
\bibitem [{\citenamefont {Matsuzawa}\ and\ \citenamefont
  {Kurashige}(2020)}]{Matsuzawa2020Jastrow}%
  \BibitemOpen
  \bibfield  {author} {\bibinfo {author} {\bibfnamefont {Y.}~\bibnamefont
  {Matsuzawa}}\ and\ \bibinfo {author} {\bibfnamefont {Y.}~\bibnamefont
  {Kurashige}},\ }\href {https://doi.org/10.1021/acs.jctc.9b00963} {\bibfield
  {journal} {\bibinfo  {journal} {J. Chem. Theory Comput.}\ }\textbf {\bibinfo
  {volume} {16}},\ \bibinfo {pages} {944} (\bibinfo {year} {2020})}\BibitemShut
  {NoStop}%
\bibitem [{\citenamefont {Motta}\ \emph {et~al.}(2023)\citenamefont {Motta},
  \citenamefont {Sung}, \citenamefont {Whaley}, \citenamefont {Head-Gordon},\
  and\ \citenamefont {Shee}}]{Motta2023Bridging}%
  \BibitemOpen
  \bibfield  {author} {\bibinfo {author} {\bibfnamefont {M.}~\bibnamefont
  {Motta}}, \bibinfo {author} {\bibfnamefont {K.~J.}\ \bibnamefont {Sung}},
  \bibinfo {author} {\bibfnamefont {K.~B.}\ \bibnamefont {Whaley}}, \bibinfo
  {author} {\bibfnamefont {M.}~\bibnamefont {Head-Gordon}},\ and\ \bibinfo
  {author} {\bibfnamefont {J.}~\bibnamefont {Shee}},\ }\href
  {https://doi.org/10.1039/D3SC02516K} {\bibfield  {journal} {\bibinfo
  {journal} {Chem. Sci.}\ }\textbf {\bibinfo {volume} {14}},\ \bibinfo {pages}
  {11213} (\bibinfo {year} {2023})}\BibitemShut {NoStop}%
\bibitem [{\citenamefont {Roos}, \citenamefont {Taylor},\ and\ \citenamefont
  {Siegbahn}(1980)}]{Roos1980Complete}%
  \BibitemOpen
  \bibfield  {author} {\bibinfo {author} {\bibfnamefont {B.~O.}\ \bibnamefont
  {Roos}}, \bibinfo {author} {\bibfnamefont {P.~R.}\ \bibnamefont {Taylor}},\
  and\ \bibinfo {author} {\bibfnamefont {P.~E.~M.}\ \bibnamefont {Siegbahn}},\
  }\href {https://doi.org/10.1016/0301-0104(80)80045-0} {\bibfield  {journal}
  {\bibinfo  {journal} {Chem. Phys.}\ }\textbf {\bibinfo {volume} {48}},\
  \bibinfo {pages} {157} (\bibinfo {year} {1980})}\BibitemShut {NoStop}%
\bibitem [{\citenamefont {Li~Manni}\ \emph {et~al.}(2020)\citenamefont
  {Li~Manni}, \citenamefont {Guther}, \citenamefont {Ma},\ and\ \citenamefont
  {Dobrautz}}]{LiManni2020Foundation}%
  \BibitemOpen
  \bibfield  {author} {\bibinfo {author} {\bibfnamefont {G.}~\bibnamefont
  {Li~Manni}}, \bibinfo {author} {\bibfnamefont {K.}~\bibnamefont {Guther}},
  \bibinfo {author} {\bibfnamefont {D.}~\bibnamefont {Ma}},\ and\ \bibinfo
  {author} {\bibfnamefont {W.}~\bibnamefont {Dobrautz}},\ }in\ \href
  {https://doi.org/10.1002/9781119417774.ch6} {\emph {\bibinfo {booktitle}
  {Quantum Chemistry and Dynamics of Excited States: Methods and
  Applications}}},\ \bibinfo {editor} {edited by\ \bibinfo {editor}
  {\bibfnamefont {L.}~\bibnamefont {Gonz{\'a}lez}}\ and\ \bibinfo {editor}
  {\bibfnamefont {R.}~\bibnamefont {Lindh}}}\ (\bibinfo  {publisher} {Wiley},\
  \bibinfo {year} {2020})\ pp.\ \bibinfo {pages} {133--203}\BibitemShut
  {NoStop}%
\bibitem [{\citenamefont {Takeshita}\ \emph {et~al.}(2020)\citenamefont
  {Takeshita}, \citenamefont {Rubin}, \citenamefont {Jiang}, \citenamefont
  {Lee}, \citenamefont {Babbush},\ and\ \citenamefont
  {McClean}}]{Takeshita2020Increasing}%
  \BibitemOpen
  \bibfield  {author} {\bibinfo {author} {\bibfnamefont {T.}~\bibnamefont
  {Takeshita}}, \bibinfo {author} {\bibfnamefont {N.~C.}\ \bibnamefont
  {Rubin}}, \bibinfo {author} {\bibfnamefont {Z.}~\bibnamefont {Jiang}},
  \bibinfo {author} {\bibfnamefont {E.}~\bibnamefont {Lee}}, \bibinfo {author}
  {\bibfnamefont {R.}~\bibnamefont {Babbush}},\ and\ \bibinfo {author}
  {\bibfnamefont {J.~R.}\ \bibnamefont {McClean}},\ }\href
  {https://doi.org/10.1103/PhysRevX.10.011004} {\bibfield  {journal} {\bibinfo
  {journal} {Phys. Rev. X}\ }\textbf {\bibinfo {volume} {10}},\ \bibinfo
  {pages} {011004} (\bibinfo {year} {2020})}\BibitemShut {NoStop}%
\bibitem [{\citenamefont {Mizukami}\ \emph {et~al.}(2020)\citenamefont
  {Mizukami}, \citenamefont {Mitarai}, \citenamefont {Nakagawa}, \citenamefont
  {Yamamoto}, \citenamefont {Yan},\ and\ \citenamefont
  {Ohnishi}}]{Mizukami2020Orbital}%
  \BibitemOpen
  \bibfield  {author} {\bibinfo {author} {\bibfnamefont {W.}~\bibnamefont
  {Mizukami}}, \bibinfo {author} {\bibfnamefont {K.}~\bibnamefont {Mitarai}},
  \bibinfo {author} {\bibfnamefont {Y.~O.}\ \bibnamefont {Nakagawa}}, \bibinfo
  {author} {\bibfnamefont {T.}~\bibnamefont {Yamamoto}}, \bibinfo {author}
  {\bibfnamefont {T.}~\bibnamefont {Yan}},\ and\ \bibinfo {author}
  {\bibfnamefont {Y.-y.}\ \bibnamefont {Ohnishi}},\ }\href
  {https://doi.org/10.1103/PhysRevResearch.2.033421} {\bibfield  {journal}
  {\bibinfo  {journal} {Phys. Rev. Res.}\ }\textbf {\bibinfo {volume} {2}},\
  \bibinfo {pages} {033421} (\bibinfo {year} {2020})}\BibitemShut {NoStop}%
\bibitem [{\citenamefont {Yalouz}\ \emph {et~al.}(2021)\citenamefont {Yalouz},
  \citenamefont {Senjean}, \citenamefont {G{\"u}nther}, \citenamefont {Buda},
  \citenamefont {O'Brien},\ and\ \citenamefont {Visscher}}]{Yalouz2021State}%
  \BibitemOpen
  \bibfield  {author} {\bibinfo {author} {\bibfnamefont {S.}~\bibnamefont
  {Yalouz}}, \bibinfo {author} {\bibfnamefont {B.}~\bibnamefont {Senjean}},
  \bibinfo {author} {\bibfnamefont {J.}~\bibnamefont {G{\"u}nther}}, \bibinfo
  {author} {\bibfnamefont {F.}~\bibnamefont {Buda}}, \bibinfo {author}
  {\bibfnamefont {T.~E.}\ \bibnamefont {O'Brien}},\ and\ \bibinfo {author}
  {\bibfnamefont {L.}~\bibnamefont {Visscher}},\ }\href
  {https://doi.org/10.1088/2058-9565/abd334} {\bibfield  {journal} {\bibinfo
  {journal} {Quantum Sci. Technol.}\ }\textbf {\bibinfo {volume} {6}},\
  \bibinfo {pages} {024004} (\bibinfo {year} {2021})}\BibitemShut {NoStop}%
\bibitem [{\citenamefont {de~Gracia~Trivi{\~n}o}, \citenamefont {Delcey},\ and\
  \citenamefont {Wendin}(2023)}]{deGraciaTrivino2023Complete}%
  \BibitemOpen
  \bibfield  {author} {\bibinfo {author} {\bibfnamefont {J.~A.}\ \bibnamefont
  {de~Gracia~Trivi{\~n}o}}, \bibinfo {author} {\bibfnamefont {M.~G.}\
  \bibnamefont {Delcey}},\ and\ \bibinfo {author} {\bibfnamefont
  {G.}~\bibnamefont {Wendin}},\ }\href
  {https://doi.org/10.1021/acs.jctc.3c00123} {\bibfield  {journal} {\bibinfo
  {journal} {J. Chem. Theory Comput.}\ }\textbf {\bibinfo {volume} {19}},\
  \bibinfo {pages} {2863} (\bibinfo {year} {2023})}\BibitemShut {NoStop}%
\bibitem [{\citenamefont {Fitzpatrick}\ \emph {et~al.}(2024)\citenamefont
  {Fitzpatrick}, \citenamefont {Nyk{\"a}nen}, \citenamefont {Talarico},
  \citenamefont {Lunghi}, \citenamefont {Maniscalco}, \citenamefont
  {Garc{\'i}a-P{\'e}rez},\ and\ \citenamefont {Knecht}}]{Fitzpatrick2024Self}%
  \BibitemOpen
  \bibfield  {author} {\bibinfo {author} {\bibfnamefont {A.}~\bibnamefont
  {Fitzpatrick}}, \bibinfo {author} {\bibfnamefont {A.}~\bibnamefont
  {Nyk{\"a}nen}}, \bibinfo {author} {\bibfnamefont {N.~W.}\ \bibnamefont
  {Talarico}}, \bibinfo {author} {\bibfnamefont {A.}~\bibnamefont {Lunghi}},
  \bibinfo {author} {\bibfnamefont {S.}~\bibnamefont {Maniscalco}}, \bibinfo
  {author} {\bibfnamefont {G.}~\bibnamefont {Garc{\'i}a-P{\'e}rez}},\ and\
  \bibinfo {author} {\bibfnamefont {S.}~\bibnamefont {Knecht}},\ }\href
  {https://doi.org/10.1021/acs.jpca.3c05882} {\bibfield  {journal} {\bibinfo
  {journal} {J. Phys. Chem. A}\ }\textbf {\bibinfo {volume} {128}},\ \bibinfo
  {pages} {2843} (\bibinfo {year} {2024})}\BibitemShut {NoStop}%
\bibitem [{\citenamefont {Liu}\ \emph {et~al.}(2026)\citenamefont {Liu},
  \citenamefont {Chen}, \citenamefont {Ma}, \citenamefont {He},\ and\
  \citenamefont {Deng}}]{Liu2026Multiconfiguration}%
  \BibitemOpen
  \bibfield  {author} {\bibinfo {author} {\bibfnamefont {Z.}~\bibnamefont
  {Liu}}, \bibinfo {author} {\bibfnamefont {Y.}~\bibnamefont {Chen}}, \bibinfo
  {author} {\bibfnamefont {Y.}~\bibnamefont {Ma}}, \bibinfo {author}
  {\bibfnamefont {X.}~\bibnamefont {He}},\ and\ \bibinfo {author}
  {\bibfnamefont {Y.}~\bibnamefont {Deng}},\ }\href
  {https://doi.org/10.48550/arXiv.2602.10435} {}\bibinfo {howpublished}
  {\href{https://arxiv.org/abs/2602.10435}{arXiv:2602.10435}} (\bibinfo {year}
  {2026})\BibitemShut {NoStop}%
\bibitem [{\citenamefont {Sokolov}\ \emph {et~al.}(2020)\citenamefont
  {Sokolov}, \citenamefont {Barkoutsos}, \citenamefont {Ollitrault},
  \citenamefont {Greenberg}, \citenamefont {Rice}, \citenamefont {Pistoia},\
  and\ \citenamefont {Tavernelli}}]{Sokolov2020Quantum}%
  \BibitemOpen
  \bibfield  {author} {\bibinfo {author} {\bibfnamefont {I.~O.}\ \bibnamefont
  {Sokolov}}, \bibinfo {author} {\bibfnamefont {P.~K.}\ \bibnamefont
  {Barkoutsos}}, \bibinfo {author} {\bibfnamefont {P.~J.}\ \bibnamefont
  {Ollitrault}}, \bibinfo {author} {\bibfnamefont {D.}~\bibnamefont
  {Greenberg}}, \bibinfo {author} {\bibfnamefont {J.}~\bibnamefont {Rice}},
  \bibinfo {author} {\bibfnamefont {M.}~\bibnamefont {Pistoia}},\ and\ \bibinfo
  {author} {\bibfnamefont {I.}~\bibnamefont {Tavernelli}},\ }\href
  {https://doi.org/10.1063/1.5141835} {\bibfield  {journal} {\bibinfo
  {journal} {J. Chem. Phys.}\ }\textbf {\bibinfo {volume} {152}},\ \bibinfo
  {pages} {124107} (\bibinfo {year} {2020})}\BibitemShut {NoStop}%
\bibitem [{\citenamefont {{Google AI Quantum and Collaborators}}\ \emph
  {et~al.}(2020)\citenamefont {{Google AI Quantum and Collaborators}},
  \citenamefont {Arute}, \citenamefont {Arya}, \citenamefont {Babbush},
  \citenamefont {Bacon}, \citenamefont {Bardin}, \citenamefont {Barends},
  \citenamefont {Boixo}, \citenamefont {Broughton}, \citenamefont {Buckley}
  \emph {et~al.}}]{GoogleAIQuantum2020Hartree}%
  \BibitemOpen
  \bibfield  {author} {\bibinfo {author} {\bibnamefont {{Google AI Quantum and
  Collaborators}}}, \bibinfo {author} {\bibfnamefont {F.}~\bibnamefont
  {Arute}}, \bibinfo {author} {\bibfnamefont {K.}~\bibnamefont {Arya}},
  \bibinfo {author} {\bibfnamefont {R.}~\bibnamefont {Babbush}}, \bibinfo
  {author} {\bibfnamefont {D.}~\bibnamefont {Bacon}}, \bibinfo {author}
  {\bibfnamefont {J.~C.}\ \bibnamefont {Bardin}}, \bibinfo {author}
  {\bibfnamefont {R.}~\bibnamefont {Barends}}, \bibinfo {author} {\bibfnamefont
  {S.}~\bibnamefont {Boixo}}, \bibinfo {author} {\bibfnamefont
  {M.}~\bibnamefont {Broughton}}, \bibinfo {author} {\bibfnamefont {B.~B.}\
  \bibnamefont {Buckley}}, \emph {et~al.},\ }\href
  {https://doi.org/10.1126/science.abb9811} {\bibfield  {journal} {\bibinfo
  {journal} {Science}\ }\textbf {\bibinfo {volume} {369}},\ \bibinfo {pages}
  {1084} (\bibinfo {year} {2020})}\BibitemShut {NoStop}%
\bibitem [{\citenamefont {Zgid}\ and\ \citenamefont
  {Nooijen}(2008{\natexlab{b}})}]{Zgid2008Density}%
  \BibitemOpen
  \bibfield  {author} {\bibinfo {author} {\bibfnamefont {D.}~\bibnamefont
  {Zgid}}\ and\ \bibinfo {author} {\bibfnamefont {M.}~\bibnamefont {Nooijen}},\
  }\href {https://doi.org/10.1063/1.2883981} {\bibfield  {journal} {\bibinfo
  {journal} {J. Chem. Phys.}\ }\textbf {\bibinfo {volume} {128}},\ \bibinfo
  {pages} {144116} (\bibinfo {year} {2008}{\natexlab{b}})}\BibitemShut
  {NoStop}%
\bibitem [{\citenamefont {Ghosh}\ \emph {et~al.}(2008)\citenamefont {Ghosh},
  \citenamefont {Hachmann}, \citenamefont {Yanai},\ and\ \citenamefont
  {Chan}}]{Ghosh2008Orbital}%
  \BibitemOpen
  \bibfield  {author} {\bibinfo {author} {\bibfnamefont {D.}~\bibnamefont
  {Ghosh}}, \bibinfo {author} {\bibfnamefont {J.}~\bibnamefont {Hachmann}},
  \bibinfo {author} {\bibfnamefont {T.}~\bibnamefont {Yanai}},\ and\ \bibinfo
  {author} {\bibfnamefont {G.~K.-L.}\ \bibnamefont {Chan}},\ }\href
  {https://doi.org/10.1063/1.2883976} {\bibfield  {journal} {\bibinfo
  {journal} {J. Chem. Phys.}\ }\textbf {\bibinfo {volume} {128}},\ \bibinfo
  {pages} {144117} (\bibinfo {year} {2008})}\BibitemShut {NoStop}%
\bibitem [{\citenamefont {Keller}\ \emph {et~al.}(2015)\citenamefont {Keller},
  \citenamefont {Dolfi}, \citenamefont {Troyer},\ and\ \citenamefont
  {Reiher}}]{Keller2015efficient}%
  \BibitemOpen
  \bibfield  {author} {\bibinfo {author} {\bibfnamefont {S.}~\bibnamefont
  {Keller}}, \bibinfo {author} {\bibfnamefont {M.}~\bibnamefont {Dolfi}},
  \bibinfo {author} {\bibfnamefont {M.}~\bibnamefont {Troyer}},\ and\ \bibinfo
  {author} {\bibfnamefont {M.}~\bibnamefont {Reiher}},\ }\href
  {https://doi.org/10.1063/1.4939000} {\bibfield  {journal} {\bibinfo
  {journal} {J. Chem. Phys.}\ }\textbf {\bibinfo {volume} {143}},\ \bibinfo
  {pages} {244118} (\bibinfo {year} {2015})}\BibitemShut {NoStop}%
\bibitem [{\citenamefont {Knecht}\ \emph {et~al.}(2016)\citenamefont {Knecht},
  \citenamefont {Hedeg{\aa}rd}, \citenamefont {Keller}, \citenamefont
  {Kovyrshin}, \citenamefont {Ma}, \citenamefont {Muolo}, \citenamefont
  {Stein},\ and\ \citenamefont {Reiher}}]{Knecht2016New}%
  \BibitemOpen
  \bibfield  {author} {\bibinfo {author} {\bibfnamefont {S.}~\bibnamefont
  {Knecht}}, \bibinfo {author} {\bibfnamefont {E.~D.}\ \bibnamefont
  {Hedeg{\aa}rd}}, \bibinfo {author} {\bibfnamefont {S.}~\bibnamefont
  {Keller}}, \bibinfo {author} {\bibfnamefont {A.}~\bibnamefont {Kovyrshin}},
  \bibinfo {author} {\bibfnamefont {Y.}~\bibnamefont {Ma}}, \bibinfo {author}
  {\bibfnamefont {A.}~\bibnamefont {Muolo}}, \bibinfo {author} {\bibfnamefont
  {C.~J.}\ \bibnamefont {Stein}},\ and\ \bibinfo {author} {\bibfnamefont
  {M.}~\bibnamefont {Reiher}},\ }\href
  {https://doi.org/10.2533/chimia.2016.244} {\bibfield  {journal} {\bibinfo
  {journal} {Chimia}\ }\textbf {\bibinfo {volume} {70}},\ \bibinfo {pages}
  {244} (\bibinfo {year} {2016})}\BibitemShut {NoStop}%
\bibitem [{\citenamefont {Nakatani}\ and\ \citenamefont
  {Guo}(2017)}]{Nakatani2017Density}%
  \BibitemOpen
  \bibfield  {author} {\bibinfo {author} {\bibfnamefont {N.}~\bibnamefont
  {Nakatani}}\ and\ \bibinfo {author} {\bibfnamefont {S.}~\bibnamefont {Guo}},\
  }\href {https://doi.org/10.1063/1.4976644} {\bibfield  {journal} {\bibinfo
  {journal} {J. Chem. Phys.}\ }\textbf {\bibinfo {volume} {146}},\ \bibinfo
  {pages} {094102} (\bibinfo {year} {2017})}\BibitemShut {NoStop}%
\bibitem [{\citenamefont {Wouters}\ \emph {et~al.}(2014)\citenamefont
  {Wouters}, \citenamefont {Poelmans}, \citenamefont {Ayers},\ and\
  \citenamefont {Van~Neck}}]{Wouters2014CheMPS2}%
  \BibitemOpen
  \bibfield  {author} {\bibinfo {author} {\bibfnamefont {S.}~\bibnamefont
  {Wouters}}, \bibinfo {author} {\bibfnamefont {W.}~\bibnamefont {Poelmans}},
  \bibinfo {author} {\bibfnamefont {P.~W.}\ \bibnamefont {Ayers}},\ and\
  \bibinfo {author} {\bibfnamefont {D.}~\bibnamefont {Van~Neck}},\ }\href
  {https://doi.org/10.1016/j.cpc.2014.01.019} {\bibfield  {journal} {\bibinfo
  {journal} {Comput. Phys. Commun.}\ }\textbf {\bibinfo {volume} {185}},\
  \bibinfo {pages} {1501} (\bibinfo {year} {2014})}\BibitemShut {NoStop}%
\bibitem [{\citenamefont {Phung}, \citenamefont {Wouters},\ and\ \citenamefont
  {Pierloot}(2016)}]{Phung2016Cumulant}%
  \BibitemOpen
  \bibfield  {author} {\bibinfo {author} {\bibfnamefont {Q.~M.}\ \bibnamefont
  {Phung}}, \bibinfo {author} {\bibfnamefont {S.}~\bibnamefont {Wouters}},\
  and\ \bibinfo {author} {\bibfnamefont {K.}~\bibnamefont {Pierloot}},\ }\href
  {https://doi.org/10.1021/acs.jctc.6b00714} {\bibfield  {journal} {\bibinfo
  {journal} {J. Chem. Theory Comput.}\ }\textbf {\bibinfo {volume} {12}},\
  \bibinfo {pages} {4352} (\bibinfo {year} {2016})}\BibitemShut {NoStop}%
\bibitem [{\citenamefont {Wouters}, \citenamefont {Van~Speybroeck},\ and\
  \citenamefont {Van~Neck}(2016)}]{Wouters2016DMRG}%
  \BibitemOpen
  \bibfield  {author} {\bibinfo {author} {\bibfnamefont {S.}~\bibnamefont
  {Wouters}}, \bibinfo {author} {\bibfnamefont {V.}~\bibnamefont
  {Van~Speybroeck}},\ and\ \bibinfo {author} {\bibfnamefont {D.}~\bibnamefont
  {Van~Neck}},\ }\href {https://doi.org/10.1063/1.4959817} {\bibfield
  {journal} {\bibinfo  {journal} {J. Chem. Phys.}\ }\textbf {\bibinfo {volume}
  {145}},\ \bibinfo {pages} {054120} (\bibinfo {year} {2016})}\BibitemShut
  {NoStop}%
\bibitem [{\citenamefont {Holmes}, \citenamefont {Tubman},\ and\ \citenamefont
  {Umrigar}(2016)}]{Holmes2016Heat}%
  \BibitemOpen
  \bibfield  {author} {\bibinfo {author} {\bibfnamefont {A.~A.}\ \bibnamefont
  {Holmes}}, \bibinfo {author} {\bibfnamefont {N.~M.}\ \bibnamefont {Tubman}},\
  and\ \bibinfo {author} {\bibfnamefont {C.~J.}\ \bibnamefont {Umrigar}},\
  }\href {https://doi.org/10.1021/acs.jctc.6b00407} {\bibfield  {journal}
  {\bibinfo  {journal} {J. Chem. Theory Comput.}\ }\textbf {\bibinfo {volume}
  {12}},\ \bibinfo {pages} {3674} (\bibinfo {year} {2016})}\BibitemShut
  {NoStop}%
\bibitem [{\citenamefont {Sharma}\ \emph {et~al.}(2017)\citenamefont {Sharma},
  \citenamefont {Holmes}, \citenamefont {Jeanmairet}, \citenamefont {Alavi},\
  and\ \citenamefont {Umrigar}}]{Sharma2017Semistochastic}%
  \BibitemOpen
  \bibfield  {author} {\bibinfo {author} {\bibfnamefont {S.}~\bibnamefont
  {Sharma}}, \bibinfo {author} {\bibfnamefont {A.~A.}\ \bibnamefont {Holmes}},
  \bibinfo {author} {\bibfnamefont {G.}~\bibnamefont {Jeanmairet}}, \bibinfo
  {author} {\bibfnamefont {A.}~\bibnamefont {Alavi}},\ and\ \bibinfo {author}
  {\bibfnamefont {C.~J.}\ \bibnamefont {Umrigar}},\ }\href
  {https://doi.org/10.1021/acs.jctc.6b01028} {\bibfield  {journal} {\bibinfo
  {journal} {J. Chem. Theory Comput.}\ }\textbf {\bibinfo {volume} {13}},\
  \bibinfo {pages} {1595} (\bibinfo {year} {2017})}\BibitemShut {NoStop}%
\bibitem [{\citenamefont {Smith}\ \emph {et~al.}(2017)\citenamefont {Smith},
  \citenamefont {Mussard}, \citenamefont {Holmes},\ and\ \citenamefont
  {Sharma}}]{Smith2017Cheap}%
  \BibitemOpen
  \bibfield  {author} {\bibinfo {author} {\bibfnamefont {J.~E.~T.}\
  \bibnamefont {Smith}}, \bibinfo {author} {\bibfnamefont {B.}~\bibnamefont
  {Mussard}}, \bibinfo {author} {\bibfnamefont {A.~A.}\ \bibnamefont
  {Holmes}},\ and\ \bibinfo {author} {\bibfnamefont {S.}~\bibnamefont
  {Sharma}},\ }\href {https://doi.org/10.1021/acs.jctc.7b00900} {\bibfield
  {journal} {\bibinfo  {journal} {J. Chem. Theory Comput.}\ }\textbf {\bibinfo
  {volume} {13}},\ \bibinfo {pages} {5468} (\bibinfo {year}
  {2017})}\BibitemShut {NoStop}%
\bibitem [{\citenamefont {Thomas}\ \emph {et~al.}(2015)\citenamefont {Thomas},
  \citenamefont {Sun}, \citenamefont {Alavi},\ and\ \citenamefont
  {Booth}}]{Thomas2015Stochastic}%
  \BibitemOpen
  \bibfield  {author} {\bibinfo {author} {\bibfnamefont {R.~E.}\ \bibnamefont
  {Thomas}}, \bibinfo {author} {\bibfnamefont {Q.}~\bibnamefont {Sun}},
  \bibinfo {author} {\bibfnamefont {A.}~\bibnamefont {Alavi}},\ and\ \bibinfo
  {author} {\bibfnamefont {G.~H.}\ \bibnamefont {Booth}},\ }\href
  {https://doi.org/10.1021/acs.jctc.5b00917} {\bibfield  {journal} {\bibinfo
  {journal} {J. Chem. Theory Comput.}\ }\textbf {\bibinfo {volume} {11}},\
  \bibinfo {pages} {5316} (\bibinfo {year} {2015})}\BibitemShut {NoStop}%
\bibitem [{\citenamefont {Li~Manni}, \citenamefont {Smart},\ and\ \citenamefont
  {Alavi}(2016)}]{LiManni2016Combining}%
  \BibitemOpen
  \bibfield  {author} {\bibinfo {author} {\bibfnamefont {G.}~\bibnamefont
  {Li~Manni}}, \bibinfo {author} {\bibfnamefont {S.~D.}\ \bibnamefont
  {Smart}},\ and\ \bibinfo {author} {\bibfnamefont {A.}~\bibnamefont {Alavi}},\
  }\href {https://doi.org/10.1021/acs.jctc.5b01190} {\bibfield  {journal}
  {\bibinfo  {journal} {J. Chem. Theory Comput.}\ }\textbf {\bibinfo {volume}
  {12}},\ \bibinfo {pages} {1245} (\bibinfo {year} {2016})}\BibitemShut
  {NoStop}%
\bibitem [{\citenamefont {Dobrautz}\ \emph {et~al.}(2021)\citenamefont
  {Dobrautz}, \citenamefont {Weser}, \citenamefont {Bogdanov}, \citenamefont
  {Alavi},\ and\ \citenamefont {Li~Manni}}]{Dobrautz2021Spin}%
  \BibitemOpen
  \bibfield  {author} {\bibinfo {author} {\bibfnamefont {W.}~\bibnamefont
  {Dobrautz}}, \bibinfo {author} {\bibfnamefont {O.}~\bibnamefont {Weser}},
  \bibinfo {author} {\bibfnamefont {N.~A.}\ \bibnamefont {Bogdanov}}, \bibinfo
  {author} {\bibfnamefont {A.}~\bibnamefont {Alavi}},\ and\ \bibinfo {author}
  {\bibfnamefont {G.}~\bibnamefont {Li~Manni}},\ }\href
  {https://doi.org/10.1021/acs.jctc.1c00589} {\bibfield  {journal} {\bibinfo
  {journal} {J. Chem. Theory Comput.}\ }\textbf {\bibinfo {volume} {17}},\
  \bibinfo {pages} {5684} (\bibinfo {year} {2021})}\BibitemShut {NoStop}%
\bibitem [{\citenamefont {{Qiskit Nature PySCF
  developers}}(2024)}]{QiskitNaturePySCF2024Qiskit}%
  \BibitemOpen
  \bibfield  {author} {\bibinfo {author} {\bibnamefont {{Qiskit Nature PySCF
  developers}}},\ }\href@noop {} {}\bibinfo {howpublished}
  {qiskit-nature-pyscf, version 0.4.0,
  \url{https://github.com/qiskit-community/qiskit-nature-pyscf}} (\bibinfo
  {year} {2024})\BibitemShut {NoStop}%
\bibitem [{\citenamefont {Kottmann}\ \emph {et~al.}(2021)\citenamefont
  {Kottmann}, \citenamefont {Alperin-Lea}, \citenamefont {Tamayo-Mendoza},
  \citenamefont {Cervera-Lierta}, \citenamefont {Lavigne}, \citenamefont {Yen},
  \citenamefont {Verteletskyi}, \citenamefont {Schleich}, \citenamefont
  {Anand}, \citenamefont {Degroote}, \citenamefont {Chaney}, \citenamefont
  {Kesibi}, \citenamefont {Curnow}, \citenamefont {Solo}, \citenamefont
  {Tsilimigkounakis}, \citenamefont {Zendejas-Morales}, \citenamefont
  {Izmaylov},\ and\ \citenamefont {Aspuru-Guzik}}]{Kottmann2021Tequila}%
  \BibitemOpen
  \bibfield  {author} {\bibinfo {author} {\bibfnamefont {J.~S.}\ \bibnamefont
  {Kottmann}}, \bibinfo {author} {\bibfnamefont {S.}~\bibnamefont
  {Alperin-Lea}}, \bibinfo {author} {\bibfnamefont {T.}~\bibnamefont
  {Tamayo-Mendoza}}, \bibinfo {author} {\bibfnamefont {A.}~\bibnamefont
  {Cervera-Lierta}}, \bibinfo {author} {\bibfnamefont {C.}~\bibnamefont
  {Lavigne}}, \bibinfo {author} {\bibfnamefont {T.-C.}\ \bibnamefont {Yen}},
  \bibinfo {author} {\bibfnamefont {V.}~\bibnamefont {Verteletskyi}}, \bibinfo
  {author} {\bibfnamefont {P.}~\bibnamefont {Schleich}}, \bibinfo {author}
  {\bibfnamefont {A.}~\bibnamefont {Anand}}, \bibinfo {author} {\bibfnamefont
  {M.}~\bibnamefont {Degroote}}, \bibinfo {author} {\bibfnamefont
  {S.}~\bibnamefont {Chaney}}, \bibinfo {author} {\bibfnamefont
  {M.}~\bibnamefont {Kesibi}}, \bibinfo {author} {\bibfnamefont {N.~G.}\
  \bibnamefont {Curnow}}, \bibinfo {author} {\bibfnamefont {B.}~\bibnamefont
  {Solo}}, \bibinfo {author} {\bibfnamefont {G.}~\bibnamefont
  {Tsilimigkounakis}}, \bibinfo {author} {\bibfnamefont {C.}~\bibnamefont
  {Zendejas-Morales}}, \bibinfo {author} {\bibfnamefont {A.~F.}\ \bibnamefont
  {Izmaylov}},\ and\ \bibinfo {author} {\bibfnamefont {A.}~\bibnamefont
  {Aspuru-Guzik}},\ }\href {https://doi.org/10.1088/2058-9565/abe567}
  {\bibfield  {journal} {\bibinfo  {journal} {Quantum Sci. Technol.}\ }\textbf
  {\bibinfo {volume} {6}},\ \bibinfo {pages} {024009} (\bibinfo {year}
  {2021})}\BibitemShut {NoStop}%
\bibitem [{\citenamefont {Li}\ \emph {et~al.}(2023)\citenamefont {Li},
  \citenamefont {Allcock}, \citenamefont {Cheng}, \citenamefont {Zhang},
  \citenamefont {Chen}, \citenamefont {Mailoa}, \citenamefont {Shuai},\ and\
  \citenamefont {Zhang}}]{Li2023TenCirChem}%
  \BibitemOpen
  \bibfield  {author} {\bibinfo {author} {\bibfnamefont {W.}~\bibnamefont
  {Li}}, \bibinfo {author} {\bibfnamefont {J.}~\bibnamefont {Allcock}},
  \bibinfo {author} {\bibfnamefont {L.}~\bibnamefont {Cheng}}, \bibinfo
  {author} {\bibfnamefont {S.-X.}\ \bibnamefont {Zhang}}, \bibinfo {author}
  {\bibfnamefont {Y.-Q.}\ \bibnamefont {Chen}}, \bibinfo {author}
  {\bibfnamefont {J.~P.}\ \bibnamefont {Mailoa}}, \bibinfo {author}
  {\bibfnamefont {Z.}~\bibnamefont {Shuai}},\ and\ \bibinfo {author}
  {\bibfnamefont {S.}~\bibnamefont {Zhang}},\ }\href
  {https://doi.org/10.1021/acs.jctc.3c00319} {\bibfield  {journal} {\bibinfo
  {journal} {J. Chem. Theory Comput.}\ }\textbf {\bibinfo {volume} {19}},\
  \bibinfo {pages} {3966} (\bibinfo {year} {2023})}\BibitemShut {NoStop}%
\bibitem [{\citenamefont {Senicourt}\ \emph {et~al.}(2022)\citenamefont
  {Senicourt}, \citenamefont {Brown}, \citenamefont {Fleury}, \citenamefont
  {Day}, \citenamefont {Lloyd}, \citenamefont {Coons}, \citenamefont
  {Bieniasz}, \citenamefont {Huntington}, \citenamefont {Garza}, \citenamefont
  {Matsuura}, \citenamefont {Plesch}, \citenamefont {Yamazaki},\ and\
  \citenamefont {Zaribafiyan}}]{Senicourt2022Tangelo}%
  \BibitemOpen
  \bibfield  {author} {\bibinfo {author} {\bibfnamefont {V.}~\bibnamefont
  {Senicourt}}, \bibinfo {author} {\bibfnamefont {J.}~\bibnamefont {Brown}},
  \bibinfo {author} {\bibfnamefont {A.}~\bibnamefont {Fleury}}, \bibinfo
  {author} {\bibfnamefont {R.}~\bibnamefont {Day}}, \bibinfo {author}
  {\bibfnamefont {E.}~\bibnamefont {Lloyd}}, \bibinfo {author} {\bibfnamefont
  {M.~P.}\ \bibnamefont {Coons}}, \bibinfo {author} {\bibfnamefont
  {K.}~\bibnamefont {Bieniasz}}, \bibinfo {author} {\bibfnamefont
  {L.}~\bibnamefont {Huntington}}, \bibinfo {author} {\bibfnamefont {A.~J.}\
  \bibnamefont {Garza}}, \bibinfo {author} {\bibfnamefont {S.}~\bibnamefont
  {Matsuura}}, \bibinfo {author} {\bibfnamefont {R.}~\bibnamefont {Plesch}},
  \bibinfo {author} {\bibfnamefont {T.}~\bibnamefont {Yamazaki}},\ and\
  \bibinfo {author} {\bibfnamefont {A.}~\bibnamefont {Zaribafiyan}},\ }\href
  {https://doi.org/10.48550/arXiv.2206.12424} {}\bibinfo {howpublished}
  {\href{https://arxiv.org/abs/2206.12424}{arXiv:2206.12424}} (\bibinfo {year}
  {2022})\BibitemShut {NoStop}%
\bibitem [{\citenamefont {Wang}\ \emph {et~al.}(2026)\citenamefont {Wang},
  \citenamefont {Sung}, \citenamefont {D'Cunha}, \citenamefont {Hermes},
  \citenamefont {Gujarati}, \citenamefont {Kawashima}, \citenamefont {Ohnishi},
  \citenamefont {Jones}, \citenamefont {Motta},\ and\ \citenamefont
  {Gagliardi}}]{Wang2026Localized}%
  \BibitemOpen
  \bibfield  {author} {\bibinfo {author} {\bibfnamefont {Q.}~\bibnamefont
  {Wang}}, \bibinfo {author} {\bibfnamefont {K.~J.}\ \bibnamefont {Sung}},
  \bibinfo {author} {\bibfnamefont {R.}~\bibnamefont {D'Cunha}}, \bibinfo
  {author} {\bibfnamefont {M.~R.}\ \bibnamefont {Hermes}}, \bibinfo {author}
  {\bibfnamefont {T.}~\bibnamefont {Gujarati}}, \bibinfo {author}
  {\bibfnamefont {Y.}~\bibnamefont {Kawashima}}, \bibinfo {author}
  {\bibfnamefont {Y.-y.}\ \bibnamefont {Ohnishi}}, \bibinfo {author}
  {\bibfnamefont {G.~O.}\ \bibnamefont {Jones}}, \bibinfo {author}
  {\bibfnamefont {M.}~\bibnamefont {Motta}},\ and\ \bibinfo {author}
  {\bibfnamefont {L.}~\bibnamefont {Gagliardi}},\ }\href
  {https://doi.org/10.1073/pnas.2603914123} {\bibfield  {journal} {\bibinfo
  {journal} {Proc. Natl. Acad. Sci. U.S.A.}\ }\textbf {\bibinfo {volume}
  {123}},\ \bibinfo {pages} {e2603914123} (\bibinfo {year} {2026})}\BibitemShut
  {NoStop}%
\bibitem [{\citenamefont {Evangelista}\ \emph {et~al.}(2024)\citenamefont
  {Evangelista}, \citenamefont {Li}, \citenamefont {Verma}, \citenamefont
  {Hannon}, \citenamefont {Schriber}, \citenamefont {Zhang}, \citenamefont
  {Cai}, \citenamefont {Wang}, \citenamefont {He}, \citenamefont {Stair},
  \citenamefont {Huang}, \citenamefont {Huang}, \citenamefont {Misiewicz},
  \citenamefont {Li}, \citenamefont {Marin}, \citenamefont {Zhao},\ and\
  \citenamefont {Burns}}]{Evangelista2024Forte}%
  \BibitemOpen
  \bibfield  {author} {\bibinfo {author} {\bibfnamefont {F.~A.}\ \bibnamefont
  {Evangelista}}, \bibinfo {author} {\bibfnamefont {C.}~\bibnamefont {Li}},
  \bibinfo {author} {\bibfnamefont {P.}~\bibnamefont {Verma}}, \bibinfo
  {author} {\bibfnamefont {K.~P.}\ \bibnamefont {Hannon}}, \bibinfo {author}
  {\bibfnamefont {J.~B.}\ \bibnamefont {Schriber}}, \bibinfo {author}
  {\bibfnamefont {T.}~\bibnamefont {Zhang}}, \bibinfo {author} {\bibfnamefont
  {C.}~\bibnamefont {Cai}}, \bibinfo {author} {\bibfnamefont {S.}~\bibnamefont
  {Wang}}, \bibinfo {author} {\bibfnamefont {N.}~\bibnamefont {He}}, \bibinfo
  {author} {\bibfnamefont {N.~H.}\ \bibnamefont {Stair}}, \bibinfo {author}
  {\bibfnamefont {M.}~\bibnamefont {Huang}}, \bibinfo {author} {\bibfnamefont
  {R.}~\bibnamefont {Huang}}, \bibinfo {author} {\bibfnamefont {J.~P.}\
  \bibnamefont {Misiewicz}}, \bibinfo {author} {\bibfnamefont {S.}~\bibnamefont
  {Li}}, \bibinfo {author} {\bibfnamefont {K.}~\bibnamefont {Marin}}, \bibinfo
  {author} {\bibfnamefont {Z.}~\bibnamefont {Zhao}},\ and\ \bibinfo {author}
  {\bibfnamefont {L.~A.}\ \bibnamefont {Burns}},\ }\href
  {https://doi.org/10.1063/5.0216512} {\bibfield  {journal} {\bibinfo
  {journal} {J. Chem. Phys.}\ }\textbf {\bibinfo {volume} {161}},\ \bibinfo
  {pages} {062502} (\bibinfo {year} {2024})}\BibitemShut {NoStop}%
\bibitem [{\citenamefont {Low}\ \emph {et~al.}(2019)\citenamefont {Low},
  \citenamefont {Bauman}, \citenamefont {Granade}, \citenamefont {Peng},
  \citenamefont {Wiebe}, \citenamefont {Bylaska}, \citenamefont {Wecker},
  \citenamefont {Krishnamoorthy}, \citenamefont {Roetteler}, \citenamefont
  {Kowalski}, \citenamefont {Troyer},\ and\ \citenamefont {Baker}}]{Low2019Q}%
  \BibitemOpen
  \bibfield  {author} {\bibinfo {author} {\bibfnamefont {G.~H.}\ \bibnamefont
  {Low}}, \bibinfo {author} {\bibfnamefont {N.~P.}\ \bibnamefont {Bauman}},
  \bibinfo {author} {\bibfnamefont {C.~E.}\ \bibnamefont {Granade}}, \bibinfo
  {author} {\bibfnamefont {B.}~\bibnamefont {Peng}}, \bibinfo {author}
  {\bibfnamefont {N.}~\bibnamefont {Wiebe}}, \bibinfo {author} {\bibfnamefont
  {E.~J.}\ \bibnamefont {Bylaska}}, \bibinfo {author} {\bibfnamefont
  {D.}~\bibnamefont {Wecker}}, \bibinfo {author} {\bibfnamefont
  {S.}~\bibnamefont {Krishnamoorthy}}, \bibinfo {author} {\bibfnamefont
  {M.}~\bibnamefont {Roetteler}}, \bibinfo {author} {\bibfnamefont
  {K.}~\bibnamefont {Kowalski}}, \bibinfo {author} {\bibfnamefont
  {M.}~\bibnamefont {Troyer}},\ and\ \bibinfo {author} {\bibfnamefont {N.~A.}\
  \bibnamefont {Baker}},\ }\href {https://doi.org/10.48550/arXiv.1904.01131}
  {}\bibinfo {howpublished}
  {\href{https://arxiv.org/abs/1904.01131}{arXiv:1904.01131}} (\bibinfo {year}
  {2019})\BibitemShut {NoStop}%
\bibitem [{\citenamefont {Zahariev}, \citenamefont {Glezakou},\ and\
  \citenamefont {Gordon}(2026)}]{Zahariev2026Quantuma}%
  \BibitemOpen
  \bibfield  {author} {\bibinfo {author} {\bibfnamefont {F.}~\bibnamefont
  {Zahariev}}, \bibinfo {author} {\bibfnamefont {V.-A.}\ \bibnamefont
  {Glezakou}},\ and\ \bibinfo {author} {\bibfnamefont {M.~S.}\ \bibnamefont
  {Gordon}},\ }\href {https://doi.org/10.48550/arXiv.2609.19018} {}\bibinfo
  {howpublished} {\href{https://arxiv.org/abs/2609.19018}{arXiv:2609.19018}}
  (\bibinfo {year} {2026})\BibitemShut {NoStop}%
\bibitem [{\citenamefont {Battaglia}\ \emph {et~al.}(2024)\citenamefont
  {Battaglia}, \citenamefont {Rossmannek}, \citenamefont {Rybkin},
  \citenamefont {Tavernelli},\ and\ \citenamefont
  {Hutter}}]{Battaglia2024General}%
  \BibitemOpen
  \bibfield  {author} {\bibinfo {author} {\bibfnamefont {S.}~\bibnamefont
  {Battaglia}}, \bibinfo {author} {\bibfnamefont {M.}~\bibnamefont
  {Rossmannek}}, \bibinfo {author} {\bibfnamefont {V.~V.}\ \bibnamefont
  {Rybkin}}, \bibinfo {author} {\bibfnamefont {I.}~\bibnamefont {Tavernelli}},\
  and\ \bibinfo {author} {\bibfnamefont {J.}~\bibnamefont {Hutter}},\ }\href
  {https://doi.org/10.1038/s41524-024-01477-2} {\bibfield  {journal} {\bibinfo
  {journal} {npj Comput. Mater.}\ }\textbf {\bibinfo {volume} {10}},\ \bibinfo
  {pages} {297} (\bibinfo {year} {2024})}\BibitemShut {NoStop}%
\bibitem [{\citenamefont {Shiota}\ \emph {et~al.}(2025)\citenamefont {Shiota},
  \citenamefont {Gunst}, \citenamefont {Mori}, \citenamefont {Shiozaki},\ and\
  \citenamefont {Mizukami}}]{Shiota2025Integrating}%
  \BibitemOpen
  \bibfield  {author} {\bibinfo {author} {\bibfnamefont {T.}~\bibnamefont
  {Shiota}}, \bibinfo {author} {\bibfnamefont {K.}~\bibnamefont {Gunst}},
  \bibinfo {author} {\bibfnamefont {T.}~\bibnamefont {Mori}}, \bibinfo {author}
  {\bibfnamefont {T.}~\bibnamefont {Shiozaki}},\ and\ \bibinfo {author}
  {\bibfnamefont {W.}~\bibnamefont {Mizukami}},\ }\href
  {https://doi.org/10.48550/arXiv.2506.18877} {}\bibinfo {howpublished}
  {\href{https://arxiv.org/abs/2506.18877}{arXiv:2506.18877}} (\bibinfo {year}
  {2025})\BibitemShut {NoStop}%
\bibitem [{\citenamefont {Ghasemi}(2026)}]{Ghasemi2026Self}%
  \BibitemOpen
  \bibfield  {author} {\bibinfo {author} {\bibfnamefont {F.}~\bibnamefont
  {Ghasemi}},\ }\href {https://doi.org/10.48550/arXiv.2612.12997} {}\bibinfo
  {howpublished} {\href{https://arxiv.org/abs/2612.12997}{arXiv:2612.12997}}
  (\bibinfo {year} {2026})\BibitemShut {NoStop}%
\bibitem [{\citenamefont {Dobrautz}(2026{\natexlab{b}})}]{Dobrautz2026omq}%
  \BibitemOpen
  \bibfield  {author} {\bibinfo {author} {\bibfnamefont {W.}~\bibnamefont
  {Dobrautz}},\ }\href {https://doi.org/10.5281/zenodo.25467500} {}\bibinfo
  {howpublished} {omq, version 0.1.0,
  \url{https://github.com/AI-4-Quantum/omq}} (\bibinfo {year}
  {2026}{\natexlab{b}}),\ \bibinfo {note}
  {doi:10.5281/zenodo.25467500}\BibitemShut {NoStop}%
\bibitem [{\citenamefont {Fdez.~Galv{\'a}n}\ \emph {et~al.}(2019)\citenamefont
  {Fdez.~Galv{\'a}n}, \citenamefont {Vacher}, \citenamefont {Alavi},
  \citenamefont {Angeli}, \citenamefont {Aquilante}, \citenamefont
  {Autschbach}, \citenamefont {Bao}, \citenamefont {Bokarev}, \citenamefont
  {Bogdanov}, \citenamefont {Carlson}, \citenamefont {Chibotaru}, \citenamefont
  {Creutzberg}, \citenamefont {Dattani}, \citenamefont {Delcey}, \citenamefont
  {Dong}, \citenamefont {Dreuw}, \citenamefont {Freitag}, \citenamefont
  {Frutos}, \citenamefont {Gagliardi}, \citenamefont {Gendron}, \citenamefont
  {Giussani}, \citenamefont {Gonz{\'a}lez}, \citenamefont {Grell},
  \citenamefont {Guo}, \citenamefont {Hoyer}, \citenamefont {Johansson},
  \citenamefont {Keller}, \citenamefont {Knecht}, \citenamefont
  {Kova{\v{c}}evi{\'c}}, \citenamefont {K{\"a}llman}, \citenamefont {Li~Manni},
  \citenamefont {Lundberg}, \citenamefont {Ma}, \citenamefont {Mai},
  \citenamefont {Malhado}, \citenamefont {Malmqvist}, \citenamefont
  {Marquetand}, \citenamefont {Mewes}, \citenamefont {Norell}, \citenamefont
  {Olivucci}, \citenamefont {Oppel}, \citenamefont {Phung}, \citenamefont
  {Pierloot}, \citenamefont {Plasser}, \citenamefont {Reiher}, \citenamefont
  {Sand}, \citenamefont {Schapiro}, \citenamefont {Sharma}, \citenamefont
  {Stein}, \citenamefont {S{\o}rensen}, \citenamefont {Truhlar}, \citenamefont
  {Ugandi}, \citenamefont {Ungur}, \citenamefont {Valentini}, \citenamefont
  {Vancoillie}, \citenamefont {Veryazov}, \citenamefont {Weser}, \citenamefont
  {Weso{\l}owski}, \citenamefont {Widmark}, \citenamefont {Wouters},
  \citenamefont {Zech}, \citenamefont {Zobel},\ and\ \citenamefont
  {Lindh}}]{FdezGalvan2019OpenMolcas}%
  \BibitemOpen
  \bibfield  {author} {\bibinfo {author} {\bibfnamefont {I.}~\bibnamefont
  {Fdez.~Galv{\'a}n}}, \bibinfo {author} {\bibfnamefont {M.}~\bibnamefont
  {Vacher}}, \bibinfo {author} {\bibfnamefont {A.}~\bibnamefont {Alavi}},
  \bibinfo {author} {\bibfnamefont {C.}~\bibnamefont {Angeli}}, \bibinfo
  {author} {\bibfnamefont {F.}~\bibnamefont {Aquilante}}, \bibinfo {author}
  {\bibfnamefont {J.}~\bibnamefont {Autschbach}}, \bibinfo {author}
  {\bibfnamefont {J.~J.}\ \bibnamefont {Bao}}, \bibinfo {author} {\bibfnamefont
  {S.~I.}\ \bibnamefont {Bokarev}}, \bibinfo {author} {\bibfnamefont {N.~A.}\
  \bibnamefont {Bogdanov}}, \bibinfo {author} {\bibfnamefont {R.~K.}\
  \bibnamefont {Carlson}}, \bibinfo {author} {\bibfnamefont {L.~F.}\
  \bibnamefont {Chibotaru}}, \bibinfo {author} {\bibfnamefont {J.}~\bibnamefont
  {Creutzberg}}, \bibinfo {author} {\bibfnamefont {N.}~\bibnamefont {Dattani}},
  \bibinfo {author} {\bibfnamefont {M.~G.}\ \bibnamefont {Delcey}}, \bibinfo
  {author} {\bibfnamefont {S.~S.}\ \bibnamefont {Dong}}, \bibinfo {author}
  {\bibfnamefont {A.}~\bibnamefont {Dreuw}}, \bibinfo {author} {\bibfnamefont
  {L.}~\bibnamefont {Freitag}}, \bibinfo {author} {\bibfnamefont {L.~M.}\
  \bibnamefont {Frutos}}, \bibinfo {author} {\bibfnamefont {L.}~\bibnamefont
  {Gagliardi}}, \bibinfo {author} {\bibfnamefont {F.}~\bibnamefont {Gendron}},
  \bibinfo {author} {\bibfnamefont {A.}~\bibnamefont {Giussani}}, \bibinfo
  {author} {\bibfnamefont {L.}~\bibnamefont {Gonz{\'a}lez}}, \bibinfo {author}
  {\bibfnamefont {G.}~\bibnamefont {Grell}}, \bibinfo {author} {\bibfnamefont
  {M.}~\bibnamefont {Guo}}, \bibinfo {author} {\bibfnamefont {C.~E.}\
  \bibnamefont {Hoyer}}, \bibinfo {author} {\bibfnamefont {M.}~\bibnamefont
  {Johansson}}, \bibinfo {author} {\bibfnamefont {S.}~\bibnamefont {Keller}},
  \bibinfo {author} {\bibfnamefont {S.}~\bibnamefont {Knecht}}, \bibinfo
  {author} {\bibfnamefont {G.}~\bibnamefont {Kova{\v{c}}evi{\'c}}}, \bibinfo
  {author} {\bibfnamefont {E.}~\bibnamefont {K{\"a}llman}}, \bibinfo {author}
  {\bibfnamefont {G.}~\bibnamefont {Li~Manni}}, \bibinfo {author}
  {\bibfnamefont {M.}~\bibnamefont {Lundberg}}, \bibinfo {author}
  {\bibfnamefont {Y.}~\bibnamefont {Ma}}, \bibinfo {author} {\bibfnamefont
  {S.}~\bibnamefont {Mai}}, \bibinfo {author} {\bibfnamefont {J.~P.}\
  \bibnamefont {Malhado}}, \bibinfo {author} {\bibfnamefont {P.~{\AA}.}\
  \bibnamefont {Malmqvist}}, \bibinfo {author} {\bibfnamefont {P.}~\bibnamefont
  {Marquetand}}, \bibinfo {author} {\bibfnamefont {S.~A.}\ \bibnamefont
  {Mewes}}, \bibinfo {author} {\bibfnamefont {J.}~\bibnamefont {Norell}},
  \bibinfo {author} {\bibfnamefont {M.}~\bibnamefont {Olivucci}}, \bibinfo
  {author} {\bibfnamefont {M.}~\bibnamefont {Oppel}}, \bibinfo {author}
  {\bibfnamefont {Q.~M.}\ \bibnamefont {Phung}}, \bibinfo {author}
  {\bibfnamefont {K.}~\bibnamefont {Pierloot}}, \bibinfo {author}
  {\bibfnamefont {F.}~\bibnamefont {Plasser}}, \bibinfo {author} {\bibfnamefont
  {M.}~\bibnamefont {Reiher}}, \bibinfo {author} {\bibfnamefont {A.~M.}\
  \bibnamefont {Sand}}, \bibinfo {author} {\bibfnamefont {I.}~\bibnamefont
  {Schapiro}}, \bibinfo {author} {\bibfnamefont {P.}~\bibnamefont {Sharma}},
  \bibinfo {author} {\bibfnamefont {C.~J.}\ \bibnamefont {Stein}}, \bibinfo
  {author} {\bibfnamefont {L.~K.}\ \bibnamefont {S{\o}rensen}}, \bibinfo
  {author} {\bibfnamefont {D.~G.}\ \bibnamefont {Truhlar}}, \bibinfo {author}
  {\bibfnamefont {M.}~\bibnamefont {Ugandi}}, \bibinfo {author} {\bibfnamefont
  {L.}~\bibnamefont {Ungur}}, \bibinfo {author} {\bibfnamefont
  {A.}~\bibnamefont {Valentini}}, \bibinfo {author} {\bibfnamefont
  {S.}~\bibnamefont {Vancoillie}}, \bibinfo {author} {\bibfnamefont
  {V.}~\bibnamefont {Veryazov}}, \bibinfo {author} {\bibfnamefont
  {O.}~\bibnamefont {Weser}}, \bibinfo {author} {\bibfnamefont {T.~A.}\
  \bibnamefont {Weso{\l}owski}}, \bibinfo {author} {\bibfnamefont {P.-O.}\
  \bibnamefont {Widmark}}, \bibinfo {author} {\bibfnamefont {S.}~\bibnamefont
  {Wouters}}, \bibinfo {author} {\bibfnamefont {A.}~\bibnamefont {Zech}},
  \bibinfo {author} {\bibfnamefont {J.~P.}\ \bibnamefont {Zobel}},\ and\
  \bibinfo {author} {\bibfnamefont {R.}~\bibnamefont {Lindh}},\ }\href
  {https://doi.org/10.1021/acs.jctc.9b00532} {\bibfield  {journal} {\bibinfo
  {journal} {J. Chem. Theory Comput.}\ }\textbf {\bibinfo {volume} {15}},\
  \bibinfo {pages} {5925} (\bibinfo {year} {2019})}\BibitemShut {NoStop}%
\bibitem [{\citenamefont {Li~Manni}\ \emph {et~al.}(2023)\citenamefont
  {Li~Manni}, \citenamefont {Fdez.~Galv{\'a}n}, \citenamefont {Alavi},
  \citenamefont {Aleotti}, \citenamefont {Aquilante}, \citenamefont
  {Autschbach}, \citenamefont {Avagliano}, \citenamefont {Baiardi},
  \citenamefont {Bao}, \citenamefont {Battaglia}, \citenamefont {Birnoschi},
  \citenamefont {Blanco-Gonz{\'a}lez}, \citenamefont {Bokarev}, \citenamefont
  {Broer}, \citenamefont {Cacciari}, \citenamefont {Calio}, \citenamefont
  {Carlson}, \citenamefont {Carvalho~Couto}, \citenamefont {Cerd{\'a}n},
  \citenamefont {Chibotaru}, \citenamefont {Chilton}, \citenamefont {Church},
  \citenamefont {Conti}, \citenamefont {Coriani}, \citenamefont
  {Cu{\'e}llar-Zuquin}, \citenamefont {Daoud}, \citenamefont {Dattani},
  \citenamefont {Decleva}, \citenamefont {de~Graaf}, \citenamefont {Delcey},
  \citenamefont {De~Vico}, \citenamefont {Dobrautz}, \citenamefont {Dong},
  \citenamefont {Feng}, \citenamefont {Ferr{\'e}}, \citenamefont
  {Filatov~(Gulak)}, \citenamefont {Gagliardi}, \citenamefont {Garavelli},
  \citenamefont {Gonz{\'a}lez}, \citenamefont {Guan}, \citenamefont {Guo},
  \citenamefont {Hennefarth}, \citenamefont {Hermes}, \citenamefont {Hoyer},
  \citenamefont {Huix-Rotllant}, \citenamefont {Jaiswal}, \citenamefont
  {Kaiser}, \citenamefont {Kaliakin}, \citenamefont {Khamesian}, \citenamefont
  {King}, \citenamefont {Kochetov}, \citenamefont {Kro{\'s}nicki},
  \citenamefont {Kumaar}, \citenamefont {Larsson}, \citenamefont {Lehtola},
  \citenamefont {Lepetit}, \citenamefont {Lischka}, \citenamefont
  {L{\'o}pez~R{\'i}os}, \citenamefont {Lundberg}, \citenamefont {Ma},
  \citenamefont {Mai}, \citenamefont {Marquetand}, \citenamefont {Merritt},
  \citenamefont {Montorsi}, \citenamefont {M{\"o}rchen}, \citenamefont {Nenov},
  \citenamefont {Nguyen}, \citenamefont {Nishimoto}, \citenamefont {Oakley},
  \citenamefont {Olivucci}, \citenamefont {Oppel}, \citenamefont {Padula},
  \citenamefont {Pandharkar}, \citenamefont {Phung}, \citenamefont {Plasser},
  \citenamefont {Raggi}, \citenamefont {Rebolini}, \citenamefont {Reiher},
  \citenamefont {Rivalta}, \citenamefont {Roca-Sanju{\'a}n}, \citenamefont
  {Romig}, \citenamefont {Safari}, \citenamefont {S{\'a}nchez-Mansilla},
  \citenamefont {Sand}, \citenamefont {Schapiro}, \citenamefont {Scott},
  \citenamefont {Segarra-Mart{\'i}}, \citenamefont {Segatta}, \citenamefont
  {Sergentu}, \citenamefont {Sharma}, \citenamefont {Shepard}, \citenamefont
  {Shu}, \citenamefont {Staab}, \citenamefont {Straatsma}, \citenamefont
  {S{\o}rensen}, \citenamefont {Tenorio}, \citenamefont {Truhlar},
  \citenamefont {Ungur}, \citenamefont {Vacher}, \citenamefont {Veryazov},
  \citenamefont {Vo{\ss}}, \citenamefont {Weser}, \citenamefont {Wu},
  \citenamefont {Yang}, \citenamefont {Yarkony}, \citenamefont {Zhou},
  \citenamefont {Zobel},\ and\ \citenamefont {Lindh}}]{LiManni2023OpenMolcas}%
  \BibitemOpen
  \bibfield  {author} {\bibinfo {author} {\bibfnamefont {G.}~\bibnamefont
  {Li~Manni}}, \bibinfo {author} {\bibfnamefont {I.}~\bibnamefont
  {Fdez.~Galv{\'a}n}}, \bibinfo {author} {\bibfnamefont {A.}~\bibnamefont
  {Alavi}}, \bibinfo {author} {\bibfnamefont {F.}~\bibnamefont {Aleotti}},
  \bibinfo {author} {\bibfnamefont {F.}~\bibnamefont {Aquilante}}, \bibinfo
  {author} {\bibfnamefont {J.}~\bibnamefont {Autschbach}}, \bibinfo {author}
  {\bibfnamefont {D.}~\bibnamefont {Avagliano}}, \bibinfo {author}
  {\bibfnamefont {A.}~\bibnamefont {Baiardi}}, \bibinfo {author} {\bibfnamefont
  {J.~J.}\ \bibnamefont {Bao}}, \bibinfo {author} {\bibfnamefont
  {S.}~\bibnamefont {Battaglia}}, \bibinfo {author} {\bibfnamefont
  {L.}~\bibnamefont {Birnoschi}}, \bibinfo {author} {\bibfnamefont
  {A.}~\bibnamefont {Blanco-Gonz{\'a}lez}}, \bibinfo {author} {\bibfnamefont
  {S.~I.}\ \bibnamefont {Bokarev}}, \bibinfo {author} {\bibfnamefont
  {R.}~\bibnamefont {Broer}}, \bibinfo {author} {\bibfnamefont
  {R.}~\bibnamefont {Cacciari}}, \bibinfo {author} {\bibfnamefont {P.~B.}\
  \bibnamefont {Calio}}, \bibinfo {author} {\bibfnamefont {R.~K.}\ \bibnamefont
  {Carlson}}, \bibinfo {author} {\bibfnamefont {R.}~\bibnamefont
  {Carvalho~Couto}}, \bibinfo {author} {\bibfnamefont {L.}~\bibnamefont
  {Cerd{\'a}n}}, \bibinfo {author} {\bibfnamefont {L.~F.}\ \bibnamefont
  {Chibotaru}}, \bibinfo {author} {\bibfnamefont {N.~F.}\ \bibnamefont
  {Chilton}}, \bibinfo {author} {\bibfnamefont {J.~R.}\ \bibnamefont {Church}},
  \bibinfo {author} {\bibfnamefont {I.}~\bibnamefont {Conti}}, \bibinfo
  {author} {\bibfnamefont {S.}~\bibnamefont {Coriani}}, \bibinfo {author}
  {\bibfnamefont {J.}~\bibnamefont {Cu{\'e}llar-Zuquin}}, \bibinfo {author}
  {\bibfnamefont {R.~E.}\ \bibnamefont {Daoud}}, \bibinfo {author}
  {\bibfnamefont {N.}~\bibnamefont {Dattani}}, \bibinfo {author} {\bibfnamefont
  {P.}~\bibnamefont {Decleva}}, \bibinfo {author} {\bibfnamefont
  {C.}~\bibnamefont {de~Graaf}}, \bibinfo {author} {\bibfnamefont {M.~G.}\
  \bibnamefont {Delcey}}, \bibinfo {author} {\bibfnamefont {L.}~\bibnamefont
  {De~Vico}}, \bibinfo {author} {\bibfnamefont {W.}~\bibnamefont {Dobrautz}},
  \bibinfo {author} {\bibfnamefont {S.~S.}\ \bibnamefont {Dong}}, \bibinfo
  {author} {\bibfnamefont {R.}~\bibnamefont {Feng}}, \bibinfo {author}
  {\bibfnamefont {N.}~\bibnamefont {Ferr{\'e}}}, \bibinfo {author}
  {\bibfnamefont {M.}~\bibnamefont {Filatov~(Gulak)}}, \bibinfo {author}
  {\bibfnamefont {L.}~\bibnamefont {Gagliardi}}, \bibinfo {author}
  {\bibfnamefont {M.}~\bibnamefont {Garavelli}}, \bibinfo {author}
  {\bibfnamefont {L.}~\bibnamefont {Gonz{\'a}lez}}, \bibinfo {author}
  {\bibfnamefont {Y.}~\bibnamefont {Guan}}, \bibinfo {author} {\bibfnamefont
  {M.}~\bibnamefont {Guo}}, \bibinfo {author} {\bibfnamefont {M.~R.}\
  \bibnamefont {Hennefarth}}, \bibinfo {author} {\bibfnamefont {M.~R.}\
  \bibnamefont {Hermes}}, \bibinfo {author} {\bibfnamefont {C.~E.}\
  \bibnamefont {Hoyer}}, \bibinfo {author} {\bibfnamefont {M.}~\bibnamefont
  {Huix-Rotllant}}, \bibinfo {author} {\bibfnamefont {V.~K.}\ \bibnamefont
  {Jaiswal}}, \bibinfo {author} {\bibfnamefont {A.}~\bibnamefont {Kaiser}},
  \bibinfo {author} {\bibfnamefont {D.~S.}\ \bibnamefont {Kaliakin}}, \bibinfo
  {author} {\bibfnamefont {M.}~\bibnamefont {Khamesian}}, \bibinfo {author}
  {\bibfnamefont {D.~S.}\ \bibnamefont {King}}, \bibinfo {author}
  {\bibfnamefont {V.}~\bibnamefont {Kochetov}}, \bibinfo {author}
  {\bibfnamefont {M.}~\bibnamefont {Kro{\'s}nicki}}, \bibinfo {author}
  {\bibfnamefont {A.~A.}\ \bibnamefont {Kumaar}}, \bibinfo {author}
  {\bibfnamefont {E.~D.}\ \bibnamefont {Larsson}}, \bibinfo {author}
  {\bibfnamefont {S.}~\bibnamefont {Lehtola}}, \bibinfo {author} {\bibfnamefont
  {M.-B.}\ \bibnamefont {Lepetit}}, \bibinfo {author} {\bibfnamefont
  {H.}~\bibnamefont {Lischka}}, \bibinfo {author} {\bibfnamefont
  {P.}~\bibnamefont {L{\'o}pez~R{\'i}os}}, \bibinfo {author} {\bibfnamefont
  {M.}~\bibnamefont {Lundberg}}, \bibinfo {author} {\bibfnamefont
  {D.}~\bibnamefont {Ma}}, \bibinfo {author} {\bibfnamefont {S.}~\bibnamefont
  {Mai}}, \bibinfo {author} {\bibfnamefont {P.}~\bibnamefont {Marquetand}},
  \bibinfo {author} {\bibfnamefont {I.~C.~D.}\ \bibnamefont {Merritt}},
  \bibinfo {author} {\bibfnamefont {F.}~\bibnamefont {Montorsi}}, \bibinfo
  {author} {\bibfnamefont {M.}~\bibnamefont {M{\"o}rchen}}, \bibinfo {author}
  {\bibfnamefont {A.}~\bibnamefont {Nenov}}, \bibinfo {author} {\bibfnamefont
  {V.~H.~A.}\ \bibnamefont {Nguyen}}, \bibinfo {author} {\bibfnamefont
  {Y.}~\bibnamefont {Nishimoto}}, \bibinfo {author} {\bibfnamefont {M.~S.}\
  \bibnamefont {Oakley}}, \bibinfo {author} {\bibfnamefont {M.}~\bibnamefont
  {Olivucci}}, \bibinfo {author} {\bibfnamefont {M.}~\bibnamefont {Oppel}},
  \bibinfo {author} {\bibfnamefont {D.}~\bibnamefont {Padula}}, \bibinfo
  {author} {\bibfnamefont {R.}~\bibnamefont {Pandharkar}}, \bibinfo {author}
  {\bibfnamefont {Q.~M.}\ \bibnamefont {Phung}}, \bibinfo {author}
  {\bibfnamefont {F.}~\bibnamefont {Plasser}}, \bibinfo {author} {\bibfnamefont
  {G.}~\bibnamefont {Raggi}}, \bibinfo {author} {\bibfnamefont
  {E.}~\bibnamefont {Rebolini}}, \bibinfo {author} {\bibfnamefont
  {M.}~\bibnamefont {Reiher}}, \bibinfo {author} {\bibfnamefont
  {I.}~\bibnamefont {Rivalta}}, \bibinfo {author} {\bibfnamefont
  {D.}~\bibnamefont {Roca-Sanju{\'a}n}}, \bibinfo {author} {\bibfnamefont
  {T.}~\bibnamefont {Romig}}, \bibinfo {author} {\bibfnamefont {A.~A.}\
  \bibnamefont {Safari}}, \bibinfo {author} {\bibfnamefont {A.}~\bibnamefont
  {S{\'a}nchez-Mansilla}}, \bibinfo {author} {\bibfnamefont {A.~M.}\
  \bibnamefont {Sand}}, \bibinfo {author} {\bibfnamefont {I.}~\bibnamefont
  {Schapiro}}, \bibinfo {author} {\bibfnamefont {T.~R.}\ \bibnamefont {Scott}},
  \bibinfo {author} {\bibfnamefont {J.}~\bibnamefont {Segarra-Mart{\'i}}},
  \bibinfo {author} {\bibfnamefont {F.}~\bibnamefont {Segatta}}, \bibinfo
  {author} {\bibfnamefont {D.-C.}\ \bibnamefont {Sergentu}}, \bibinfo {author}
  {\bibfnamefont {P.}~\bibnamefont {Sharma}}, \bibinfo {author} {\bibfnamefont
  {R.}~\bibnamefont {Shepard}}, \bibinfo {author} {\bibfnamefont
  {Y.}~\bibnamefont {Shu}}, \bibinfo {author} {\bibfnamefont {J.~K.}\
  \bibnamefont {Staab}}, \bibinfo {author} {\bibfnamefont {T.~P.}\ \bibnamefont
  {Straatsma}}, \bibinfo {author} {\bibfnamefont {L.~K.}\ \bibnamefont
  {S{\o}rensen}}, \bibinfo {author} {\bibfnamefont {B.~N.~C.}\ \bibnamefont
  {Tenorio}}, \bibinfo {author} {\bibfnamefont {D.~G.}\ \bibnamefont
  {Truhlar}}, \bibinfo {author} {\bibfnamefont {L.}~\bibnamefont {Ungur}},
  \bibinfo {author} {\bibfnamefont {M.}~\bibnamefont {Vacher}}, \bibinfo
  {author} {\bibfnamefont {V.}~\bibnamefont {Veryazov}}, \bibinfo {author}
  {\bibfnamefont {T.~A.}\ \bibnamefont {Vo{\ss}}}, \bibinfo {author}
  {\bibfnamefont {O.}~\bibnamefont {Weser}}, \bibinfo {author} {\bibfnamefont
  {D.}~\bibnamefont {Wu}}, \bibinfo {author} {\bibfnamefont {X.}~\bibnamefont
  {Yang}}, \bibinfo {author} {\bibfnamefont {D.}~\bibnamefont {Yarkony}},
  \bibinfo {author} {\bibfnamefont {C.}~\bibnamefont {Zhou}}, \bibinfo {author}
  {\bibfnamefont {J.~P.}\ \bibnamefont {Zobel}},\ and\ \bibinfo {author}
  {\bibfnamefont {R.}~\bibnamefont {Lindh}},\ }\href
  {https://doi.org/10.1021/acs.jctc.3c00182} {\bibfield  {journal} {\bibinfo
  {journal} {J. Chem. Theory Comput.}\ }\textbf {\bibinfo {volume} {19}},\
  \bibinfo {pages} {6933} (\bibinfo {year} {2023})}\BibitemShut {NoStop}%
\bibitem [{\citenamefont {Javadi-Abhari}\ \emph {et~al.}(2024)\citenamefont
  {Javadi-Abhari}, \citenamefont {Treinish}, \citenamefont {Krsulich},
  \citenamefont {Wood}, \citenamefont {Lishman}, \citenamefont {Gacon},
  \citenamefont {Martiel}, \citenamefont {Nation}, \citenamefont {Bishop},
  \citenamefont {Cross}, \citenamefont {Johnson},\ and\ \citenamefont
  {Gambetta}}]{JavadiAbhari2024Quantum}%
  \BibitemOpen
  \bibfield  {author} {\bibinfo {author} {\bibfnamefont {A.}~\bibnamefont
  {Javadi-Abhari}}, \bibinfo {author} {\bibfnamefont {M.}~\bibnamefont
  {Treinish}}, \bibinfo {author} {\bibfnamefont {K.}~\bibnamefont {Krsulich}},
  \bibinfo {author} {\bibfnamefont {C.~J.}\ \bibnamefont {Wood}}, \bibinfo
  {author} {\bibfnamefont {J.}~\bibnamefont {Lishman}}, \bibinfo {author}
  {\bibfnamefont {J.}~\bibnamefont {Gacon}}, \bibinfo {author} {\bibfnamefont
  {S.}~\bibnamefont {Martiel}}, \bibinfo {author} {\bibfnamefont {P.~D.}\
  \bibnamefont {Nation}}, \bibinfo {author} {\bibfnamefont {L.~S.}\
  \bibnamefont {Bishop}}, \bibinfo {author} {\bibfnamefont {A.~W.}\
  \bibnamefont {Cross}}, \bibinfo {author} {\bibfnamefont {B.~R.}\ \bibnamefont
  {Johnson}},\ and\ \bibinfo {author} {\bibfnamefont {J.~M.}\ \bibnamefont
  {Gambetta}},\ }\href {https://doi.org/10.48550/arXiv.2405.08810} {}\bibinfo
  {howpublished} {\href{https://arxiv.org/abs/2405.08810}{arXiv:2405.08810}}
  (\bibinfo {year} {2024})\BibitemShut {NoStop}%
\bibitem [{\citenamefont {McArdle}\ \emph {et~al.}(2019)\citenamefont
  {McArdle}, \citenamefont {Jones}, \citenamefont {Endo}, \citenamefont {Li},
  \citenamefont {Benjamin},\ and\ \citenamefont
  {Yuan}}]{McArdle2019Variational}%
  \BibitemOpen
  \bibfield  {author} {\bibinfo {author} {\bibfnamefont {S.}~\bibnamefont
  {McArdle}}, \bibinfo {author} {\bibfnamefont {T.}~\bibnamefont {Jones}},
  \bibinfo {author} {\bibfnamefont {S.}~\bibnamefont {Endo}}, \bibinfo {author}
  {\bibfnamefont {Y.}~\bibnamefont {Li}}, \bibinfo {author} {\bibfnamefont
  {S.~C.}\ \bibnamefont {Benjamin}},\ and\ \bibinfo {author} {\bibfnamefont
  {X.}~\bibnamefont {Yuan}},\ }\href
  {https://doi.org/10.1038/s41534-019-0187-2} {\bibfield  {journal} {\bibinfo
  {journal} {npj Quantum Inf.}\ }\textbf {\bibinfo {volume} {5}},\ \bibinfo
  {pages} {75} (\bibinfo {year} {2019})}\BibitemShut {NoStop}%
\bibitem [{\citenamefont {Barison}\ \emph {et~al.}(2026)\citenamefont
  {Barison}, \citenamefont {Piccinelli}, \citenamefont {Baiardi}, \citenamefont
  {Tacchino},\ and\ \citenamefont {Tavernelli}}]{Barison2026Spin}%
  \BibitemOpen
  \bibfield  {author} {\bibinfo {author} {\bibfnamefont {S.}~\bibnamefont
  {Barison}}, \bibinfo {author} {\bibfnamefont {S.}~\bibnamefont {Piccinelli}},
  \bibinfo {author} {\bibfnamefont {A.}~\bibnamefont {Baiardi}}, \bibinfo
  {author} {\bibfnamefont {F.}~\bibnamefont {Tacchino}},\ and\ \bibinfo
  {author} {\bibfnamefont {I.}~\bibnamefont {Tavernelli}},\ }\href
  {https://doi.org/10.48550/arXiv.2611.18071} {}\bibinfo {howpublished}
  {\href{https://arxiv.org/abs/2611.18071}{arXiv:2611.18071}} (\bibinfo {year}
  {2026})\BibitemShut {NoStop}%
\bibitem [{\citenamefont {Shavitt}(1978)}]{Shavitt1978Matrix}%
  \BibitemOpen
  \bibfield  {author} {\bibinfo {author} {\bibfnamefont {I.}~\bibnamefont
  {Shavitt}},\ }\href {https://doi.org/10.1002/qua.560140803} {\bibfield
  {journal} {\bibinfo  {journal} {Int. J. Quantum Chem.}\ }\textbf {\bibinfo
  {volume} {14}},\ \bibinfo {pages} {5} (\bibinfo {year} {1978})}\BibitemShut
  {NoStop}%
\bibitem [{\citenamefont {Pauncz}(1979)}]{Pauncz1979Spin}%
  \BibitemOpen
  \bibfield  {author} {\bibinfo {author} {\bibfnamefont {R.}~\bibnamefont
  {Pauncz}},\ }\href {https://doi.org/10.1007/978-1-4684-8526-4} {\emph
  {\bibinfo {title} {Spin Eigenfunctions: Construction and Use}}}\ (\bibinfo
  {publisher} {Plenum Press},\ \bibinfo {address} {New York},\ \bibinfo {year}
  {1979})\BibitemShut {NoStop}%
\bibitem [{\citenamefont {Dobrautz}(2019)}]{Dobrautz2019Development}%
  \BibitemOpen
  \bibfield  {author} {\bibinfo {author} {\bibfnamefont {W.}~\bibnamefont
  {Dobrautz}},\ }\href {https://doi.org/10.18419/opus-10593} {Ph.D. thesis},\
  \bibinfo  {school} {Universit{\"a}t Stuttgart} (\bibinfo {year}
  {2019})\BibitemShut {NoStop}%
\bibitem [{\citenamefont {Saki}\ \emph {et~al.}(2024)\citenamefont {Saki},
  \citenamefont {Barison}, \citenamefont {Fuller}, \citenamefont {Garrison},
  \citenamefont {Glick}, \citenamefont {Johnson}, \citenamefont {Mezzacapo},
  \citenamefont {Robledo-Moreno}, \citenamefont {Rossmannek}, \citenamefont
  {Schweigert}, \citenamefont {Sitdikov},\ and\ \citenamefont
  {Sung}}]{Saki2024Qiskit}%
  \BibitemOpen
  \bibfield  {author} {\bibinfo {author} {\bibfnamefont {A.~A.}\ \bibnamefont
  {Saki}}, \bibinfo {author} {\bibfnamefont {S.}~\bibnamefont {Barison}},
  \bibinfo {author} {\bibfnamefont {B.}~\bibnamefont {Fuller}}, \bibinfo
  {author} {\bibfnamefont {J.~R.}\ \bibnamefont {Garrison}}, \bibinfo {author}
  {\bibfnamefont {J.~R.}\ \bibnamefont {Glick}}, \bibinfo {author}
  {\bibfnamefont {C.}~\bibnamefont {Johnson}}, \bibinfo {author} {\bibfnamefont
  {A.}~\bibnamefont {Mezzacapo}}, \bibinfo {author} {\bibfnamefont
  {J.}~\bibnamefont {Robledo-Moreno}}, \bibinfo {author} {\bibfnamefont
  {M.}~\bibnamefont {Rossmannek}}, \bibinfo {author} {\bibfnamefont
  {P.}~\bibnamefont {Schweigert}}, \bibinfo {author} {\bibfnamefont
  {I.}~\bibnamefont {Sitdikov}},\ and\ \bibinfo {author} {\bibfnamefont
  {K.~J.}\ \bibnamefont {Sung}},\ }\href@noop {} {}\bibinfo {howpublished}
  {qiskit-addon-sqd, version 0.13.1,
  \url{https://github.com/Qiskit/qiskit-addon-sqd}} (\bibinfo {year}
  {2024})\BibitemShut {NoStop}%
\bibitem [{\citenamefont {Sugisaki}\ \emph {et~al.}(2025)\citenamefont
  {Sugisaki}, \citenamefont {Kanno}, \citenamefont {Itoko}, \citenamefont
  {Sakuma},\ and\ \citenamefont {Yamamoto}}]{Sugisaki2025Hamiltonian}%
  \BibitemOpen
  \bibfield  {author} {\bibinfo {author} {\bibfnamefont {K.}~\bibnamefont
  {Sugisaki}}, \bibinfo {author} {\bibfnamefont {S.}~\bibnamefont {Kanno}},
  \bibinfo {author} {\bibfnamefont {T.}~\bibnamefont {Itoko}}, \bibinfo
  {author} {\bibfnamefont {R.}~\bibnamefont {Sakuma}},\ and\ \bibinfo {author}
  {\bibfnamefont {N.}~\bibnamefont {Yamamoto}},\ }\href
  {https://doi.org/10.1039/D5CP02202A} {\bibfield  {journal} {\bibinfo
  {journal} {Phys. Chem. Chem. Phys.}\ }\textbf {\bibinfo {volume} {27}},\
  \bibinfo {pages} {20869} (\bibinfo {year} {2025})}\BibitemShut {NoStop}%
\bibitem [{\citenamefont {Chilkuri}\ \emph {et~al.}(2021)\citenamefont
  {Chilkuri}, \citenamefont {Applencourt}, \citenamefont {Gasperich},
  \citenamefont {Loos},\ and\ \citenamefont {Scemama}}]{Chilkuri2021Spin}%
  \BibitemOpen
  \bibfield  {author} {\bibinfo {author} {\bibfnamefont {V.~G.}\ \bibnamefont
  {Chilkuri}}, \bibinfo {author} {\bibfnamefont {T.}~\bibnamefont
  {Applencourt}}, \bibinfo {author} {\bibfnamefont {K.}~\bibnamefont
  {Gasperich}}, \bibinfo {author} {\bibfnamefont {P.-F.}\ \bibnamefont
  {Loos}},\ and\ \bibinfo {author} {\bibfnamefont {A.}~\bibnamefont
  {Scemama}},\ }in\ \href {https://doi.org/10.1016/bs.aiq.2021.04.001} {\emph
  {\bibinfo {booktitle} {New Electron Correlation Methods and their
  Applications, and Use of Atomic Orbitals with Exponential Asymptotes}}},\
  \bibinfo {series} {Advances in Quantum Chemistry}, Vol.~\bibinfo {volume}
  {83},\ \bibinfo {editor} {edited by\ \bibinfo {editor} {\bibfnamefont
  {M.}~\bibnamefont {Musia{\l}}}\ and\ \bibinfo {editor} {\bibfnamefont
  {P.~E.}\ \bibnamefont {Hoggan}}}\ (\bibinfo  {publisher} {Academic Press},\
  \bibinfo {year} {2021})\ pp.\ \bibinfo {pages} {65--81}\BibitemShut {NoStop}%
\bibitem [{\citenamefont {Davidson}(1975)}]{Davidson1975Iterative}%
  \BibitemOpen
  \bibfield  {author} {\bibinfo {author} {\bibfnamefont {E.~R.}\ \bibnamefont
  {Davidson}},\ }\href {https://doi.org/10.1016/0021-9991(75)90065-0}
  {\bibfield  {journal} {\bibinfo  {journal} {J. Comput. Phys.}\ }\textbf
  {\bibinfo {volume} {17}},\ \bibinfo {pages} {87} (\bibinfo {year}
  {1975})}\BibitemShut {NoStop}%
\bibitem [{\citenamefont {Campbell}(2019)}]{Campbell2019Random}%
  \BibitemOpen
  \bibfield  {author} {\bibinfo {author} {\bibfnamefont {E.}~\bibnamefont
  {Campbell}},\ }\href {https://doi.org/10.1103/PhysRevLett.123.070503}
  {\bibfield  {journal} {\bibinfo  {journal} {Phys. Rev. Lett.}\ }\textbf
  {\bibinfo {volume} {123}},\ \bibinfo {pages} {070503} (\bibinfo {year}
  {2019})}\BibitemShut {NoStop}%
\bibitem [{\citenamefont {Lehoucq}, \citenamefont {Sorensen},\ and\
  \citenamefont {Yang}(1998)}]{Lehoucq1998ARPACK}%
  \BibitemOpen
  \bibfield  {author} {\bibinfo {author} {\bibfnamefont {R.~B.}\ \bibnamefont
  {Lehoucq}}, \bibinfo {author} {\bibfnamefont {D.~C.}\ \bibnamefont
  {Sorensen}},\ and\ \bibinfo {author} {\bibfnamefont {C.}~\bibnamefont
  {Yang}},\ }\href {https://doi.org/10.1137/1.9780898719628} {\emph {\bibinfo
  {title} {{ARPACK} Users' Guide: Solution of Large-Scale Eigenvalue Problems
  with Implicitly Restarted {Arnoldi} Methods}}}\ (\bibinfo  {publisher}
  {Society for Industrial and Applied Mathematics},\ \bibinfo {address}
  {Philadelphia, PA},\ \bibinfo {year} {1998})\BibitemShut {NoStop}%
\bibitem [{\citenamefont {Virtanen}\ \emph {et~al.}(2020)\citenamefont
  {Virtanen}, \citenamefont {Gommers}, \citenamefont {Oliphant} \emph
  {et~al.}}]{Virtanen2020SciPy}%
  \BibitemOpen
  \bibfield  {author} {\bibinfo {author} {\bibfnamefont {P.}~\bibnamefont
  {Virtanen}}, \bibinfo {author} {\bibfnamefont {R.}~\bibnamefont {Gommers}},
  \bibinfo {author} {\bibfnamefont {T.~E.}\ \bibnamefont {Oliphant}}, \emph
  {et~al.},\ }\href {https://doi.org/10.1038/s41592-019-0686-2} {\bibfield
  {journal} {\bibinfo  {journal} {Nat. Methods}\ }\textbf {\bibinfo {volume}
  {17}},\ \bibinfo {pages} {261} (\bibinfo {year} {2020})}\BibitemShut
  {NoStop}%
\bibitem [{\citenamefont {Motta}\ \emph {et~al.}(2021)\citenamefont {Motta},
  \citenamefont {Ye}, \citenamefont {McClean}, \citenamefont {Li},
  \citenamefont {Minnich}, \citenamefont {Babbush},\ and\ \citenamefont
  {Chan}}]{Motta2021Low}%
  \BibitemOpen
  \bibfield  {author} {\bibinfo {author} {\bibfnamefont {M.}~\bibnamefont
  {Motta}}, \bibinfo {author} {\bibfnamefont {E.}~\bibnamefont {Ye}}, \bibinfo
  {author} {\bibfnamefont {J.~R.}\ \bibnamefont {McClean}}, \bibinfo {author}
  {\bibfnamefont {Z.}~\bibnamefont {Li}}, \bibinfo {author} {\bibfnamefont
  {A.~J.}\ \bibnamefont {Minnich}}, \bibinfo {author} {\bibfnamefont
  {R.}~\bibnamefont {Babbush}},\ and\ \bibinfo {author} {\bibfnamefont
  {G.~K.-L.}\ \bibnamefont {Chan}},\ }\href
  {https://doi.org/10.1038/s41534-021-00416-z} {\bibfield  {journal} {\bibinfo
  {journal} {npj Quantum Inf.}\ }\textbf {\bibinfo {volume} {7}},\ \bibinfo
  {pages} {83} (\bibinfo {year} {2021})}\BibitemShut {NoStop}%
\bibitem [{\citenamefont {Noodleman}(1981)}]{Noodleman1981Valence}%
  \BibitemOpen
  \bibfield  {author} {\bibinfo {author} {\bibfnamefont {L.}~\bibnamefont
  {Noodleman}},\ }\href {https://doi.org/10.1063/1.440939} {\bibfield
  {journal} {\bibinfo  {journal} {J. Chem. Phys.}\ }\textbf {\bibinfo {volume}
  {74}},\ \bibinfo {pages} {5737} (\bibinfo {year} {1981})}\BibitemShut
  {NoStop}%
\bibitem [{\citenamefont {Mikkelsen}\ and\ \citenamefont
  {Nakagawa}(2025)}]{Mikkelsen2025Quantum}%
  \BibitemOpen
  \bibfield  {author} {\bibinfo {author} {\bibfnamefont {M.}~\bibnamefont
  {Mikkelsen}}\ and\ \bibinfo {author} {\bibfnamefont {Y.~O.}\ \bibnamefont
  {Nakagawa}},\ }\href {https://doi.org/10.1103/75pv-hbrx} {\bibfield
  {journal} {\bibinfo  {journal} {Phys. Rev. Res.}\ }\textbf {\bibinfo {volume}
  {7}},\ \bibinfo {pages} {043043} (\bibinfo {year} {2025})}\BibitemShut
  {NoStop}%
\bibitem [{\citenamefont {Graves}\ \emph {et~al.}(2026)\citenamefont {Graves},
  \citenamefont {Hlatshwayo}, \citenamefont {Kapourniotis},\ and\ \citenamefont
  {Georgopoulos}}]{Graves2026Resource}%
  \BibitemOpen
  \bibfield  {author} {\bibinfo {author} {\bibfnamefont {V.}~\bibnamefont
  {Graves}}, \bibinfo {author} {\bibfnamefont {M.~Q.}\ \bibnamefont
  {Hlatshwayo}}, \bibinfo {author} {\bibfnamefont {T.}~\bibnamefont
  {Kapourniotis}},\ and\ \bibinfo {author} {\bibfnamefont {K.}~\bibnamefont
  {Georgopoulos}},\ }\href {https://doi.org/10.1021/acs.jctc.6c00521}
  {\bibfield  {journal} {\bibinfo  {journal} {J. Chem. Theory Comput.}\
  }\textbf {\bibinfo {volume} {22}},\ \bibinfo {pages} {7642} (\bibinfo {year}
  {2026})}\BibitemShut {NoStop}%
\bibitem [{\citenamefont {Sugisaki}\ \emph {et~al.}(2019)\citenamefont
  {Sugisaki}, \citenamefont {Yamamoto}, \citenamefont {Nakazawa}, \citenamefont
  {Toyota}, \citenamefont {Sato}, \citenamefont {Shiomi},\ and\ \citenamefont
  {Takui}}]{Sugisaki2019Open}%
  \BibitemOpen
  \bibfield  {author} {\bibinfo {author} {\bibfnamefont {K.}~\bibnamefont
  {Sugisaki}}, \bibinfo {author} {\bibfnamefont {S.}~\bibnamefont {Yamamoto}},
  \bibinfo {author} {\bibfnamefont {S.}~\bibnamefont {Nakazawa}}, \bibinfo
  {author} {\bibfnamefont {K.}~\bibnamefont {Toyota}}, \bibinfo {author}
  {\bibfnamefont {K.}~\bibnamefont {Sato}}, \bibinfo {author} {\bibfnamefont
  {D.}~\bibnamefont {Shiomi}},\ and\ \bibinfo {author} {\bibfnamefont
  {T.}~\bibnamefont {Takui}},\ }\href
  {https://doi.org/10.1016/j.cpletx.2018.100002} {\bibfield  {journal}
  {\bibinfo  {journal} {Chem. Phys. Lett.}\ }\textbf {\bibinfo {volume}
  {737}},\ \bibinfo {pages} {100002} (\bibinfo {year} {2019})}\BibitemShut
  {NoStop}%
\bibitem [{\citenamefont {Carbone}\ \emph {et~al.}(2022)\citenamefont
  {Carbone}, \citenamefont {Galli}, \citenamefont {Motta},\ and\ \citenamefont
  {Jones}}]{Carbone2022Quantum}%
  \BibitemOpen
  \bibfield  {author} {\bibinfo {author} {\bibfnamefont {A.}~\bibnamefont
  {Carbone}}, \bibinfo {author} {\bibfnamefont {D.~E.}\ \bibnamefont {Galli}},
  \bibinfo {author} {\bibfnamefont {M.}~\bibnamefont {Motta}},\ and\ \bibinfo
  {author} {\bibfnamefont {B.}~\bibnamefont {Jones}},\ }\href
  {https://doi.org/10.3390/sym14030624} {\bibfield  {journal} {\bibinfo
  {journal} {Symmetry}\ }\textbf {\bibinfo {volume} {14}},\ \bibinfo {pages}
  {624} (\bibinfo {year} {2022})}\BibitemShut {NoStop}%
\bibitem [{\citenamefont {Marti-Dafcik}, \citenamefont {Burton},\ and\
  \citenamefont {Tew}(2025)}]{MartiDafcik2025Spin}%
  \BibitemOpen
  \bibfield  {author} {\bibinfo {author} {\bibfnamefont {D.}~\bibnamefont
  {Marti-Dafcik}}, \bibinfo {author} {\bibfnamefont {H.~G.~A.}\ \bibnamefont
  {Burton}},\ and\ \bibinfo {author} {\bibfnamefont {D.~P.}\ \bibnamefont
  {Tew}},\ }\href {https://doi.org/10.1103/PhysRevResearch.7.013191} {\bibfield
   {journal} {\bibinfo  {journal} {Phys. Rev. Res.}\ }\textbf {\bibinfo
  {volume} {7}},\ \bibinfo {pages} {013191} (\bibinfo {year}
  {2025})}\BibitemShut {NoStop}%
\bibitem [{\citenamefont {Burkat}\ and\ \citenamefont
  {Fitzpatrick}(2025)}]{Burkat2025Quantum}%
  \BibitemOpen
  \bibfield  {author} {\bibinfo {author} {\bibfnamefont {J.}~\bibnamefont
  {Burkat}}\ and\ \bibinfo {author} {\bibfnamefont {N.}~\bibnamefont
  {Fitzpatrick}},\ }\href {https://doi.org/10.48550/arXiv.2506.09151}
  {}\bibinfo {howpublished}
  {\href{https://arxiv.org/abs/2506.09151}{arXiv:2506.09151}} (\bibinfo {year}
  {2025})\BibitemShut {NoStop}%
\bibitem [{\citenamefont {Gandon}\ \emph {et~al.}(2025)\citenamefont {Gandon},
  \citenamefont {Baiardi}, \citenamefont {Rossmannek}, \citenamefont
  {Dobrautz},\ and\ \citenamefont {Tavernelli}}]{Gandon2025Quantum}%
  \BibitemOpen
  \bibfield  {author} {\bibinfo {author} {\bibfnamefont {A.}~\bibnamefont
  {Gandon}}, \bibinfo {author} {\bibfnamefont {A.}~\bibnamefont {Baiardi}},
  \bibinfo {author} {\bibfnamefont {M.}~\bibnamefont {Rossmannek}}, \bibinfo
  {author} {\bibfnamefont {W.}~\bibnamefont {Dobrautz}},\ and\ \bibinfo
  {author} {\bibfnamefont {I.}~\bibnamefont {Tavernelli}},\ }\href
  {https://doi.org/10.1103/dbnd-sl4j} {\bibfield  {journal} {\bibinfo
  {journal} {PRX Quantum}\ }\textbf {\bibinfo {volume} {6}},\ \bibinfo {pages}
  {030306} (\bibinfo {year} {2025})}\BibitemShut {NoStop}%
\bibitem [{\citenamefont {Sung}\ \emph {et~al.}(2026)\citenamefont {Sung},
  \citenamefont {Choi}, \citenamefont {Amico}, \citenamefont {Andrews},
  \citenamefont {Ayantuna}, \citenamefont {Belagali}, \citenamefont
  {Kawashima}, \citenamefont {LaRose}, \citenamefont {Lin}, \citenamefont
  {Omanovic}, \citenamefont {Piccinelli}, \citenamefont {{Robledo Moreno}},
  \citenamefont {Saki}, \citenamefont {Shee}, \citenamefont {Shin},
  \citenamefont {Tasbolatov}, \citenamefont {Tran}, \citenamefont {Ueda},
  \citenamefont {Zhang},\ and\ \citenamefont {Motta}}]{ffsim2026ffsim}%
  \BibitemOpen
  \bibfield  {author} {\bibinfo {author} {\bibfnamefont {K.~J.}\ \bibnamefont
  {Sung}}, \bibinfo {author} {\bibfnamefont {I.}~\bibnamefont {Choi}}, \bibinfo
  {author} {\bibfnamefont {M.}~\bibnamefont {Amico}}, \bibinfo {author}
  {\bibfnamefont {B.}~\bibnamefont {Andrews}}, \bibinfo {author} {\bibfnamefont
  {E.}~\bibnamefont {Ayantuna}}, \bibinfo {author} {\bibfnamefont
  {H.}~\bibnamefont {Belagali}}, \bibinfo {author} {\bibfnamefont
  {Y.}~\bibnamefont {Kawashima}}, \bibinfo {author} {\bibfnamefont
  {R.}~\bibnamefont {LaRose}}, \bibinfo {author} {\bibfnamefont {W.-H.}\
  \bibnamefont {Lin}}, \bibinfo {author} {\bibfnamefont {D.}~\bibnamefont
  {Omanovic}}, \bibinfo {author} {\bibfnamefont {S.}~\bibnamefont
  {Piccinelli}}, \bibinfo {author} {\bibfnamefont {J.}~\bibnamefont {{Robledo
  Moreno}}}, \bibinfo {author} {\bibfnamefont {A.~A.}\ \bibnamefont {Saki}},
  \bibinfo {author} {\bibfnamefont {J.}~\bibnamefont {Shee}}, \bibinfo {author}
  {\bibfnamefont {S.}~\bibnamefont {Shin}}, \bibinfo {author} {\bibfnamefont
  {S.}~\bibnamefont {Tasbolatov}}, \bibinfo {author} {\bibfnamefont {M.~C.}\
  \bibnamefont {Tran}}, \bibinfo {author} {\bibfnamefont {K.}~\bibnamefont
  {Ueda}}, \bibinfo {author} {\bibfnamefont {H.}~\bibnamefont {Zhang}},\ and\
  \bibinfo {author} {\bibfnamefont {M.}~\bibnamefont {Motta}},\ }\href
  {https://doi.org/10.22331/q-2026-11-27-2287} {\bibfield  {journal} {\bibinfo
  {journal} {Quantum}\ }\textbf {\bibinfo {volume} {10}},\ \bibinfo {pages}
  {2287} (\bibinfo {year} {2026})}\BibitemShut {NoStop}%
\bibitem [{\citenamefont {Ceriotti}, \citenamefont {More},\ and\ \citenamefont
  {Manolopoulos}(2014)}]{Ceriotti2014iPI}%
  \BibitemOpen
  \bibfield  {author} {\bibinfo {author} {\bibfnamefont {M.}~\bibnamefont
  {Ceriotti}}, \bibinfo {author} {\bibfnamefont {J.}~\bibnamefont {More}},\
  and\ \bibinfo {author} {\bibfnamefont {D.~E.}\ \bibnamefont {Manolopoulos}},\
  }\href {https://doi.org/10.1016/j.cpc.2013.10.027} {\bibfield  {journal}
  {\bibinfo  {journal} {Comput. Phys. Commun.}\ }\textbf {\bibinfo {volume}
  {185}},\ \bibinfo {pages} {1019} (\bibinfo {year} {2014})}\BibitemShut
  {NoStop}%
\bibitem [{\citenamefont {Kapil}\ \emph {et~al.}(2019)\citenamefont {Kapil},
  \citenamefont {Rossi}, \citenamefont {Marsalek}, \citenamefont {Petraglia},
  \citenamefont {Litman}, \citenamefont {Spura}, \citenamefont {Cheng},
  \citenamefont {Cuzzocrea}, \citenamefont {Mei{\ss}ner}, \citenamefont
  {Wilkins} \emph {et~al.}}]{Kapil2019iPI}%
  \BibitemOpen
  \bibfield  {author} {\bibinfo {author} {\bibfnamefont {V.}~\bibnamefont
  {Kapil}}, \bibinfo {author} {\bibfnamefont {M.}~\bibnamefont {Rossi}},
  \bibinfo {author} {\bibfnamefont {O.}~\bibnamefont {Marsalek}}, \bibinfo
  {author} {\bibfnamefont {R.}~\bibnamefont {Petraglia}}, \bibinfo {author}
  {\bibfnamefont {Y.}~\bibnamefont {Litman}}, \bibinfo {author} {\bibfnamefont
  {T.}~\bibnamefont {Spura}}, \bibinfo {author} {\bibfnamefont
  {B.}~\bibnamefont {Cheng}}, \bibinfo {author} {\bibfnamefont
  {A.}~\bibnamefont {Cuzzocrea}}, \bibinfo {author} {\bibfnamefont {R.~H.}\
  \bibnamefont {Mei{\ss}ner}}, \bibinfo {author} {\bibfnamefont {D.~M.}\
  \bibnamefont {Wilkins}}, \emph {et~al.},\ }\href
  {https://doi.org/10.1016/j.cpc.2018.09.020} {\bibfield  {journal} {\bibinfo
  {journal} {Comput. Phys. Commun.}\ }\textbf {\bibinfo {volume} {236}},\
  \bibinfo {pages} {214} (\bibinfo {year} {2019})}\BibitemShut {NoStop}%
\bibitem [{\citenamefont {Docken}\ and\ \citenamefont
  {Hinze}(1972)}]{Docken1972LiH}%
  \BibitemOpen
  \bibfield  {author} {\bibinfo {author} {\bibfnamefont {K.~K.}\ \bibnamefont
  {Docken}}\ and\ \bibinfo {author} {\bibfnamefont {J.}~\bibnamefont {Hinze}},\
  }\href {https://doi.org/10.1063/1.1678164} {\bibfield  {journal} {\bibinfo
  {journal} {J. Chem. Phys.}\ }\textbf {\bibinfo {volume} {57}},\ \bibinfo
  {pages} {4928} (\bibinfo {year} {1972})}\BibitemShut {NoStop}%
\bibitem [{\citenamefont {Werner}\ and\ \citenamefont
  {Meyer}(1981)}]{Werner1981Quadratically}%
  \BibitemOpen
  \bibfield  {author} {\bibinfo {author} {\bibfnamefont {H.-J.}\ \bibnamefont
  {Werner}}\ and\ \bibinfo {author} {\bibfnamefont {W.}~\bibnamefont {Meyer}},\
  }\href {https://doi.org/10.1063/1.440892} {\bibfield  {journal} {\bibinfo
  {journal} {J. Chem. Phys.}\ }\textbf {\bibinfo {volume} {74}},\ \bibinfo
  {pages} {5794} (\bibinfo {year} {1981})}\BibitemShut {NoStop}%
\bibitem [{\citenamefont {Sun}\ \emph {et~al.}(2020)\citenamefont {Sun},
  \citenamefont {Zhang}, \citenamefont {Banerjee}, \citenamefont {Bao},
  \citenamefont {Barbry}, \citenamefont {Blunt}, \citenamefont {Bogdanov},
  \citenamefont {Booth}, \citenamefont {Chen}, \citenamefont {Cui},
  \citenamefont {Eriksen}, \citenamefont {Gao}, \citenamefont {Guo},
  \citenamefont {Hermann}, \citenamefont {Hermes}, \citenamefont {Koh},
  \citenamefont {Koval}, \citenamefont {Lehtola}, \citenamefont {Li},
  \citenamefont {Liu}, \citenamefont {Mardirossian}, \citenamefont {McClain},
  \citenamefont {Motta}, \citenamefont {Mussard}, \citenamefont {Pham},
  \citenamefont {Pulkin}, \citenamefont {Purwanto}, \citenamefont {Robinson},
  \citenamefont {Ronca}, \citenamefont {Sayfutyarova}, \citenamefont
  {Scheurer}, \citenamefont {Schurkus}, \citenamefont {Smith}, \citenamefont
  {Sun}, \citenamefont {Sun}, \citenamefont {Upadhyay}, \citenamefont {Wagner},
  \citenamefont {Wang}, \citenamefont {White}, \citenamefont {Whitfield},
  \citenamefont {Williamson}, \citenamefont {Wouters}, \citenamefont {Yang},
  \citenamefont {Yu}, \citenamefont {Zhu}, \citenamefont {Berkelbach},
  \citenamefont {Sharma}, \citenamefont {Sokolov},\ and\ \citenamefont
  {Chan}}]{Sun2020Recent}%
  \BibitemOpen
  \bibfield  {author} {\bibinfo {author} {\bibfnamefont {Q.}~\bibnamefont
  {Sun}}, \bibinfo {author} {\bibfnamefont {X.}~\bibnamefont {Zhang}}, \bibinfo
  {author} {\bibfnamefont {S.}~\bibnamefont {Banerjee}}, \bibinfo {author}
  {\bibfnamefont {P.}~\bibnamefont {Bao}}, \bibinfo {author} {\bibfnamefont
  {M.}~\bibnamefont {Barbry}}, \bibinfo {author} {\bibfnamefont {N.~S.}\
  \bibnamefont {Blunt}}, \bibinfo {author} {\bibfnamefont {N.~A.}\ \bibnamefont
  {Bogdanov}}, \bibinfo {author} {\bibfnamefont {G.~H.}\ \bibnamefont {Booth}},
  \bibinfo {author} {\bibfnamefont {J.}~\bibnamefont {Chen}}, \bibinfo {author}
  {\bibfnamefont {Z.-H.}\ \bibnamefont {Cui}}, \bibinfo {author} {\bibfnamefont
  {J.~J.}\ \bibnamefont {Eriksen}}, \bibinfo {author} {\bibfnamefont
  {Y.}~\bibnamefont {Gao}}, \bibinfo {author} {\bibfnamefont {S.}~\bibnamefont
  {Guo}}, \bibinfo {author} {\bibfnamefont {J.}~\bibnamefont {Hermann}},
  \bibinfo {author} {\bibfnamefont {M.~R.}\ \bibnamefont {Hermes}}, \bibinfo
  {author} {\bibfnamefont {K.}~\bibnamefont {Koh}}, \bibinfo {author}
  {\bibfnamefont {P.}~\bibnamefont {Koval}}, \bibinfo {author} {\bibfnamefont
  {S.}~\bibnamefont {Lehtola}}, \bibinfo {author} {\bibfnamefont
  {Z.}~\bibnamefont {Li}}, \bibinfo {author} {\bibfnamefont {J.}~\bibnamefont
  {Liu}}, \bibinfo {author} {\bibfnamefont {N.}~\bibnamefont {Mardirossian}},
  \bibinfo {author} {\bibfnamefont {J.~D.}\ \bibnamefont {McClain}}, \bibinfo
  {author} {\bibfnamefont {M.}~\bibnamefont {Motta}}, \bibinfo {author}
  {\bibfnamefont {B.}~\bibnamefont {Mussard}}, \bibinfo {author} {\bibfnamefont
  {H.~Q.}\ \bibnamefont {Pham}}, \bibinfo {author} {\bibfnamefont
  {A.}~\bibnamefont {Pulkin}}, \bibinfo {author} {\bibfnamefont
  {W.}~\bibnamefont {Purwanto}}, \bibinfo {author} {\bibfnamefont {P.~J.}\
  \bibnamefont {Robinson}}, \bibinfo {author} {\bibfnamefont {E.}~\bibnamefont
  {Ronca}}, \bibinfo {author} {\bibfnamefont {E.~R.}\ \bibnamefont
  {Sayfutyarova}}, \bibinfo {author} {\bibfnamefont {M.}~\bibnamefont
  {Scheurer}}, \bibinfo {author} {\bibfnamefont {H.~F.}\ \bibnamefont
  {Schurkus}}, \bibinfo {author} {\bibfnamefont {J.~E.~T.}\ \bibnamefont
  {Smith}}, \bibinfo {author} {\bibfnamefont {C.}~\bibnamefont {Sun}}, \bibinfo
  {author} {\bibfnamefont {S.-N.}\ \bibnamefont {Sun}}, \bibinfo {author}
  {\bibfnamefont {S.}~\bibnamefont {Upadhyay}}, \bibinfo {author}
  {\bibfnamefont {L.~K.}\ \bibnamefont {Wagner}}, \bibinfo {author}
  {\bibfnamefont {X.}~\bibnamefont {Wang}}, \bibinfo {author} {\bibfnamefont
  {A.}~\bibnamefont {White}}, \bibinfo {author} {\bibfnamefont {J.~D.}\
  \bibnamefont {Whitfield}}, \bibinfo {author} {\bibfnamefont {M.~J.}\
  \bibnamefont {Williamson}}, \bibinfo {author} {\bibfnamefont
  {S.}~\bibnamefont {Wouters}}, \bibinfo {author} {\bibfnamefont
  {J.}~\bibnamefont {Yang}}, \bibinfo {author} {\bibfnamefont {J.~M.}\
  \bibnamefont {Yu}}, \bibinfo {author} {\bibfnamefont {T.}~\bibnamefont
  {Zhu}}, \bibinfo {author} {\bibfnamefont {T.~C.}\ \bibnamefont {Berkelbach}},
  \bibinfo {author} {\bibfnamefont {S.}~\bibnamefont {Sharma}}, \bibinfo
  {author} {\bibfnamefont {A.~Y.}\ \bibnamefont {Sokolov}},\ and\ \bibinfo
  {author} {\bibfnamefont {G.~K.-L.}\ \bibnamefont {Chan}},\ }\href
  {https://doi.org/10.1063/5.0006074} {\bibfield  {journal} {\bibinfo
  {journal} {J. Chem. Phys.}\ }\textbf {\bibinfo {volume} {153}},\ \bibinfo
  {pages} {024109} (\bibinfo {year} {2020})}\BibitemShut {NoStop}%
\bibitem [{\citenamefont {Li~Manni}, \citenamefont {Dobrautz},\ and\
  \citenamefont {Alavi}(2020)}]{LiManni2020Compression}%
  \BibitemOpen
  \bibfield  {author} {\bibinfo {author} {\bibfnamefont {G.}~\bibnamefont
  {Li~Manni}}, \bibinfo {author} {\bibfnamefont {W.}~\bibnamefont {Dobrautz}},\
  and\ \bibinfo {author} {\bibfnamefont {A.}~\bibnamefont {Alavi}},\ }\href
  {https://doi.org/10.1021/acs.jctc.9b01013} {\bibfield  {journal} {\bibinfo
  {journal} {J. Chem. Theory Comput.}\ }\textbf {\bibinfo {volume} {16}},\
  \bibinfo {pages} {2202} (\bibinfo {year} {2020})}\BibitemShut {NoStop}%
\bibitem [{\citenamefont {Li~Manni}\ \emph {et~al.}(2021)\citenamefont
  {Li~Manni}, \citenamefont {Dobrautz}, \citenamefont {Bogdanov}, \citenamefont
  {Guther},\ and\ \citenamefont {Alavi}}]{LiManni2021Resolution}%
  \BibitemOpen
  \bibfield  {author} {\bibinfo {author} {\bibfnamefont {G.}~\bibnamefont
  {Li~Manni}}, \bibinfo {author} {\bibfnamefont {W.}~\bibnamefont {Dobrautz}},
  \bibinfo {author} {\bibfnamefont {N.~A.}\ \bibnamefont {Bogdanov}}, \bibinfo
  {author} {\bibfnamefont {K.}~\bibnamefont {Guther}},\ and\ \bibinfo {author}
  {\bibfnamefont {A.}~\bibnamefont {Alavi}},\ }\href
  {https://doi.org/10.1021/acs.jpca.1c00397} {\bibfield  {journal} {\bibinfo
  {journal} {J. Phys. Chem. A}\ }\textbf {\bibinfo {volume} {125}},\ \bibinfo
  {pages} {4727} (\bibinfo {year} {2021})}\BibitemShut {NoStop}%
\bibitem [{\citenamefont {Dobrautz}\ \emph
  {et~al.}(2022{\natexlab{a}})\citenamefont {Dobrautz}, \citenamefont
  {Katukuri}, \citenamefont {Bogdanov}, \citenamefont {Kats}, \citenamefont
  {Li~Manni},\ and\ \citenamefont {Alavi}}]{Dobrautz2022Combined}%
  \BibitemOpen
  \bibfield  {author} {\bibinfo {author} {\bibfnamefont {W.}~\bibnamefont
  {Dobrautz}}, \bibinfo {author} {\bibfnamefont {V.~M.}\ \bibnamefont
  {Katukuri}}, \bibinfo {author} {\bibfnamefont {N.~A.}\ \bibnamefont
  {Bogdanov}}, \bibinfo {author} {\bibfnamefont {D.}~\bibnamefont {Kats}},
  \bibinfo {author} {\bibfnamefont {G.}~\bibnamefont {Li~Manni}},\ and\
  \bibinfo {author} {\bibfnamefont {A.}~\bibnamefont {Alavi}},\ }\href
  {https://doi.org/10.1103/PhysRevB.105.195123} {\bibfield  {journal} {\bibinfo
   {journal} {Phys. Rev. B}\ }\textbf {\bibinfo {volume} {105}},\ \bibinfo
  {pages} {195123} (\bibinfo {year} {2022}{\natexlab{a}})}\BibitemShut
  {NoStop}%
\bibitem [{\citenamefont {Dunning}(1989)}]{Dunning1989Gaussian}%
  \BibitemOpen
  \bibfield  {author} {\bibinfo {author} {\bibfnamefont {T.~H.}\ \bibnamefont
  {Dunning}, \bibfnamefont {Jr.}},\ }\href {https://doi.org/10.1063/1.456153}
  {\bibfield  {journal} {\bibinfo  {journal} {J. Chem. Phys.}\ }\textbf
  {\bibinfo {volume} {90}},\ \bibinfo {pages} {1007} (\bibinfo {year}
  {1989})}\BibitemShut {NoStop}%
\bibitem [{\citenamefont {Widmark}, \citenamefont {Malmqvist},\ and\
  \citenamefont {Roos}(1990)}]{Widmark1990Density}%
  \BibitemOpen
  \bibfield  {author} {\bibinfo {author} {\bibfnamefont {P.-O.}\ \bibnamefont
  {Widmark}}, \bibinfo {author} {\bibfnamefont {P.-{\AA}.}\ \bibnamefont
  {Malmqvist}},\ and\ \bibinfo {author} {\bibfnamefont {B.~O.}\ \bibnamefont
  {Roos}},\ }\href {https://doi.org/10.1007/BF01120130} {\bibfield  {journal}
  {\bibinfo  {journal} {Theor. Chim. Acta}\ }\textbf {\bibinfo {volume} {77}},\
  \bibinfo {pages} {291} (\bibinfo {year} {1990})}\BibitemShut {NoStop}%
\bibitem [{\citenamefont {Roos}\ \emph {et~al.}(2004)\citenamefont {Roos},
  \citenamefont {Lindh}, \citenamefont {Malmqvist}, \citenamefont {Veryazov},\
  and\ \citenamefont {Widmark}}]{Roos2004Main}%
  \BibitemOpen
  \bibfield  {author} {\bibinfo {author} {\bibfnamefont {B.~O.}\ \bibnamefont
  {Roos}}, \bibinfo {author} {\bibfnamefont {R.}~\bibnamefont {Lindh}},
  \bibinfo {author} {\bibfnamefont {P.-{\AA}.}\ \bibnamefont {Malmqvist}},
  \bibinfo {author} {\bibfnamefont {V.}~\bibnamefont {Veryazov}},\ and\
  \bibinfo {author} {\bibfnamefont {P.-O.}\ \bibnamefont {Widmark}},\ }\href
  {https://doi.org/10.1021/jp031064+} {\bibfield  {journal} {\bibinfo
  {journal} {J. Phys. Chem. A}\ }\textbf {\bibinfo {volume} {108}},\ \bibinfo
  {pages} {2851} (\bibinfo {year} {2004})}\BibitemShut {NoStop}%
\bibitem [{\citenamefont {Roos}\ \emph {et~al.}(2005)\citenamefont {Roos},
  \citenamefont {Lindh}, \citenamefont {Malmqvist}, \citenamefont {Veryazov},\
  and\ \citenamefont {Widmark}}]{Roos2005New}%
  \BibitemOpen
  \bibfield  {author} {\bibinfo {author} {\bibfnamefont {B.~O.}\ \bibnamefont
  {Roos}}, \bibinfo {author} {\bibfnamefont {R.}~\bibnamefont {Lindh}},
  \bibinfo {author} {\bibfnamefont {P.-{\AA}.}\ \bibnamefont {Malmqvist}},
  \bibinfo {author} {\bibfnamefont {V.}~\bibnamefont {Veryazov}},\ and\
  \bibinfo {author} {\bibfnamefont {P.-O.}\ \bibnamefont {Widmark}},\ }\href
  {https://doi.org/10.1021/jp0581126} {\bibfield  {journal} {\bibinfo
  {journal} {J. Phys. Chem. A}\ }\textbf {\bibinfo {volume} {109}},\ \bibinfo
  {pages} {6575} (\bibinfo {year} {2005})}\BibitemShut {NoStop}%
\bibitem [{\citenamefont {Douglas}\ and\ \citenamefont
  {Kroll}(1974)}]{Douglas1974Quantum}%
  \BibitemOpen
  \bibfield  {author} {\bibinfo {author} {\bibfnamefont {M.}~\bibnamefont
  {Douglas}}\ and\ \bibinfo {author} {\bibfnamefont {N.~M.}\ \bibnamefont
  {Kroll}},\ }\href {https://doi.org/10.1016/0003-4916(74)90333-9} {\bibfield
  {journal} {\bibinfo  {journal} {Ann. Phys.}\ }\textbf {\bibinfo {volume}
  {82}},\ \bibinfo {pages} {89} (\bibinfo {year} {1974})}\BibitemShut {NoStop}%
\bibitem [{\citenamefont {Hess}(1986)}]{Hess1986Relativistic}%
  \BibitemOpen
  \bibfield  {author} {\bibinfo {author} {\bibfnamefont {B.~A.}\ \bibnamefont
  {Hess}},\ }\href {https://doi.org/10.1103/PhysRevA.33.3742} {\bibfield
  {journal} {\bibinfo  {journal} {Phys. Rev. A}\ }\textbf {\bibinfo {volume}
  {33}},\ \bibinfo {pages} {3742} (\bibinfo {year} {1986})}\BibitemShut
  {NoStop}%
\bibitem [{\citenamefont {Edmiston}\ and\ \citenamefont
  {Ruedenberg}(1963)}]{Edmiston1963Localized}%
  \BibitemOpen
  \bibfield  {author} {\bibinfo {author} {\bibfnamefont {C.}~\bibnamefont
  {Edmiston}}\ and\ \bibinfo {author} {\bibfnamefont {K.}~\bibnamefont
  {Ruedenberg}},\ }\href {https://doi.org/10.1103/RevModPhys.35.457} {\bibfield
   {journal} {\bibinfo  {journal} {Rev. Mod. Phys.}\ }\textbf {\bibinfo
  {volume} {35}},\ \bibinfo {pages} {457} (\bibinfo {year} {1963})}\BibitemShut
  {NoStop}%
\bibitem [{\citenamefont
  {Dobrautz}(2026{\natexlab{c}})}]{Dobrautz2026OpenMolcasSocket}%
  \BibitemOpen
  \bibfield  {author} {\bibinfo {author} {\bibfnamefont {W.}~\bibnamefont
  {Dobrautz}},\ }\href {https://doi.org/10.5281/zenodo.25467506} {}\bibinfo
  {howpublished} {openmolcas-socket-solver (fork of OpenMolcas), version
  socket-solver-v1.0.0,
  \url{https://github.com/AI-4-Quantum/openmolcas-socket-solver}} (\bibinfo
  {year} {2026}{\natexlab{c}}),\ \bibinfo {note}
  {doi:10.5281/zenodo.25467506}\BibitemShut {NoStop}%
\bibitem [{\citenamefont {Prentice}, \citenamefont {Coe},\ and\ \citenamefont
  {Paterson}(2023{\natexlab{a}})}]{Prentice2023Modular}%
  \BibitemOpen
  \bibfield  {author} {\bibinfo {author} {\bibfnamefont {A.~W.}\ \bibnamefont
  {Prentice}}, \bibinfo {author} {\bibfnamefont {J.~P.}\ \bibnamefont {Coe}},\
  and\ \bibinfo {author} {\bibfnamefont {M.~J.}\ \bibnamefont {Paterson}},\
  }\href {https://doi.org/10.1021/acs.jctc.3c00897} {\bibfield  {journal}
  {\bibinfo  {journal} {J. Chem. Theory Comput.}\ }\textbf {\bibinfo {volume}
  {19}},\ \bibinfo {pages} {9161} (\bibinfo {year}
  {2023}{\natexlab{a}})}\BibitemShut {NoStop}%
\bibitem [{\citenamefont {Prentice}, \citenamefont {Coe},\ and\ \citenamefont
  {Paterson}(2023{\natexlab{b}})}]{Prentice2023GeneralSCI}%
  \BibitemOpen
  \bibfield  {author} {\bibinfo {author} {\bibfnamefont {A.~W.}\ \bibnamefont
  {Prentice}}, \bibinfo {author} {\bibfnamefont {J.~P.}\ \bibnamefont {Coe}},\
  and\ \bibinfo {author} {\bibfnamefont {M.~J.}\ \bibnamefont {Paterson}},\
  }\href {https://doi.org/10.5281/zenodo.10203394} {}\bibinfo {howpublished}
  {GeneralSCI, version 1.0, Zenodo} (\bibinfo {year} {2023}{\natexlab{b}}),\
  \bibinfo {note} {doi:10.5281/zenodo.10203394}\BibitemShut {NoStop}%
\bibitem [{\citenamefont {Gillum}\ \emph {et~al.}(1976)\citenamefont {Gillum},
  \citenamefont {Frankel}, \citenamefont {Foner},\ and\ \citenamefont
  {Holm}}]{Gillum1976Synthetic}%
  \BibitemOpen
  \bibfield  {author} {\bibinfo {author} {\bibfnamefont {W.~O.}\ \bibnamefont
  {Gillum}}, \bibinfo {author} {\bibfnamefont {R.~B.}\ \bibnamefont {Frankel}},
  \bibinfo {author} {\bibfnamefont {S.}~\bibnamefont {Foner}},\ and\ \bibinfo
  {author} {\bibfnamefont {R.~H.}\ \bibnamefont {Holm}},\ }\href
  {https://doi.org/10.1021/ic50159a023} {\bibfield  {journal} {\bibinfo
  {journal} {Inorg. Chem.}\ }\textbf {\bibinfo {volume} {15}},\ \bibinfo
  {pages} {1095} (\bibinfo {year} {1976})}\BibitemShut {NoStop}%
\bibitem [{\citenamefont {Mejuto-Zaera}\ \emph {et~al.}(2022)\citenamefont
  {Mejuto-Zaera}, \citenamefont {Tzeli}, \citenamefont {Williams-Young},
  \citenamefont {Tubman}, \citenamefont {Matou{\v{s}}ek}, \citenamefont
  {Brabec}, \citenamefont {Veis}, \citenamefont {Xantheas},\ and\ \citenamefont
  {de~Jong}}]{MejutoZaera2022Effect}%
  \BibitemOpen
  \bibfield  {author} {\bibinfo {author} {\bibfnamefont {C.}~\bibnamefont
  {Mejuto-Zaera}}, \bibinfo {author} {\bibfnamefont {D.}~\bibnamefont {Tzeli}},
  \bibinfo {author} {\bibfnamefont {D.}~\bibnamefont {Williams-Young}},
  \bibinfo {author} {\bibfnamefont {N.~M.}\ \bibnamefont {Tubman}}, \bibinfo
  {author} {\bibfnamefont {M.}~\bibnamefont {Matou{\v{s}}ek}}, \bibinfo
  {author} {\bibfnamefont {J.}~\bibnamefont {Brabec}}, \bibinfo {author}
  {\bibfnamefont {L.}~\bibnamefont {Veis}}, \bibinfo {author} {\bibfnamefont
  {S.~S.}\ \bibnamefont {Xantheas}},\ and\ \bibinfo {author} {\bibfnamefont
  {W.~A.}\ \bibnamefont {de~Jong}},\ }\href
  {https://doi.org/10.1021/acs.jctc.1c00830} {\bibfield  {journal} {\bibinfo
  {journal} {J. Chem. Theory Comput.}\ }\textbf {\bibinfo {volume} {18}},\
  \bibinfo {pages} {687} (\bibinfo {year} {2022})}\BibitemShut {NoStop}%
\bibitem [{\citenamefont {Brunander}, \citenamefont {Ricci},\ and\
  \citenamefont {Dobrautz}(2026)}]{Brunander2026Data}%
  \BibitemOpen
  \bibfield  {author} {\bibinfo {author} {\bibfnamefont {H.}~\bibnamefont
  {Brunander}}, \bibinfo {author} {\bibfnamefont {E.}~\bibnamefont {Ricci}},\
  and\ \bibinfo {author} {\bibfnamefont {W.}~\bibnamefont {Dobrautz}},\ }\href
  {https://doi.org/10.5281/zenodo.25768111} {}\bibinfo {howpublished} {Zenodo}
  (\bibinfo {year} {2026}),\ \bibinfo {note} {version 1.1.3,
  doi:10.5281/zenodo.25768111}\BibitemShut {NoStop}%
\bibitem [{\citenamefont {Akbar}\ \emph {et~al.}(2026)\citenamefont {Akbar},
  \citenamefont {K{\"u}hne}, \citenamefont {Kais},\ and\ \citenamefont
  {Dobrautz}}]{Akbar2026Machine}%
  \BibitemOpen
  \bibfield  {author} {\bibinfo {author} {\bibfnamefont {M.~A.~A.}\
  \bibnamefont {Akbar}}, \bibinfo {author} {\bibfnamefont {T.~D.}\ \bibnamefont
  {K{\"u}hne}}, \bibinfo {author} {\bibfnamefont {S.}~\bibnamefont {Kais}},\
  and\ \bibinfo {author} {\bibfnamefont {W.}~\bibnamefont {Dobrautz}},\ }\href
  {https://doi.org/10.48550/arXiv.2611.19049} {}\bibinfo {howpublished}
  {\href{https://arxiv.org/abs/2611.19049}{arXiv:2611.19049}} (\bibinfo {year}
  {2026})\BibitemShut {NoStop}%
\bibitem [{\citenamefont {Skogh}\ \emph {et~al.}(2024)\citenamefont {Skogh},
  \citenamefont {Dobrautz}, \citenamefont {Lolur}, \citenamefont {Warren},
  \citenamefont {Bizn{\'a}rov{\'a}}, \citenamefont {Osman}, \citenamefont
  {Tancredi}, \citenamefont {Bylander},\ and\ \citenamefont
  {Rahm}}]{Skogh2024Electron}%
  \BibitemOpen
  \bibfield  {author} {\bibinfo {author} {\bibfnamefont {M.}~\bibnamefont
  {Skogh}}, \bibinfo {author} {\bibfnamefont {W.}~\bibnamefont {Dobrautz}},
  \bibinfo {author} {\bibfnamefont {P.}~\bibnamefont {Lolur}}, \bibinfo
  {author} {\bibfnamefont {C.}~\bibnamefont {Warren}}, \bibinfo {author}
  {\bibfnamefont {J.}~\bibnamefont {Bizn{\'a}rov{\'a}}}, \bibinfo {author}
  {\bibfnamefont {A.}~\bibnamefont {Osman}}, \bibinfo {author} {\bibfnamefont
  {G.}~\bibnamefont {Tancredi}}, \bibinfo {author} {\bibfnamefont
  {J.}~\bibnamefont {Bylander}},\ and\ \bibinfo {author} {\bibfnamefont
  {M.}~\bibnamefont {Rahm}},\ }\href {https://doi.org/10.1039/d3sc05269a}
  {\bibfield  {journal} {\bibinfo  {journal} {Chem. Sci.}\ }\textbf {\bibinfo
  {volume} {15}},\ \bibinfo {pages} {2257} (\bibinfo {year}
  {2024})}\BibitemShut {NoStop}%
\bibitem [{\citenamefont {Boys}\ and\ \citenamefont
  {Handy}(1969)}]{Boys1969Determination}%
  \BibitemOpen
  \bibfield  {author} {\bibinfo {author} {\bibfnamefont {S.~F.}\ \bibnamefont
  {Boys}}\ and\ \bibinfo {author} {\bibfnamefont {N.~C.}\ \bibnamefont
  {Handy}},\ }\href {https://doi.org/10.1098/rspa.1969.0061} {\bibfield
  {journal} {\bibinfo  {journal} {Proc. R. Soc. London, Ser. A}\ }\textbf
  {\bibinfo {volume} {310}},\ \bibinfo {pages} {43} (\bibinfo {year}
  {1969})}\BibitemShut {NoStop}%
\bibitem [{\citenamefont {Ten-no}(2000)}]{TenNo2000Feasible}%
  \BibitemOpen
  \bibfield  {author} {\bibinfo {author} {\bibfnamefont {S.}~\bibnamefont
  {Ten-no}},\ }\href {https://doi.org/10.1016/S0009-2614(00)01066-6} {\bibfield
   {journal} {\bibinfo  {journal} {Chem. Phys. Lett.}\ }\textbf {\bibinfo
  {volume} {330}},\ \bibinfo {pages} {169} (\bibinfo {year}
  {2000})}\BibitemShut {NoStop}%
\bibitem [{\citenamefont {Cohen}\ \emph {et~al.}(2019)\citenamefont {Cohen},
  \citenamefont {Luo}, \citenamefont {Guther}, \citenamefont {Dobrautz},
  \citenamefont {Tew},\ and\ \citenamefont {Alavi}}]{Cohen2019Similarity}%
  \BibitemOpen
  \bibfield  {author} {\bibinfo {author} {\bibfnamefont {A.~J.}\ \bibnamefont
  {Cohen}}, \bibinfo {author} {\bibfnamefont {H.}~\bibnamefont {Luo}}, \bibinfo
  {author} {\bibfnamefont {K.}~\bibnamefont {Guther}}, \bibinfo {author}
  {\bibfnamefont {W.}~\bibnamefont {Dobrautz}}, \bibinfo {author}
  {\bibfnamefont {D.~P.}\ \bibnamefont {Tew}},\ and\ \bibinfo {author}
  {\bibfnamefont {A.}~\bibnamefont {Alavi}},\ }\href
  {https://doi.org/10.1063/1.5116024} {\bibfield  {journal} {\bibinfo
  {journal} {J. Chem. Phys.}\ }\textbf {\bibinfo {volume} {151}},\ \bibinfo
  {pages} {061101} (\bibinfo {year} {2019})}\BibitemShut {NoStop}%
\bibitem [{\citenamefont {Baiardi}\ and\ \citenamefont
  {Reiher}(2020)}]{Baiardi2020Transcorrelated}%
  \BibitemOpen
  \bibfield  {author} {\bibinfo {author} {\bibfnamefont {A.}~\bibnamefont
  {Baiardi}}\ and\ \bibinfo {author} {\bibfnamefont {M.}~\bibnamefont
  {Reiher}},\ }\href {https://doi.org/10.1063/5.0028608} {\bibfield  {journal}
  {\bibinfo  {journal} {J. Chem. Phys.}\ }\textbf {\bibinfo {volume} {153}},\
  \bibinfo {pages} {164115} (\bibinfo {year} {2020})}\BibitemShut {NoStop}%
\bibitem [{\citenamefont {Dobrautz}\ \emph
  {et~al.}(2022{\natexlab{b}})\citenamefont {Dobrautz}, \citenamefont {Cohen},
  \citenamefont {Alavi},\ and\ \citenamefont
  {Giner}}]{Dobrautz2022Performance}%
  \BibitemOpen
  \bibfield  {author} {\bibinfo {author} {\bibfnamefont {W.}~\bibnamefont
  {Dobrautz}}, \bibinfo {author} {\bibfnamefont {A.~J.}\ \bibnamefont {Cohen}},
  \bibinfo {author} {\bibfnamefont {A.}~\bibnamefont {Alavi}},\ and\ \bibinfo
  {author} {\bibfnamefont {E.}~\bibnamefont {Giner}},\ }\href
  {https://doi.org/10.1063/5.0088981} {\bibfield  {journal} {\bibinfo
  {journal} {J. Chem. Phys.}\ }\textbf {\bibinfo {volume} {156}},\ \bibinfo
  {pages} {234108} (\bibinfo {year} {2022}{\natexlab{b}})}\BibitemShut
  {NoStop}%
\bibitem [{\citenamefont {Haupt}\ \emph {et~al.}(2023)\citenamefont {Haupt},
  \citenamefont {Hosseini}, \citenamefont {L{\'o}pez~R{\'i}os}, \citenamefont
  {Dobrautz}, \citenamefont {Cohen},\ and\ \citenamefont
  {Alavi}}]{Haupt2023Optimizing}%
  \BibitemOpen
  \bibfield  {author} {\bibinfo {author} {\bibfnamefont {J.~P.}\ \bibnamefont
  {Haupt}}, \bibinfo {author} {\bibfnamefont {S.~M.}\ \bibnamefont {Hosseini}},
  \bibinfo {author} {\bibfnamefont {P.}~\bibnamefont {L{\'o}pez~R{\'i}os}},
  \bibinfo {author} {\bibfnamefont {W.}~\bibnamefont {Dobrautz}}, \bibinfo
  {author} {\bibfnamefont {A.}~\bibnamefont {Cohen}},\ and\ \bibinfo {author}
  {\bibfnamefont {A.}~\bibnamefont {Alavi}},\ }\href
  {https://doi.org/10.1063/5.0147877} {\bibfield  {journal} {\bibinfo
  {journal} {J. Chem. Phys.}\ }\textbf {\bibinfo {volume} {158}},\ \bibinfo
  {pages} {224105} (\bibinfo {year} {2023})}\BibitemShut {NoStop}%
\bibitem [{\citenamefont {McArdle}\ and\ \citenamefont
  {Tew}(2020)}]{McArdle2020Improving}%
  \BibitemOpen
  \bibfield  {author} {\bibinfo {author} {\bibfnamefont {S.}~\bibnamefont
  {McArdle}}\ and\ \bibinfo {author} {\bibfnamefont {D.~P.}\ \bibnamefont
  {Tew}},\ }\href {https://doi.org/10.48550/arXiv.2006.11181} {}\bibinfo
  {howpublished} {\href{https://arxiv.org/abs/2006.11181}{arXiv:2006.11181}}
  (\bibinfo {year} {2020})\BibitemShut {NoStop}%
\bibitem [{\citenamefont {Sokolov}\ \emph {et~al.}(2023)\citenamefont
  {Sokolov}, \citenamefont {Dobrautz}, \citenamefont {Luo}, \citenamefont
  {Alavi},\ and\ \citenamefont {Tavernelli}}]{Sokolov2023Orders}%
  \BibitemOpen
  \bibfield  {author} {\bibinfo {author} {\bibfnamefont {I.~O.}\ \bibnamefont
  {Sokolov}}, \bibinfo {author} {\bibfnamefont {W.}~\bibnamefont {Dobrautz}},
  \bibinfo {author} {\bibfnamefont {H.}~\bibnamefont {Luo}}, \bibinfo {author}
  {\bibfnamefont {A.}~\bibnamefont {Alavi}},\ and\ \bibinfo {author}
  {\bibfnamefont {I.}~\bibnamefont {Tavernelli}},\ }\href
  {https://doi.org/10.1103/PhysRevResearch.5.023174} {\bibfield  {journal}
  {\bibinfo  {journal} {Phys. Rev. Res.}\ }\textbf {\bibinfo {volume} {5}},\
  \bibinfo {pages} {023174} (\bibinfo {year} {2023})}\BibitemShut {NoStop}%
\bibitem [{\citenamefont {Motta}\ \emph {et~al.}(2020)\citenamefont {Motta},
  \citenamefont {Gujarati}, \citenamefont {Rice}, \citenamefont {Kumar},
  \citenamefont {Masteran}, \citenamefont {Latone}, \citenamefont {Lee},
  \citenamefont {Valeev},\ and\ \citenamefont {Takeshita}}]{Motta2020Quantum}%
  \BibitemOpen
  \bibfield  {author} {\bibinfo {author} {\bibfnamefont {M.}~\bibnamefont
  {Motta}}, \bibinfo {author} {\bibfnamefont {T.~P.}\ \bibnamefont {Gujarati}},
  \bibinfo {author} {\bibfnamefont {J.~E.}\ \bibnamefont {Rice}}, \bibinfo
  {author} {\bibfnamefont {A.}~\bibnamefont {Kumar}}, \bibinfo {author}
  {\bibfnamefont {C.}~\bibnamefont {Masteran}}, \bibinfo {author}
  {\bibfnamefont {J.~A.}\ \bibnamefont {Latone}}, \bibinfo {author}
  {\bibfnamefont {E.}~\bibnamefont {Lee}}, \bibinfo {author} {\bibfnamefont
  {E.~F.}\ \bibnamefont {Valeev}},\ and\ \bibinfo {author} {\bibfnamefont
  {T.~Y.}\ \bibnamefont {Takeshita}},\ }\href
  {https://doi.org/10.1039/D0CP04106H} {\bibfield  {journal} {\bibinfo
  {journal} {Phys. Chem. Chem. Phys.}\ }\textbf {\bibinfo {volume} {22}},\
  \bibinfo {pages} {24270} (\bibinfo {year} {2020})}\BibitemShut {NoStop}%
\bibitem [{\citenamefont {Kumar}\ \emph {et~al.}(2022)\citenamefont {Kumar},
  \citenamefont {Asthana}, \citenamefont {Masteran}, \citenamefont {Valeev},
  \citenamefont {Zhang}, \citenamefont {Cincio}, \citenamefont {Tretiak},\ and\
  \citenamefont {Dub}}]{Kumar2022Quantum}%
  \BibitemOpen
  \bibfield  {author} {\bibinfo {author} {\bibfnamefont {A.}~\bibnamefont
  {Kumar}}, \bibinfo {author} {\bibfnamefont {A.}~\bibnamefont {Asthana}},
  \bibinfo {author} {\bibfnamefont {C.}~\bibnamefont {Masteran}}, \bibinfo
  {author} {\bibfnamefont {E.~F.}\ \bibnamefont {Valeev}}, \bibinfo {author}
  {\bibfnamefont {Y.}~\bibnamefont {Zhang}}, \bibinfo {author} {\bibfnamefont
  {L.}~\bibnamefont {Cincio}}, \bibinfo {author} {\bibfnamefont
  {S.}~\bibnamefont {Tretiak}},\ and\ \bibinfo {author} {\bibfnamefont {P.~A.}\
  \bibnamefont {Dub}},\ }\href {https://doi.org/10.1021/acs.jctc.2c00520}
  {\bibfield  {journal} {\bibinfo  {journal} {J. Chem. Theory Comput.}\
  }\textbf {\bibinfo {volume} {18}},\ \bibinfo {pages} {5312} (\bibinfo {year}
  {2022})}\BibitemShut {NoStop}%
\bibitem [{\citenamefont {Dobrautz}\ \emph {et~al.}(2024)\citenamefont
  {Dobrautz}, \citenamefont {Sokolov}, \citenamefont {Liao}, \citenamefont
  {L{\'o}pez~R{\'i}os}, \citenamefont {Rahm}, \citenamefont {Alavi},\ and\
  \citenamefont {Tavernelli}}]{Dobrautz2024Toward}%
  \BibitemOpen
  \bibfield  {author} {\bibinfo {author} {\bibfnamefont {W.}~\bibnamefont
  {Dobrautz}}, \bibinfo {author} {\bibfnamefont {I.~O.}\ \bibnamefont
  {Sokolov}}, \bibinfo {author} {\bibfnamefont {K.}~\bibnamefont {Liao}},
  \bibinfo {author} {\bibfnamefont {P.}~\bibnamefont {L{\'o}pez~R{\'i}os}},
  \bibinfo {author} {\bibfnamefont {M.}~\bibnamefont {Rahm}}, \bibinfo {author}
  {\bibfnamefont {A.}~\bibnamefont {Alavi}},\ and\ \bibinfo {author}
  {\bibfnamefont {I.}~\bibnamefont {Tavernelli}},\ }\href
  {https://doi.org/10.1021/acs.jctc.4c00070} {\bibfield  {journal} {\bibinfo
  {journal} {J. Chem. Theory Comput.}\ }\textbf {\bibinfo {volume} {20}},\
  \bibinfo {pages} {4146} (\bibinfo {year} {2024})}\BibitemShut {NoStop}%
\bibitem [{\citenamefont {Magnusson}\ \emph {et~al.}(2024)\citenamefont
  {Magnusson}, \citenamefont {Fitzpatrick}, \citenamefont {Knecht},
  \citenamefont {Rahm},\ and\ \citenamefont {Dobrautz}}]{Magnusson2024Towards}%
  \BibitemOpen
  \bibfield  {author} {\bibinfo {author} {\bibfnamefont {E.}~\bibnamefont
  {Magnusson}}, \bibinfo {author} {\bibfnamefont {A.}~\bibnamefont
  {Fitzpatrick}}, \bibinfo {author} {\bibfnamefont {S.}~\bibnamefont {Knecht}},
  \bibinfo {author} {\bibfnamefont {M.}~\bibnamefont {Rahm}},\ and\ \bibinfo
  {author} {\bibfnamefont {W.}~\bibnamefont {Dobrautz}},\ }\href
  {https://doi.org/10.1039/d4fd00039k} {\bibfield  {journal} {\bibinfo
  {journal} {Faraday Discuss.}\ }\textbf {\bibinfo {volume} {254}},\ \bibinfo
  {pages} {402} (\bibinfo {year} {2024})}\BibitemShut {NoStop}%
\bibitem [{\citenamefont {Uvarov}\ and\ \citenamefont
  {Izmaylov}(2026)}]{Uvarov2026Accuracy}%
  \BibitemOpen
  \bibfield  {author} {\bibinfo {author} {\bibfnamefont {A.}~\bibnamefont
  {Uvarov}}\ and\ \bibinfo {author} {\bibfnamefont {A.~F.}\ \bibnamefont
  {Izmaylov}},\ }\href {https://doi.org/10.1021/acs.jctc.6c00274} {\bibfield
  {journal} {\bibinfo  {journal} {J. Chem. Theory Comput.}\ }\textbf {\bibinfo
  {volume} {22}},\ \bibinfo {pages} {6431} (\bibinfo {year}
  {2026})}\BibitemShut {NoStop}%
\bibitem [{\citenamefont {Hong}\ \emph {et~al.}(2026)\citenamefont {Hong},
  \citenamefont {Koridon}, \citenamefont {Faehrmann}, \citenamefont
  {K{\"u}hne}, \citenamefont {Polla},\ and\ \citenamefont
  {Dobrautz}}]{Hong2026Wavefunction}%
  \BibitemOpen
  \bibfield  {author} {\bibinfo {author} {\bibfnamefont {C.-L.}\ \bibnamefont
  {Hong}}, \bibinfo {author} {\bibfnamefont {E.}~\bibnamefont {Koridon}},
  \bibinfo {author} {\bibfnamefont {P.~K.}\ \bibnamefont {Faehrmann}}, \bibinfo
  {author} {\bibfnamefont {T.~D.}\ \bibnamefont {K{\"u}hne}}, \bibinfo {author}
  {\bibfnamefont {S.}~\bibnamefont {Polla}},\ and\ \bibinfo {author}
  {\bibfnamefont {W.}~\bibnamefont {Dobrautz}},\ }\href
  {https://doi.org/10.48550/arXiv.2609.39452} {}\bibinfo {howpublished}
  {\href{https://arxiv.org/abs/2609.39452}{arXiv:2609.39452}} (\bibinfo {year}
  {2026})\BibitemShut {NoStop}%
\bibitem [{\citenamefont {Ricci}\ and\ \citenamefont
  {Dobrautz}(2026)}]{Ricci2026Sample}%
  \BibitemOpen
  \bibfield  {author} {\bibinfo {author} {\bibfnamefont {E.}~\bibnamefont
  {Ricci}}\ and\ \bibinfo {author} {\bibfnamefont {W.}~\bibnamefont
  {Dobrautz}},\ }\href {https://doi.org/10.48550/arXiv.2612.37285} {}\bibinfo
  {howpublished} {\href{https://arxiv.org/abs/2612.37285}{arXiv:2612.37285}}
  (\bibinfo {year} {2026})\BibitemShut {NoStop}%
\bibitem [{\citenamefont {Bauer}\ \emph {et~al.}(2024)\citenamefont {Bauer},
  \citenamefont {Kenter}, \citenamefont {Lass}, \citenamefont {Mazur},
  \citenamefont {Meyer}, \citenamefont {Nitsche}, \citenamefont {Riebler},
  \citenamefont {Schade}, \citenamefont {Schwarz}, \citenamefont {Winnwa},
  \citenamefont {Wiens}, \citenamefont {Wu}, \citenamefont {Plessl},\ and\
  \citenamefont {Simon}}]{bauer2024noctua2}%
  \BibitemOpen
  \bibfield  {author} {\bibinfo {author} {\bibfnamefont {C.}~\bibnamefont
  {Bauer}}, \bibinfo {author} {\bibfnamefont {T.}~\bibnamefont {Kenter}},
  \bibinfo {author} {\bibfnamefont {M.}~\bibnamefont {Lass}}, \bibinfo {author}
  {\bibfnamefont {L.}~\bibnamefont {Mazur}}, \bibinfo {author} {\bibfnamefont
  {M.}~\bibnamefont {Meyer}}, \bibinfo {author} {\bibfnamefont
  {H.}~\bibnamefont {Nitsche}}, \bibinfo {author} {\bibfnamefont
  {H.}~\bibnamefont {Riebler}}, \bibinfo {author} {\bibfnamefont
  {R.}~\bibnamefont {Schade}}, \bibinfo {author} {\bibfnamefont
  {M.}~\bibnamefont {Schwarz}}, \bibinfo {author} {\bibfnamefont
  {N.}~\bibnamefont {Winnwa}}, \bibinfo {author} {\bibfnamefont
  {A.}~\bibnamefont {Wiens}}, \bibinfo {author} {\bibfnamefont
  {X.}~\bibnamefont {Wu}}, \bibinfo {author} {\bibfnamefont {C.}~\bibnamefont
  {Plessl}},\ and\ \bibinfo {author} {\bibfnamefont {J.}~\bibnamefont
  {Simon}},\ }\href {https://doi.org/10.17815/jlsrf-8-187} {\bibfield
  {journal} {\bibinfo  {journal} {J. Large-Scale Res. Facil.}\ }\textbf
  {\bibinfo {volume} {9}},\ \bibinfo {pages} {A187} (\bibinfo {year}
  {2024})}\BibitemShut {NoStop}%
\bibitem [{\citenamefont {Ehtesabi}\ \emph {et~al.}(2025)\citenamefont
  {Ehtesabi}, \citenamefont {Hossain}, \citenamefont {Kenter}, \citenamefont
  {Krawinkel}, \citenamefont {Nitsche}, \citenamefont {Ostermann},
  \citenamefont {Plessl}, \citenamefont {Riebler}, \citenamefont {Rohde},
  \citenamefont {Schade}, \citenamefont {Schwarz}, \citenamefont {Simon},
  \citenamefont {Winnwa}, \citenamefont {Wiens},\ and\ \citenamefont
  {Wu}}]{ehtesabi2025otus}%
  \BibitemOpen
  \bibfield  {author} {\bibinfo {author} {\bibfnamefont {S.}~\bibnamefont
  {Ehtesabi}}, \bibinfo {author} {\bibfnamefont {M.}~\bibnamefont {Hossain}},
  \bibinfo {author} {\bibfnamefont {T.}~\bibnamefont {Kenter}}, \bibinfo
  {author} {\bibfnamefont {A.}~\bibnamefont {Krawinkel}}, \bibinfo {author}
  {\bibfnamefont {H.}~\bibnamefont {Nitsche}}, \bibinfo {author} {\bibfnamefont
  {L.}~\bibnamefont {Ostermann}}, \bibinfo {author} {\bibfnamefont
  {C.}~\bibnamefont {Plessl}}, \bibinfo {author} {\bibfnamefont
  {H.}~\bibnamefont {Riebler}}, \bibinfo {author} {\bibfnamefont
  {S.}~\bibnamefont {Rohde}}, \bibinfo {author} {\bibfnamefont
  {R.}~\bibnamefont {Schade}}, \bibinfo {author} {\bibfnamefont
  {M.}~\bibnamefont {Schwarz}}, \bibinfo {author} {\bibfnamefont
  {J.}~\bibnamefont {Simon}}, \bibinfo {author} {\bibfnamefont
  {N.}~\bibnamefont {Winnwa}}, \bibinfo {author} {\bibfnamefont
  {A.}~\bibnamefont {Wiens}},\ and\ \bibinfo {author} {\bibfnamefont
  {X.}~\bibnamefont {Wu}},\ }\href@noop {} {}\bibinfo {howpublished}
  {\href{https://arxiv.org/abs/2512.07401}{arXiv:2512.07401}} (\bibinfo {year}
  {2025})\BibitemShut {NoStop}%
\end{thebibliography}%

\ifappendSM
  \IfFileExists{supplement.pdf}{%
    \clearpage\onecolumngrid
    \pdfximage{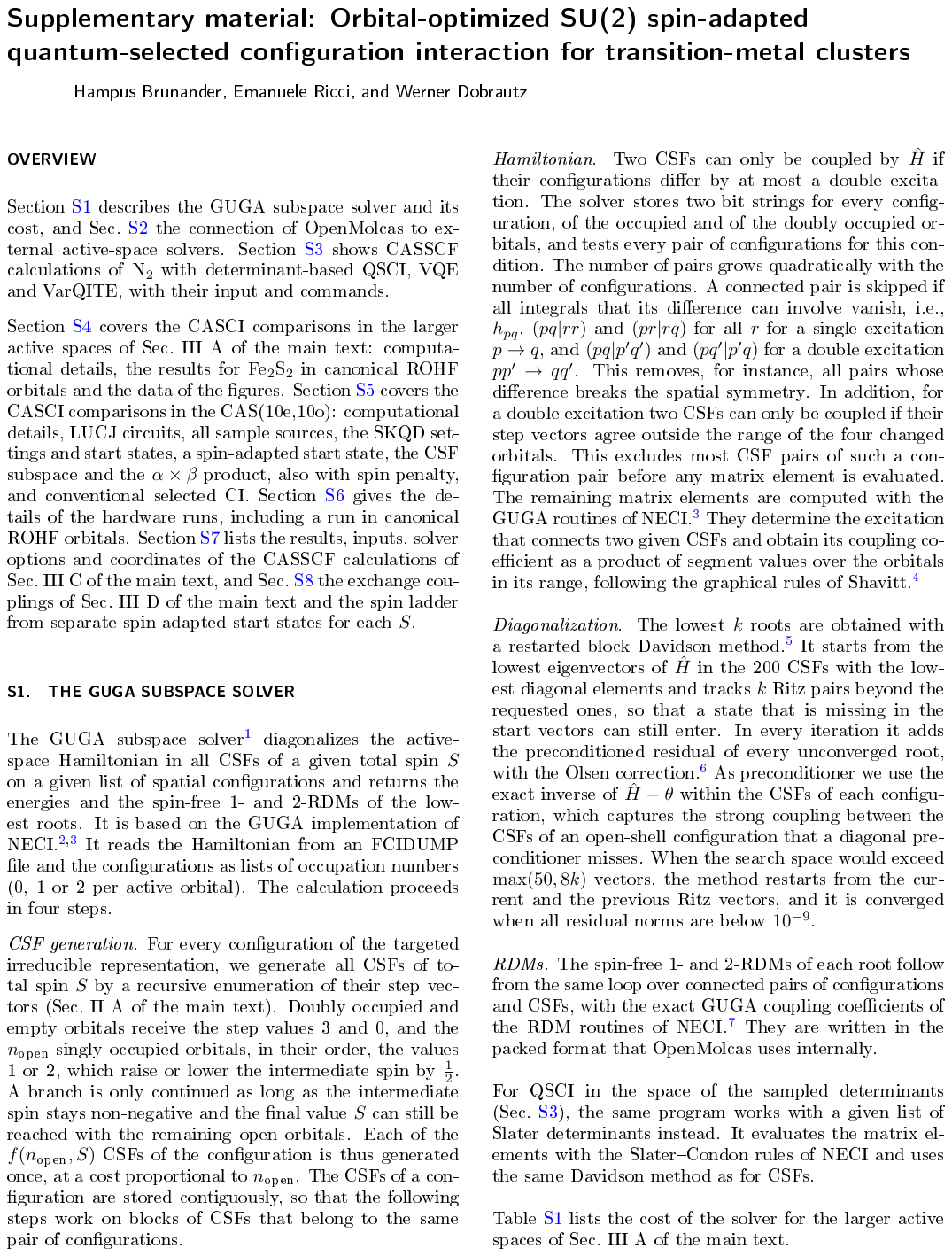}\edef\SMpages{\the\pdflastximagepages}%
    \SMpage=0
    \loop\ifnum\SMpage<\SMpages
      \advance\SMpage by 1
      \thispagestyle{empty}\null
      \edef\x{\noexpand\AddToShipoutPictureFG*{\noexpand\put(0,0){\noexpand\includegraphics[page=\the\SMpage]{supplement.pdf}}}}\x
      \clearpage
    \repeat}{}
\fi

\end{document}